\documentclass[11pt,a4paper]{article}
\usepackage[margin=25mm,headheight=14pt]{geometry}
\usepackage{amsmath,amssymb,booktabs,graphicx,array}
\usepackage[hidelinks,bookmarksnumbered=true]{hyperref}
\newcommand{\runningtitle}{Link Prediction and Network Reconstruction}
\makeatletter
\def\ps@research{\def\@oddhead{\small\itshape\runningtitle\hfil}
\let\@evenhead\@oddhead\def\@oddfoot{\hfil\thepage\hfil}\let\@evenfoot\@oddfoot}
\makeatother
\title{The Gap Between Link Prediction\\[5pt]and Network Reconstruction in Financial Markets}
\author{Fail Gafarov\\ Institute of Computational Mathematics and Information Technologies \\
Kazan Federal University \\
Kazan, Russia \\
fail.gafarov@kpfu.ru, fgafarov@yandex.ru }
\hypersetup{pdfkeywords={network reconstruction, link prediction, temporal networks, record linkage, limit order books, liquidity provision, market making, Hyperliquid, explainable artificial intelligence},pdftitle={The Gap Between Link Prediction and Network Reconstruction in Financial Markets}}
\begin{document}
\maketitle
\begin{abstract}Can pairwise matches recover groups of orders submitted by the same address? We mask addresses in order records for three Hyperliquid perpetual contracts. Eligible links connect buy and sell orders up to two seconds apart, excluding ties. The analysis uses order histories through the end of each window. Our primary sample covers six minutes per contract across five dates in December 2025. At equal link counts, a change in candidate generation, scoring and selection raises Bitcoin link precision from 51\% to 77\%. Recall reaches 3.3\% against a budget ceiling of 4.27\%. Mean B-cubed F1, which measures group purity and completeness, falls from 0.214 to 0.133. Higher precision and worse grouping coincide in 16 of 18 Bitcoin windows and on all five dates. On Ether and Solana grouping also deteriorates, but the sign of the precision difference depends on weighting. Even retaining every eligible true link leaves many histories fragmented. Skipping cycles improves grouping in later windows, sometimes at substantial cost in link precision. Concentration estimates depend on how we weight surviving orders placed within the window. A second ranking improves precision, with uncertain additional gains from model explanations. Simulation shows how similar quoting rules obscure dealer identity. With addresses visible, we observe gaps in provision during a decline even among prior two-sided suppliers. The results concern address histories and establish neither ownership nor professional status.\par\smallskip\noindent\textbf{Keywords:} network reconstruction, link prediction, temporal networks, record linkage, limit order books, liquidity provision, market making, Hyperliquid, explainable artificial intelligence\end{abstract}
\hypertarget{Section1}{}
\section{Introduction}
Each order is a node. Hiding the submitting address conceals a partition of the nodes into groups. We infer that partition by linking orders that appear to share an address and taking the connected components, including isolated orders. A link makes no claim that two traders interacted. A mistaken merger can exaggerate the concentration of displayed orders, while splitting a large supplier can hide it.

Suppose one address submits five orders, alternating buys and sells within two seconds. Four correct links can form a cycle among the first four or a chain joining all five. Both have perfect pair precision. Only the chain recovers the group.

We hide addresses in records \cite{zenodo,albers} for Bitcoin (BTC), Ether (ETH) and Solana (SOL). Dates follow Coordinated Universal Time (UTC). For each new order, the baseline (Base) scores up to 12 earlier orders on the opposite side and proposes the best match. The expanded method (Life48) uses observed order lifetimes (Life), considers up to 48 candidates and can propose several matches. Both select the same number of links per 20-second window.

\begin{quote}\noindent Life48 finds more correct pairs on BTC, yet Base recovers groups better on all three contracts. Only on BTC does the precision advantage remain clear when we resample the same dates for both methods (\protect\hyperlink{Figure1}{Figure~1}).\end{quote}
\begin{figure}[!htbp]\centering\hypertarget{Figure1}{}\includegraphics[width=.98\linewidth]{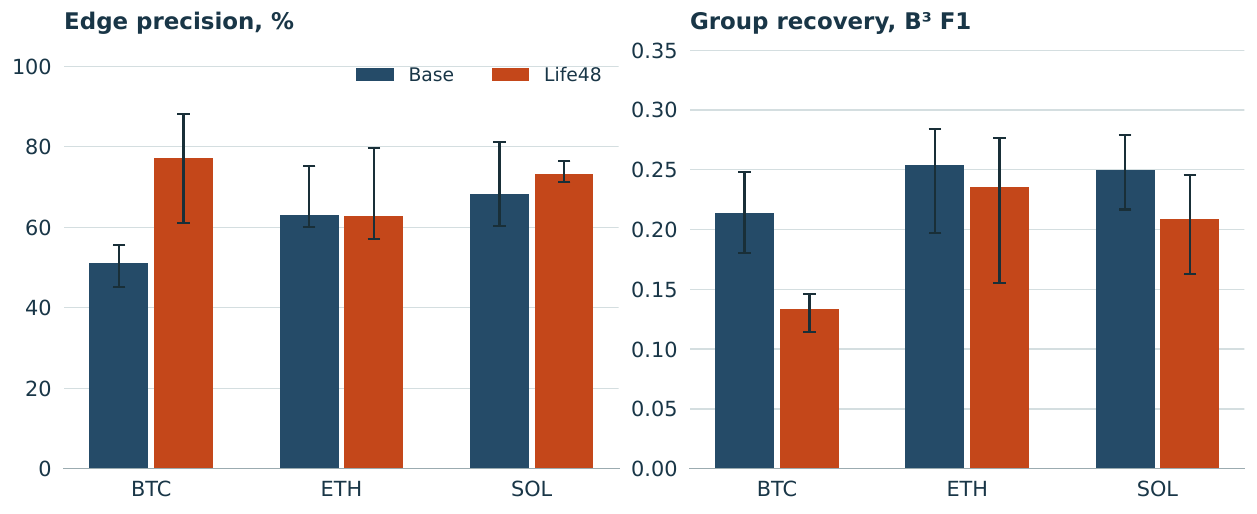}\caption{A correct link joins a buy and a sell order from the same address. Life48 scores up to 48 candidates per order using data through the end of the window. We compare pair precision and group recovery at equal link counts (intervals resample five UTC dates).}\end{figure}
\protect\hyperlink{Table10}{Table~10} separates three constraints on grouping. These are the time and side rule, the candidate limit and the link budget. We then locate the reversal between pair and group quality within the same dates (\protect\hyperlink{Table9}{Table~9}) and isolate the effect of allowing several matches per order (\protect\hyperlink{Table5}{Table~5}). Finally, we measure the cost of replacing cycles with new connections for mixed membership and concentration (\protect\hyperlink{Table11}{Table~11}). The analysis is retrospective. It requires individual openings linked to observed exits through the window end. Price-level totals alone do not suffice.

\hypertarget{Section2}{}
\section{Related work}
\subsection{Temporal networks and record linkage}
Research on graphs of events shows how a time limit changes which events can be connected \cite{mellor,percol}. Work on uncertain networks and matching records \cite{peixoto,steorts,baas,men} explains a second problem. If we link two correctly identified groups by mistake, we can give every member of one group the wrong connection to every member of the other. We therefore check individual links and entire groups separately.

Entity resolution already distinguishes pair and cluster quality \cite{binette}. Here the scientific question is how much information survives each restriction on a temporal graph and how errors propagate to a market statistic. Even a perfect pair classifier cannot connect separated parts of a history if no admissible path joins them.

We treat each possible pair as a link to predict. Metric learning trains a measure of similarity \cite{triple}. Graph models pool information from neighbors \cite{hamilton,gat}, account for event times \cite{xu,rossi}, learn how much weight to give each neighbor through attention \cite{graphtr} or examine the subgraph around a pair \cite{seal}. Since the true links are hidden, information can pass only along observable candidate links. For grouping, correlation clustering weighs evidence for and against placing orders together \cite{corr}.

Temporal models exploit the sequence of events \cite{xu,rossi}. Candidate construction changes the difficulty of prediction \cite{pours,tgb}. Accordingly, we report the fraction of true links retained by each candidate filter before evaluating the ranking. We either select a fixed number of links (the quota) or allow the model to abstain when the estimated chance of a match is too low \cite{select,pr}.

\subsection{What makes a link useful?}
A similar question arises in language. A system that links two mentions of a person changes a whole chain of references. Zhao and Ng train against the evaluation metric \cite{zhao}. Clark and Manning change one antecedent decision and recompute a B-cubed reward \cite{clark}. In image segmentation, Turaga and colleagues show how a single affinity error can alter an entire region, while other errors leave the partition intact \cite{malis}. In our setting, a newly posted order (an opening) can have several predicted predecessors. Each additional link competes with an opportunity to reach another order.

In record linkage, bridges (links whose removal splits a group) help assess the reliability of an identity network and select matches for review \cite{idr,alm}. Entity-level evaluation and comparisons of clustering methods show why the choice of unit matters \cite{binette,lauren}. A second path can be valuable insurance against a missing record. Under a fixed quota, its value depends also on what could have been connected instead.

Explainable artificial intelligence (XAI) lets us ask two different questions. Which features made a classifier prefer a pair \cite{lemon,shap,treeshap}? What changes when we remove its predicted link \cite{remove}? The second question has roots in cooperative games that assign value to communication links or treat edges as players \cite{borm,aziz}. EdgeSHAPer and GNNShap use edges to explain model predictions \cite{edgeshap,gnnshap}. Here the players are predicted links and the payoff is the agreement of their connected components with a hidden address partition. The classifier stays fixed.

The Shapley value of an element is its average contribution as elements are added in random order. Chi and colleagues learn to estimate the utility of graph neighbors using Shapley information \cite{sgul}. Alexandre, Silva and Rodrigues measure the effect of financial exposures on systemic risk and explain estimates of edge criticality \cite{alex}. We examine a different intervention. Editing a proposed link changes an analyst's estimate of concentration while every order in the market stays in place.

\subsection{Similar trading styles can belong to different people}
A broker's identity can help interpret order flow \cite{saar}. Other studies identify high-frequency activity \cite{hft}, group similar orders in ClusterLOB \cite{cluster} or classify simulated trading strategies \cite{mah}. These approaches help describe a style. Our question concerns attribution. Which earlier orders share the address of this opening? Two dealers running identical programs still count as two accounts.

Cohen-Cole, Kirilenko and Patacchini \cite{cohen} study how trading links relate to liquidity. Tumminello and colleagues \cite{tum} study investors who act at similar times. Musciotto and colleagues \cite{mus} examine networks in fast markets. A news release can move many traders at once. Timing alone tells us neither that they traded with one another nor that one person controlled them.

We also distinguish accounts from their owners, a point that matters when studying order histories such as those available on Hyperliquid \cite{albers,barone}.

Recent studies ask whether visible wallet histories help predict adverse selection (the risk of trading with a better-informed counterparty) and returns \cite{zhai,ding}. Our reconstruction task starts one step earlier. How much of a history survives when the address field is withheld?

Convolutional models extract local patterns from an order book \cite{deeplob}. We apply convolution to the actions of one address to measure the additional information supplied by its neighbors.

In a bipartite graph the two kinds of nodes are addresses and seconds. Projecting onto addresses connects those active in a common second. Statistical validation of bipartite projections asks how many shared events would arise by chance \cite{bip}. Market-wide bursts can produce frequent overlaps even among less active addresses. We therefore condition on both sides of the address-by-second network in a separate randomization.

\subsection{Why a dealer might change its quotes}
In the model of Glosten and Milgrom \cite{glosten}, the spread, the gap between the lowest sell price (ask) and the highest buy price (bid), compensates the dealer for losses on trades with better-informed counterparties.

Avellaneda and Stoikov \cite{as} study another risk. A dealer's inventory is the quantity of the asset it holds. After several purchases a dealer may hold more than it wants. Lowering its prices can discourage further purchases and make its own sell order more attractive. Menkveld \cite{menk} follows an intermediary across trading venues. A sale elsewhere can offset a purchase here, so one book may show only half the strategy.

Models of queues \cite{huang} and the agent-based market simulator ABIDES \cite{abides} show how to generate a market one event at a time. Studies of liquidity recovery \cite{large,bon} ask how quickly supply returns after a disruption. In our simulator we can repeat the same market episode with and without a particular dealer and follow exactly the prices that a buyer saw before the change.

\hypertarget{Section3}{}
\section{From order links to address groups}
\subsection{The hidden relation}
An opening is the appearance of an order in the book. We call the later order in a proposed pair the query. For each opening $i$ we observe a time $t_i$, a side $s_i$, a price and a size. Let $a_i$ denote the address, hidden from the scorer. For a window $w$ with opening set $V_w$, define the eligible edges $E_w$ and the true eligible links $L_w$ by

\[
E_w=\{(i,j)\in V_w^2: 0<t_i-t_j\leq 2\,\mathrm{s},\ s_i\ne s_j\},\qquad L_w=\{(i,j)\in E_w:a_i=a_j\}.
\]
An edge means that two orders could share an address. The earlier order can already have left the book. A trade would instead join two counterparties. A co-activity network links addresses that act in the same time bins. These definitions lead to different graphs even for the same market episode. \protect\hyperlink{AppendixB}{Appendix~B} illustrates the distinction with a small order book.

\subsection{Precision, recall and a structural limit}
For the selected edges $S_w\subseteq E_w$, let $H$ count the correct selections, $K$ count all selections and $M$ count all true eligible links, including those removed by screening.

\[
H=\sum_w |S_w\cap L_w|,\qquad K=\sum_w |S_w|,\qquad M=\sum_w |L_w|.
\]
\[
\mathrm{Precision}=\frac{H}{K},\qquad \mathrm{Recall}=\frac{H}{M}\leq\min\left(1,\frac{K}{M}\right).
\]
Precision is the share of selected links that are correct. Recall is the share of all true eligible pairs found. Precision is undefined when no links are selected. The quota limits recall even under perfect ranking.

\subsection{Measuring reconstruction}
Ignore edge direction and group all orders joined by a path. Each such group is a connected component, with an isolated order forming a component of its own. Let $C_i$ be the component of order $i$ and $A_i$ the set of all orders from its true address in that window. In the B-cubed measure \cite{bcubed}, each order counts itself. For each order, $p_i$ measures how pure its inferred group is and $r_i$ how much of its true group was recovered. Their window averages enter $F_w$, the B-cubed F1 score, as a harmonic mean.

\[
p_i=\frac{|C_i\cap A_i|}{|C_i|},\qquad r_i=\frac{|C_i\cap A_i|}{|A_i|},\qquad F_w=\frac{2\bar p_w\bar r_w}{\bar p_w+\bar r_w}.
\]
The bars denote averages over orders in one window. We then average $F_w$ equally across windows. Merging addresses reduces group precision. Splitting one address reduces group recall. We also report the adjusted Rand index (ARI) \cite{rand} and normalized mutual information (NMI) \cite{nmi}. ARI measures agreement on which orders belong together after adjusting for chance. NMI measures how much one grouping tells us about the other. It can be high despite fragmentation.

There is a limit even before scoring. If an address has $n$ orders and its graph of all eligible true links has $d$ connected components, a spanning forest (a cycle-free graph connecting each component) needs $n-d$ edges. If $d>1$, even perfect recovery of all eligible links leaves the address split unless we allow a false link or change eligibility. In particular, an address quoting only one side cannot connect its orders under this rule. This is why the group denominator includes more than the orders that qualify as queries.

\hypertarget{Section4}{}
\section{Data and separation of samples}
\subsection{What the archive reveals}
The only exchange data used here come from Albers and coauthors, Zenodo version 1.0 \cite{zenodo}, under the Creative Commons Attribution license (CC BY 4.0) \cite{license}. Trade files extend from October 2025 through January 2026. December 2025 is the only month in this release with both order statuses and visible book changes for the three contracts. We selected intervals, filtered records, reconstructed approximate books and derived the reported profiles, graphs and aggregate statistics.

We use BTC, ETH and SOL perpetual contracts, which have no expiry date. The status records contain order identifiers and submitting address codes. The order key allows us to associate an opening with its terminal record. The address supplies labels for training and evaluation. Neither identifier is an input to the link scorer. Anonymous here means that we removed the address field from order-level observations. An observer with only total volume by price could not run this experiment.

Each file starts with an empty book. We allow five minutes for orders to accumulate. We retain non-triggered, potentially resting orders, remove same-timestamp round trips and drop each tracked order at its terminal update. We cannot recover orders placed before the file or the true quantity after every partial execution. We therefore hold the reported opening size constant while the order survives. Disappearance alone is insufficient to identify a cancellation. We use depth to mean the visible quantity at the price levels under study.

On 1 December we checked openings over the first 820 seconds against a longer extract of raw book changes. Every retained opening had a matching addition by order identifier (464,082 BTC, 355,492 ETH and 197,997 SOL). This one-way check cannot detect all missing orders. On BTC we also compared the five best levels per side once per second after warm-up. Prices agreed in all 520 comparisons, quantities and prices jointly in only 70. Both reconstructions use the same release. We have no independent depth check for the test dates.

\subsection{Which windows support the main comparison?}
We fit separate models for each contract on five consecutive twenty-second windows starting at 00:07 UTC on 1 December 2025. Four earlier study hours on 17--18 December supply one window each for calibration, where we relate model scores to observed match rates. The main test uses different hours. The earlier masked comparison on twelve hours is retained in \protect\hyperlink{AppendixA}{Appendix~A}. Its results motivated the extension.

We recorded the primary contrast and sampling rule in a local protocol before fitting the expanded models. The data are still selected records from the same December archive \cite{zenodo}. After initial exclusions, we checked eighteen hours from 20 December onward for which all three assets were in the local archive. Eight had usable data for the first nine minutes (the file prefixes). We found previously prepared address-level tables for at least one asset at 10:00 UTC on 21 December and 16:00 UTC on 22 December. Both hours are excluded under the rule against reuse. We give results including them as a sensitivity check. The six remaining hours span five dates. Their timestamps are listed in the replication details. Calendar dates and addresses may recur across studies.

The retained hour starts were 12:00 on 20 and 21 December, 03:00 on 23 December, 11:00 on 27 December and 12:00 and 19:00 on 28 December, all UTC. We use seconds 420--440, 460--480 and 500--520 in each hour, excluding right endpoints. Thus the main comparison covers six minutes per asset, sampled across six hours. It contains 153,866 order openings and 680,048 eligible same-address pairs across the three contracts. These are counts of overlapping relationships. The uncertainty calculation uses dates.

Each retained hour contributes three disjoint twenty-second windows. Edges cannot cross window boundaries. We pool counts for precision and recall. For partition scores each window carries equal weight. Resampling whole dates keeps the three markets, competing rules and repeated observations together. The 95\% ranges describe variation over the sampled dates. Five dates are a thin basis for inference and shared addresses can extend dependence across dates.

We reserve the term primary comparison for the eighteen windows above. On 29--31 December, series A tests the contribution of individual links and alternative selection rules. Series B tests a second ranking stage. Each adds five minutes per contract. The windows are disjoint but use the same five hours across series. \protect\hyperlink{AppendixK}{Appendix~K} gives their exact timing and the order in which the rules were fixed.

\hypertarget{Section5}{}
\section{Methods for predicting links}
\subsection{Which orders can be linked?}
For each opening $i$, the eligible set $N_i$ contains earlier orders on the opposite side in the same window, at most two seconds apart (\protect\hyperlink{Section3}{Section~3}). We exclude simultaneous pairs and randomize the order within each timestamp before screening. Let $q_i$ be the opening quantity.

\[
N_i=\{j:(i,j)\in E_w\},\qquad d_{ij}=|\log q_i-\log q_j|.
\]
At a limit $c$, keep all candidates if $|N_i|\le c$. Otherwise take the most recent $c/2$ orders and then the $c/2$ smallest distances $d_{ij}$ among the remainder. Write $N_i^{(c)}$ for the resulting list. The limit controls how many pairs reach the scorer (\protect\hyperlink{Table1}{Table~1}). Both methods use gradient boosting, in which successive decision trees correct earlier errors. Base uses histogram boosting, which groups feature values into intervals. Life48 uses the LightGBM library.

\begin{table}[!htbp]\centering
\hypertarget{Table1}{}\caption{How Base and Life48 propose same-address pairs. The candidate limit applies to one new order. The final quota applies to the whole window.}
\small\setlength{\tabcolsep}{4pt}\medskip
\begin{tabular}{@{}lrr@{}}
\toprule
Decision & Base & Life48\\
\midrule
Candidates per opening & Up to 12 & Up to 48\\
Recent + similar size at cutoff & 6 + 6 & 24 + 24\\
Pair features & 10 & 34\\
Observed durations & No & Yes\\
Tree learner & Histogram boosting & LightGBM\\
Proposals per opening & Best pair only & All candidates\\
\bottomrule
\end{tabular}
\end{table}
\subsection{What does the score measure?}
We train a separate tree ensemble for each contract and method $m$. In the training windows the target $y_{ij}$ records whether the addresses match. In a test window the fitted function $f_m$ ranks pairs by assigning a score $z_{ij}^{(m)}$ from their features $\mathbf{x}_{ij}^{(m)}$ alone. Order status and identifiers are used upstream to select openings and track their endings. Neither order keys nor addresses enter the score.

\[
y_{ij}=\mathbf{1}\{a_i=a_j\},\qquad z_{ij}^{(m)}=f_m(\mathbf{x}_{ij}^{(m)}).
\]
Base uses the time gap, sizes, relative prices and side. Life48 adds information about order endings, repeated sizes and prices, local activity and the price position among orders with the same timestamp (a batch). For an order opened at $t_i$, we measure its lifetime up to its recorded end or the window boundary, whichever comes first. If it is still present, its full lifetime is unknown. A score can therefore use events after both orders opened. This is a retrospective reconstruction.

\subsection{How do pairs become groups?}
For Base, let $j_i^*$ maximize the score over $N_i^{(12)}$ when that list is nonempty. Only this pair enters the final ranking for opening $i$. Life48 lets every scored pair compete. This gives the following proposal sets.

\[
\mathcal{P}_w^{\mathrm{Base}}=\{(i,j_i^*):N_i\ne\varnothing\},\qquad \mathcal{P}_w^{\mathrm{Life48}}=\{(i,j):j\in N_i^{(48)}\}.
\]
Let $Q_w$ count openings with at least one candidate. The primary quota is 20\% of this count, rounded up. The ten percent budget tests sensitivity. At fixed precision targets we instead allow the method to abstain. \protect\hyperlink{AppendixI}{Appendix~I} gives fitting parameters, the ordering of events with equal timestamps and the definitions of the compact neural models.

Each method selects the $K_w$ highest scoring pairs from its own list.

\[
K_w=\lceil 0.20 Q_w\rceil,\qquad S_w^{(m)}=\operatorname{Top}_{K_w}\bigl(\mathcal{P}_w^{(m)};z^{(m)}\bigr).
\]
We drop edge direction and treat each connected component as a proposed address group, including singletons (\protect\hyperlink{Figure2}{Figure~2}).

\begin{figure}[!htbp]\centering\hypertarget{Figure2}{}\includegraphics[width=.98\linewidth]{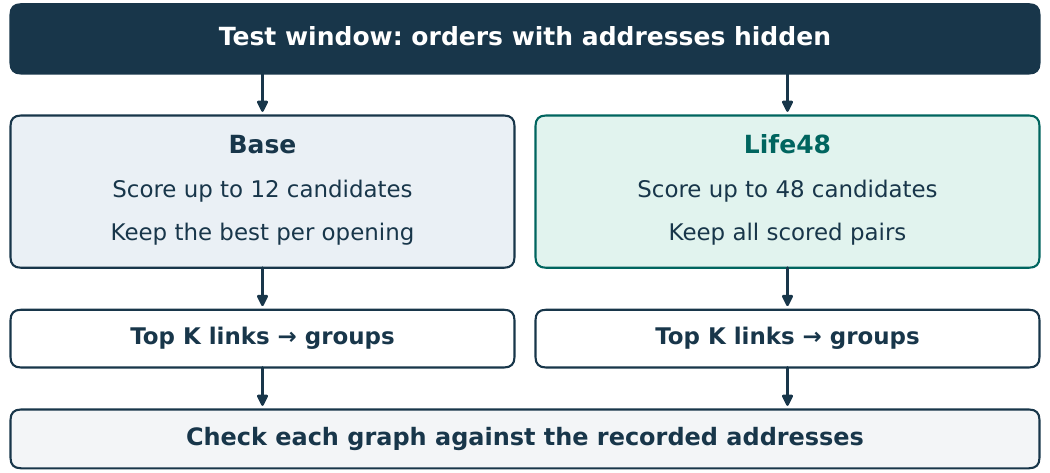}\caption{Base and Life48 each select K links in the same window. We check the resulting groups against recorded addresses only after selection.}\end{figure}
\protect\hyperlink{Table2}{Table~2} separates retrieval from classification. Wider lists keep more valid links, although even the widest list misses many. We score the 48-candidate variant in the primary test. The larger pools are retrieval diagnostics only.

\begin{table}[!htbp]\centering
\hypertarget{Table2}{}\caption{How many true pairs survive screening? Open counts new orders and Pairs counts eligible same-address pairs. Each numbered column gives the percentage of those pairs retained at that candidate limit per new order, before scoring.}
\small\setlength{\tabcolsep}{4pt}\medskip
\begin{tabular}{@{}lrrrrrrr@{}}
\toprule
Asset & Open & Pairs & 12 & 24 & 48 & 96 & 128\\
\midrule
BTC & 78493 & 364859 & 13.7 & 20.1 & 27.0 & 36.5 & 42.1\\
ETH & 53516 & 261034 & 14.1 & 19.8 & 26.4 & 34.7 & 38.7\\
SOL & 21857 & 54155 & 39.8 & 52.8 & 62.3 & 72.6 & 77.3\\
\bottomrule
\end{tabular}
\end{table}
\hypertarget{Section6}{}
\section{Link prediction on the exchange}
\subsection{A paired comparison at fixed cost}
On BTC, Life48 finds 4,071 more true links in 15,581 reviews than Base. The increase in edge precision is 26.1 percentage points. The date interval stays above zero at both budgets. On ETH the expanded model loses 39 correct links at the primary budget. On SOL it gains 209, but the paired interval includes a loss. \protect\hyperlink{Table3}{Table~3} reports the denominators and both measures.

\begin{table}[!htbp]\centering
\hypertarget{Table3}{}\caption{Same-address links at two quotas (20\% primary). Flags is the number selected by each method. Base and Life48 count correct links. P and R are precision and recall (\%). Gain gives the paired 95\% interval for Life48 minus Base precision in percentage points.}
\small\setlength{\tabcolsep}{4pt}\medskip
\begin{tabular}{@{}lrrrrrrrrr@{}}
\toprule
Asset & \% & Flags & Base & Life48 & \shortstack[r]{P\\Base} & \shortstack[r]{P\\Life48} & \shortstack[r]{R\\Base} & \shortstack[r]{R\\Life48} & \shortstack[r]{Gain\\95\%}\\
\midrule
BTC & 10 & 7796 & 4857 & 6293 & 62.30 & 80.72 & 1.33 & 1.72 & [4.0, 28.8]\\
BTC & 20 & 15581 & 7973 & 12044 & 51.17 & 77.30 & 2.19 & 3.30 & [14.6, 32.7]\\
ETH & 10 & 5323 & 4322 & 4142 & 81.19 & 77.81 & 1.66 & 1.59 & [-6.4, 2.1]\\
ETH & 20 & 10640 & 6711 & 6672 & 63.07 & 62.71 & 2.57 & 2.56 & [-3.0, 9.3]\\
SOL & 10 & 2175 & 1337 & 1579 & 61.47 & 72.60 & 2.47 & 2.92 & [-4.6, 18.8]\\
SOL & 20 & 4341 & 2968 & 3177 & 68.37 & 73.19 & 5.48 & 5.87 & [-7.7, 12.0]\\
\bottomrule
\end{tabular}
\end{table}
The BTC gain still leaves most eligible pairs uncovered. The 15,581 available slots could cover at most 4.27\% of the 364,859 true pairs even with no mistakes. \protect\hyperlink{AppendixA}{Appendix~A} separates losses at screening from losses when just one partner per opening is allowed.

\subsection{Why the sampled hour matters}
A burst by one address can create many eligible pairs. If it posts $b$ buys and $a$ sells close together, as many as $ab$ links can qualify. The number of orders is only $a+b$. This simple counting effect gives an active address disproportionate influence over pooled pair recall. In the first BTC test window at 03 UTC on 23 December, one masked address accounts for 142,229 of 191,360 eligible pairs.

\begin{figure}[!htbp]\centering\hypertarget{Figure3}{}\includegraphics[width=.98\linewidth]{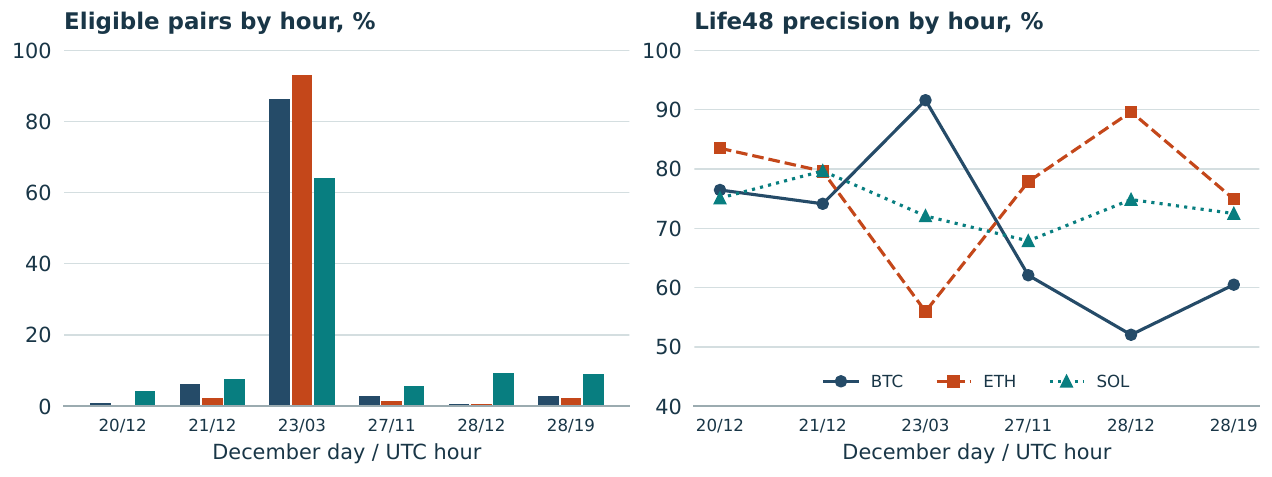}\caption{Each sampled hour contributes one minute of data. Left, its share of all eligible same-address pairs for that asset. Right, the fraction of Life48 links that are correct in that hour at the 20\% quota. Labels give December day and UTC hour.}\end{figure}
\begin{table}[!htbp]\centering
\hypertarget{Table4}{}\caption{Share is the percentage of eligible true pairs from 23 December in the main sample. Out excludes that hour. All covers eight hours, two studied earlier. The other columns give precision (\%) except R, which gives recall (\%).}
\small\setlength{\tabcolsep}{4pt}\medskip
\begin{tabular}{@{}lrrrrrr@{}}
\toprule
Asset & Share & \shortstack[r]{Base\\out} & \shortstack[r]{Life48\\out} & \shortstack[r]{R Life48\\out} & \shortstack[r]{Base\\all} & \shortstack[r]{Life48\\all}\\
\midrule
BTC & 86.4 & 47.20 & 66.30 & 11.72 & 52.43 & 76.77\\
ETH & 93.1 & 71.84 & 78.85 & 13.78 & 63.27 & 64.81\\
SOL & 64.2 & 78.40 & 74.29 & 8.39 & 66.19 & 70.50\\
\bottomrule
\end{tabular}
\end{table}
\protect\hyperlink{Figure3}{Figure~3} and \protect\hyperlink{Table4}{Table~4} explain the wide date intervals. Removing the busiest hour changes the direction of the precision comparison on ETH and SOL. We keep it in the main estimate. Dropping that hour simply because it changes the answer would redefine the market under study. The eight-hour check is also descriptive because of known reuse.

\subsection{How much do the features and the graph contribute?}
To separate the effects of inputs, screening and selection, we compare four variants with Life48 (\protect\hyperlink{Table5}{Table~5}). Basic48 retrains LightGBM on the same sampled pairs with only the ten original features. The other three reuse Life48 scores. Mask12 keeps pairs from the Base lists, One48 keeps the best pair per opening, and Top6 uses the same shortlists of up to six candidates as the neural models. Size uses the Base lists and selects the closest size per opening, breaking ties by the shorter time gap.

We trained seven compact neural models on the same initial windows. Siamese applies the same encoder to both orders and learns their distance. On a graph built from proximity in size and time, SAGE aggregates neighboring orders by averaging their features. The graph attention network (GAT) learns neighbor weights. Its temporal variant (TGAT) also uses time gaps. A temporal graph network (TGN) updates its memory as links arrive. Graph Tr. denotes a graph Transformer, which compares each order with its neighbors by attention. SEAL examines the local graph after removing the tested link. The training sample is small.

\begin{table}[!htbp]\centering
\hypertarget{Table5}{}\caption{At the 20\% quota each contract has three columns giving correct links, pair precision (P, \%) and mean group F1 (B3). \protect\hyperlink{AppendixI}{Appendix~I} describes the neural models.}
\small\setlength{\tabcolsep}{4pt}\medskip
\begin{tabular}{@{}lrrrrrrrrr@{}}
\toprule
Model & BTC & P & B3 & ETH & P & B3 & SOL & P & B3\\
\midrule
Size & 7508 & 48.2 & 0.192 & 5336 & 50.2 & 0.260 & 2916 & 67.2 & 0.240\\
Base & 7973 & 51.2 & 0.214 & 6711 & 63.1 & 0.254 & 2968 & 68.4 & 0.250\\
Basic48 & 12133 & 77.9 & 0.127 & 6680 & 62.8 & 0.241 & 2818 & 64.9 & 0.210\\
Mask12 & 11837 & 76.0 & 0.140 & 7451 & 70.0 & 0.238 & 3449 & 79.5 & 0.215\\
One48 & 8406 & 54.0 & 0.185 & 7110 & 66.8 & 0.253 & 3048 & 70.2 & 0.238\\
Life48 & 12044 & 77.3 & 0.133 & 6672 & 62.7 & 0.235 & 3177 & 73.2 & 0.209\\
Top6 & 11498 & 73.8 & 0.141 & 7687 & 72.2 & 0.239 & 3356 & 77.3 & 0.215\\
Siamese & 8147 & 52.3 & 0.127 & 6025 & 56.6 & 0.235 & 2589 & 59.6 & 0.227\\
SAGE & 8731 & 56.0 & 0.132 & 7425 & 69.8 & 0.233 & 3075 & 70.8 & 0.216\\
GAT & 9094 & 58.4 & 0.129 & 7475 & 70.3 & 0.236 & 2918 & 67.2 & 0.211\\
TGAT & 8842 & 56.7 & 0.133 & 7256 & 68.2 & 0.234 & 2996 & 69.0 & 0.220\\
TGN & 8441 & 54.2 & 0.128 & 7230 & 68.0 & 0.235 & 3141 & 72.4 & 0.217\\
Graph Tr. & 8941 & 57.4 & 0.129 & 6226 & 58.5 & 0.234 & 2920 & 67.3 & 0.219\\
SEAL & 9699 & 62.2 & 0.127 & 7486 & 70.4 & 0.234 & 2989 & 68.9 & 0.217\\
\bottomrule
\end{tabular}
\end{table}
On BTC, Basic48 edges out Life48 in pair precision but trails it in group recovery. The gain over Base therefore cannot be attributed to order lifetimes alone. The comparison with Basic48 tests all extra features together. On SOL, where the full feature set helps relative to Basic48, trimming the pool after scoring improves the result further. The enclosing graph model is competitive on ETH but its lead over Base disappears against Top6. Architecture rankings depend on which pairs reach the scorer.

One48 holds the candidate pool and scores fixed. Allowing multiple matches per later order in Life48 raises BTC precision by 23.35 percentage points and lowers group F1 by 0.0513 (\protect\hyperlink{Table5}{Table~5}). This comparison isolates selection more closely than Base versus Life48, where training, features and candidates also change.

\subsection{Can a precision threshold travel?}
We used four earlier hours for calibration. For each asset and model, isotonic regression converts scores into estimated match frequencies without reversing their order. We select the largest complete set of score levels attaining the target with at least one hundred calibration calls. If none qualifies, we abstain. A target is a requirement on the calibration sample. It has no automatic guarantee on another hour.

\begin{table}[!htbp]\centering
\hypertarget{Table6}{}\caption{The targets of 80\%, 90\% and 95\% apply to calibration precision. Each block reports test results for same-address links as correct/selected pairs, precision (P, \%) and recall (R, \%). A dash means no test links were selected. The same set can meet several targets.}
\small\setlength{\tabcolsep}{4pt}\medskip
\begin{tabular}{@{}lrrrrrrrrrr@{}}
\toprule
Asset & Rule & 80 & P & R & 90 & P & R & 95 & P & R\\
\midrule
BTC & Base & 700/760 & 92.1 & 0.19 & 483/491 & 98.4 & 0.13 & 483/491 & 98.4 & 0.13\\
BTC & Life48 & -- & -- & -- & -- & -- & -- & -- & -- & --\\
BTC & TGAT & -- & -- & -- & -- & -- & -- & -- & -- & --\\
ETH & Base & 3441/4171 & 82.5 & 1.32 & 855/855 & 100.0 & 0.33 & 855/855 & 100.0 & 0.33\\
ETH & Life48 & 444/461 & 96.3 & 0.17 & 444/461 & 96.3 & 0.17 & 444/461 & 96.3 & 0.17\\
ETH & TGAT & -- & -- & -- & -- & -- & -- & -- & -- & --\\
SOL & Base & 1021/1311 & 77.9 & 1.89 & -- & -- & -- & -- & -- & --\\
SOL & Life48 & -- & -- & -- & -- & -- & -- & -- & -- & --\\
SOL & TGAT & 244/440 & 55.5 & 0.45 & 135/250 & 54.0 & 0.25 & -- & -- & --\\
\bottomrule
\end{tabular}
\end{table}
A nearly perfect shortlist may miss almost every true pair. At the ninety percent target Base makes no mistakes among its ETH calls in \protect\hyperlink{Table6}{Table~6}, but it recovers less than one pair in two hundred. The temporal attention model on SOL misses the target by a wide margin. A retrospective sweep using test labels to select a threshold gives Life48 up to 1.58\% recall on ETH at ninety percent precision. That last value is a diagnostic of the ranking, unavailable to an observer choosing a threshold in advance.

\hypertarget{Section7}{}
\section{Reconstruction of address histories}
\subsection{Why the ranking reverses}
On BTC the average group score falls by 0.081. The direction is the same on ETH and SOL (\protect\hyperlink{Table7}{Table~7}). These scores compare every opening with its full address group. They penalize a method that keeps finding partners for the same few orders while leaving the others isolated. The pair metrics in \protect\hyperlink{Table3}{Table~3} have no such penalty.

\begin{table}[!htbp]\centering
\hypertarget{Table7}{}\caption{Mean group F1 (B3) at the 20\% quota. The 95\% intervals give the paired difference (Life48 minus Base) and Life48 pair precision (P, \%) and recall (R, \%).}
\small\setlength{\tabcolsep}{4pt}\medskip
\begin{tabular}{@{}lrrrrr@{}}
\toprule
Asset & Base & Life48 & \shortstack[r]{B3\\gain\\95\%} & \shortstack[r]{P\\95\%} & \shortstack[r]{R\\95\%}\\
\midrule
BTC & 0.214 & 0.133 & [-0.109, -0.047] & [61.1, 88.2] & [2.21, 14.93]\\
ETH & 0.254 & 0.235 & [-0.042, -0.007] & [57.1, 79.7] & [1.83, 14.96]\\
SOL & 0.250 & 0.209 & [-0.054, -0.031] & [71.2, 76.4] & [4.79, 10.29]\\
\bottomrule
\end{tabular}
\end{table}
To see the distinction formally, let $N$ be the number of openings, $K$ the number of selected links and $c$ the number of connected components in one window. The number of independent cycles (cycle rank) is $\beta=K-N+c$. Hence

\[
c=N-K+\beta.
\]
A rule that links each opening to at most one strictly earlier order always gives a forest. The latest vertex on a cycle would need two earlier neighbors. With the same number of links, a rule that permits cycles can leave more components. An extra edge inside a component changes neither its membership nor its score. This identity explains one possible source of fragmentation. It does not isolate a causal mechanism for the observed differences because the ranking rules change too.

\subsection{Can the grouping rule repair fragmentation?}
We rebuilt provisional groups three times (Iter 1 to Iter 3). Each round favored edges connecting smaller components with similar average size and order lifetime. Cover instead gives priority to links that bring isolated orders into a forest. Rare discounts sizes that repeat frequently. Signed joins groups when the combined positive and negative evidence supports a merger. It may stop early. Missing candidate edges carry no weight.

The Herfindahl--Hirschman index (HHI) of concentration is the sum of squared volume shares, computed separately for addresses and inferred groups. We use the opening sizes of orders placed during the window and still present at its end. Larger values indicate that fewer groups account for most of the volume. The absolute difference between the two estimates measures concentration error. This proxy captures fragmentation and merging among surviving openings. It excludes pre-window orders and partial size changes, limiting its use for estimating executable depth.

\begin{table}[!htbp]\centering
\hypertarget{Table8}{}\caption{P is pair precision (\%). B3 and adjusted Rand index (ARI) score address groups. Mix is the percentage of orders in groups spanning addresses. Small and Large give B-cubed recall for addresses with up to ten openings or more than ten. Error is absolute volume concentration error. Signed can stop early.}
\small\setlength{\tabcolsep}{4pt}\medskip
\begin{tabular}{@{}lrrrrrrrrr@{}}
\toprule
Asset & Rule & Flags & P & B3 & ARI & Mix & Small & Large & Error\\
\midrule
BTC & Base & 15581 & 51.2 & 0.214 & 0.059 & 17.8 & 0.404 & 0.100 & 0.167\\
BTC & Life48 & 15581 & 77.3 & 0.133 & 0.029 & 6.9 & 0.337 & 0.050 & 0.401\\
BTC & Iter 1 & 15581 & 53.4 & 0.124 & 0.028 & 7.9 & 0.348 & 0.044 & 0.234\\
BTC & Iter 2 & 15581 & 76.6 & 0.123 & 0.025 & 5.6 & 0.333 & 0.044 & 0.501\\
BTC & Iter 3 & 15581 & 55.4 & 0.119 & 0.027 & 6.8 & 0.336 & 0.041 & 0.280\\
BTC & Cover & 15581 & 53.5 & 0.109 & 0.015 & 17.9 & 0.373 & 0.033 & 0.297\\
BTC & Rare & 15581 & 46.9 & 0.196 & 0.049 & 19.1 & 0.411 & 0.087 & 0.156\\
BTC & Signed & 12247 & 63.1 & 0.146 & 0.044 & 10.7 & 0.335 & 0.059 & 0.396\\
ETH & Base & 10640 & 63.1 & 0.254 & 0.073 & 9.8 & 0.326 & 0.076 & 0.298\\
ETH & Life48 & 10640 & 62.7 & 0.235 & 0.058 & 4.8 & 0.319 & 0.065 & 0.325\\
ETH & Iter 1 & 10640 & 68.0 & 0.238 & 0.065 & 7.4 & 0.326 & 0.065 & 0.301\\
ETH & Iter 2 & 10640 & 61.8 & 0.238 & 0.060 & 6.0 & 0.319 & 0.068 & 0.326\\
ETH & Iter 3 & 10640 & 68.5 & 0.241 & 0.068 & 6.6 & 0.327 & 0.067 & 0.305\\
ETH & Cover & 10640 & 64.3 & 0.237 & 0.055 & 9.7 & 0.330 & 0.063 & 0.359\\
ETH & Rare & 10640 & 58.1 & 0.243 & 0.062 & 13.0 & 0.328 & 0.068 & 0.267\\
ETH & Signed & 9096 & 73.8 & 0.265 & 0.094 & 7.3 & 0.328 & 0.086 & 0.311\\
SOL & Base & 4341 & 68.4 & 0.250 & 0.135 & 12.1 & 0.322 & 0.093 & 0.159\\
SOL & Life48 & 4341 & 73.2 & 0.209 & 0.066 & 6.4 & 0.308 & 0.059 & 0.171\\
SOL & Iter 1 & 4341 & 67.0 & 0.204 & 0.053 & 4.8 & 0.315 & 0.054 & 0.160\\
SOL & Iter 2 & 4341 & 74.2 & 0.208 & 0.064 & 6.2 & 0.308 & 0.058 & 0.173\\
SOL & Iter 3 & 4341 & 69.1 & 0.207 & 0.060 & 5.2 & 0.316 & 0.056 & 0.158\\
SOL & Cover & 4341 & 69.0 & 0.208 & 0.055 & 9.9 & 0.322 & 0.055 & 0.156\\
SOL & Rare & 4341 & 68.3 & 0.245 & 0.133 & 13.9 & 0.325 & 0.090 & 0.103\\
SOL & Signed & 3406 & 79.7 & 0.246 & 0.128 & 8.9 & 0.316 & 0.089 & 0.163\\
\bottomrule
\end{tabular}
\end{table}
\protect\hyperlink{Table8}{Table~8} exposes a trade-off that a pair score hides. Life48 puts fewer orders into mixed components on every asset but leaves more histories divided. Its estimate of volume concentration also deteriorates. Signed improves the mean group score on ETH relative to Base while spending fewer edges. The same rule loses to Base on BTC and SOL. Repeated updates need not converge, as the alternating BTC hit rates suggest.

\subsection{Does the reversal occur in the same windows?}
Pooled precision weights windows by their quota. Mean group F1 weights windows equally. We therefore paired Life48 and Base within each primary window. Within dates we pooled links for precision and averaged window F1. The date comparison gives these daily results equal weight. \protect\hyperlink{Table9}{Table~9} keeps the original pooled estimate alongside these retrospective checks.

\begin{table}[!htbp]\centering
\hypertarget{Table9}{}\caption{Life48 minus Base. Pair precision P in percentage points, group F1 in score units. Pool combines links, win and day give equal weight to windows and dates. The two Both columns count windows and dates with strictly higher P and lower F1 together. Min and max omit one date at a time from pooled P.}
\small\setlength{\tabcolsep}{4pt}\medskip
\begin{tabular}{@{}lrrrrrrrrr@{}}
\toprule
Asset & \shortstack[r]{P\\pool} & \shortstack[r]{P\\win} & \shortstack[r]{P\\day} & \shortstack[r]{F1\\win} & \shortstack[r]{F1\\day} & \shortstack[r]{Both\\win} & \shortstack[r]{Both\\day} & \shortstack[r]{P\\min} & \shortstack[r]{P\\max}\\
\midrule
BTC & +26.13 & +20.48 & +22.14 & -0.0806 & -0.0716 & 16/18 & 5/5 & +19.10 & +28.80\\
\midrule
ETH & -0.37 & +2.58 & +4.00 & -0.0183 & -0.0208 & 8/18 & 4/5 & -1.85 & +7.01\\
\midrule
SOL & +4.81 & -1.13 & -0.28 & -0.0411 & -0.0412 & 5/18 & 2/5 & -4.11 & +8.30\\
\bottomrule
\end{tabular}
\end{table}
Only BTC retains a precision gain under all three weightings and all five omissions. The hour on 23 December accounts for 86.4\% of eligible true BTC pairs but only 6,780 of 15,581 selections. Without that date the gain is 19.10 points and the change in mean group F1 is -0.0797. On ETH and SOL the pooled sign reverses with equal window or date weights. Addresses can recur, and the contracts share observation times. These counts describe consistency within the sample. Resampling five dates cannot quantify uncertainty for a new month.

\subsection{What remains with perfect pair labels?}
We fixed a retrospective control protocol before computing \protect\hyperlink{Table10}{Table~10}, after seeing the primary results. We kept every opening and used the hidden addresses to retain only true links. Starting with isolated orders, we compared the true links surviving each candidate limit with the full set allowed by side and time. For each set we also took up to $K$ true links per window, shortest time gap first. Ties use the stored index of the later opening, then the earlier one, both ascending. This ordering tests one allocation of a scarce budget. It does not optimize the partition.

\begin{table}[!htbp]\centering
\hypertarget{Table10}{}\caption{Mean group F1 over 18 windows per contract. Solo leaves all orders isolated. Each block gives total true links, F1 using all those links and F1(K) using only the shortest gaps. The limits of 12 and 48 apply per query. The last block retains every eligible true pair.}
\small\setlength{\tabcolsep}{4pt}\medskip
\begin{tabular}{@{}lrrrrrrrrrr@{}}
\toprule
Asset & Solo & \shortstack[r]{12\\links} & \shortstack[r]{12\\F1} & \shortstack[r]{12\\F1(K)} & \shortstack[r]{48\\links} & \shortstack[r]{48\\F1} & \shortstack[r]{48\\F1(K)} & \shortstack[r]{All\\links} & \shortstack[r]{All\\F1} & \shortstack[r]{All\\F1(K)}\\
\midrule
BTC & 0.0682 & 49880 & 0.2513 & 0.1171 & 98518 & 0.2871 & 0.1073 & 364859 & 0.3229 & 0.1062\\
\midrule
ETH & 0.1915 & 36805 & 0.4309 & 0.2307 & 68885 & 0.4777 & 0.2262 & 261034 & 0.5077 & 0.2265\\
\midrule
SOL & 0.1682 & 21547 & 0.5054 & 0.2046 & 33739 & 0.5554 & 0.2031 & 54155 & 0.5782 & 0.2032\\
\bottomrule
\end{tabular}
\end{table}
All three sets filled the quota in all 54 windows without a false link. With no limit on the number selected, even all eligible true BTC links give only 0.323 against 1 for the address partition itself. With the quota, adding candidates can lower F1 because short gaps concentrate selections in already connected groups. This is a reference without false mergers. A false link can sometimes increase F1, as the example below shows.

\subsection{Replacing cycles and changing the concentration weights}
Forest scans the Life48 ranking in descending order and accepts a link only when it joins distinct components, stopping at $K$. This is a truncated maximum-weight version of Kruskal's algorithm, closely related to single linkage \cite{gower}. Our test concerns the empirical consequences of this classical rule. It optimizes neither group F1 nor concentration error directly. \protect\hyperlink{Table11}{Table~11} reuses primary windows that motivated the analysis.

\begin{table}[!htbp]\centering
\hypertarget{Table11}{}\caption{Primary windows, retrospective. Hits/K counts correct links out of all selections. Cycles sums cycle ranks and Share divides this sum by total selections. Group F1, the percentage of orders in mixed groups and absolute HHI errors are window means. Size uses opening size and unit counts each surviving opening once.}
\small\setlength{\tabcolsep}{4pt}\medskip
\begin{tabular}{@{}lrrrrrrrr@{}}
\toprule
Asset & Rule & Hits/K & Cycles & \shortstack[r]{Share\\(\%)} & F1 & \shortstack[r]{Mix\\(\%)} & \shortstack[r]{Error\\size} & \shortstack[r]{Error\\unit}\\
\midrule
BTC & Base & 7973/15581 & 0 & 0.0 & 0.2139 & 17.76 & 0.1667 & 0.0505\\
BTC & Life48 & 12044/15581 & 9409 & 60.4 & 0.1333 & 6.89 & 0.4011 & 0.0357\\
BTC & Forest & 8846/15581 & 0 & 0.0 & 0.2517 & 17.47 & 0.0955 & 0.1081\\
\midrule
ETH & Base & 6711/10640 & 0 & 0.0 & 0.2536 & 9.78 & 0.2981 & 0.0332\\
ETH & Life48 & 6672/10640 & 6805 & 64.0 & 0.2353 & 4.77 & 0.3251 & 0.0335\\
ETH & Forest & 7307/10640 & 0 & 0.0 & 0.2807 & 12.43 & 0.2656 & 0.0306\\
\midrule
SOL & Base & 2968/4341 & 0 & 0.0 & 0.2497 & 12.12 & 0.1595 & 0.0328\\
SOL & Life48 & 3177/4341 & 2682 & 61.8 & 0.2087 & 6.37 & 0.1713 & 0.0338\\
SOL & Forest & 3097/4341 & 0 & 0.0 & 0.2626 & 10.71 & 0.1515 & 0.0320\\
\bottomrule
\end{tabular}
\end{table}
Over three fifths of Life48 selections on each contract join orders already connected at insertion. A four-edge cycle uses one such selection even though any of its four edges could later be removed without splitting the group. Forest beats Base on pair precision and mean group F1 across the three contracts. Against Life48, it puts more orders into mixed groups everywhere and sacrifices many correct BTC links.

All 54 windows contain surviving openings. Weighting each survivor equally changes the target to concentration by order count. On BTC Forest then has the largest error of the three methods, despite having the smallest error with size weights. The two estimates concern a cohort of new orders. Neither measures executable liquidity across the whole book.

\subsection{How a single link changes the partition}
Suppose a proposed link joins two previously separate components of sizes $a$ and $b$. Address $j$ has $x_j$ orders in the first component and $y_j$ in the second, out of $n_j$ in the entire window of $N$ orders. Write $P$ and $R$ for the mean group precision and recall of \protect\hyperlink{Section3}{Section~3}. Joining these components changes the two means as follows.

\[
\Delta P=-\frac{ab}{N(a+b)}\sum_j\left(\frac{x_j}{a}-\frac{y_j}{b}\right)^2\leq 0,\qquad \Delta R=\frac{2}{N}\sum_j\frac{x_jy_j}{n_j}\geq 0.
\]
To see this, replace $x_j^2/a+y_j^2/b$ in the precision sum by $(x_j+y_j)^2/(a+b)$ and complete the square. In the recall sum both terms have denominator $n_j$, leaving only the cross product. Both sums are divided by $N$. With $P'=P+\Delta P$ and $R'=R+\Delta R$, comparing reciprocals of the harmonic means gives a criterion for improvement

\[
F'_w>F_w \quad\Longleftrightarrow\quad PP'\Delta R>-RR'\Delta P.
\]
If a path already exists, neither quantity changes. We checked these identities and the improvement criterion in 6,692 cases with two to five orders, binary labels and bipartite links. Consider four equal orders that all survive, alternating in side and arriving in the order $X_1,Y_1,X_2,Y_2$ within two seconds. The letters denote addresses. Suppose the first two orders form one group and the last two another. Each group is already mixed. Adding the false link between $Y_1$ and $X_2$ leaves precision at one half and raises recall from one half to one. Group F1 rises from $1/2$ to $2/3$.

For shares $u$ and $v$ of surviving volume, merging raises the estimated HHI by $(u+v)^2-u^2-v^2=2uv$. In this example the initial estimate equals the true HHI of $1/2$ by coincidence. The merger raises the estimate to one. A false link has improved the group score and worsened the concentration estimate.

\subsection{Deletion and shared credit}
Let $E$ be the selected links and $Q(S)$ the B-cubed F1 of the components induced by $S\subseteq E$, keeping every opening. We measure the effect of deleting $e$ and its Shapley value over uniformly random orderings $\pi$. The set $S_\pi(e)$ contains links before $e$ in the ordering. A positive $I_e$ means that removing link $e$ lowers the group score. The value $\phi_e$ averages the gain from adding that link at different stages of reconstruction.

\[
I_e=Q(E)-Q(E\setminus\{e\}),\qquad \phi_e=\mathbb E_\pi\!\left[Q(S_\pi(e)\cup\{e\})-Q(S_\pi(e))\right].
\]
Only a bridge can have a nonzero deletion effect. Yet on a four-edge cycle from a single address, each link contributes when it arrives early. With just these four orders, the empty graph scores $2/5$ and the cycle scores one. Symmetry gives every edge a Shapley value of $3/20$, although all four deletion effects are zero. In general the marginal gains telescope to $Q(E)-Q(\varnothing)$. Neither diagnostic can be computed from an anonymous test stream alone.

\subsection{Why a correct link may change little}
Series A and B each contain 15 windows per asset in the same five hours on 29--31 December. We fixed the A protocol before scoring. The merger penalty (Penalty) had to raise mean group F1 while losing at most two percentage points of precision against Life48. Only SOL met both conditions at the point estimates, and its interval extends beyond the allowed loss (\protect\hyperlink{Table63}{Table~63}).

In series A, remove each selected link in turn and restore it before the next test. \protect\hyperlink{Figure4}{Figure~4} separates links by correctness and by whether their removal disconnects a component. On BTC, 14,534 of the 16,121 correct links leave every group intact. All correct bridges help the group score in this sample. Of the 1,174 false bridges, 867 also raise the score. A positive contribution can reflect an earlier error that put orders from the same address into two different mixed groups. The aggregates do not identify how often the same bridge both helps grouping and worsens HHI error.

\begin{figure}[!htbp]\centering\hypertarget{Figure4}{}\includegraphics[width=.98\linewidth]{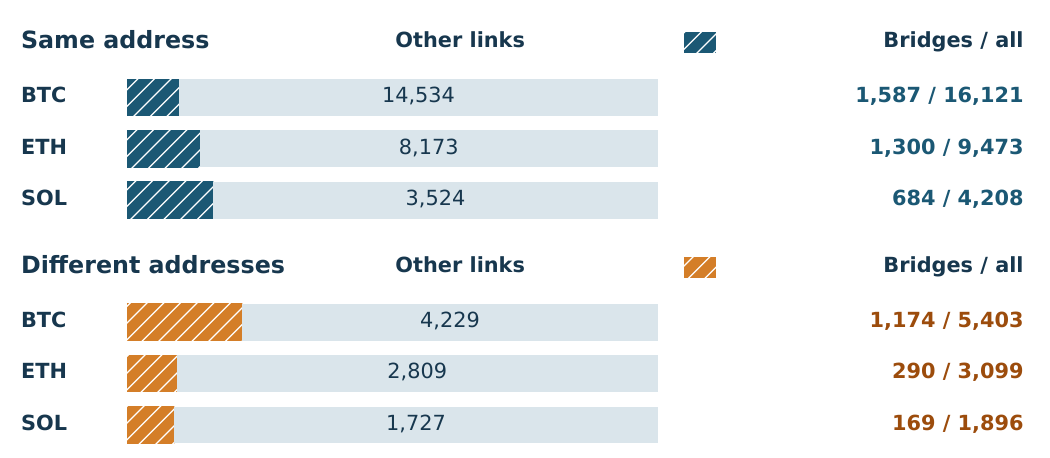}\caption{Which Life48 links hold a group together? Removing a bridge splits the group. Counts show bridges out of all links joining orders from the same address (top) or different addresses (bottom). Each deletion is tested separately in series A.}\end{figure}
After inspecting A we designed a second ranking and fixed the variants before scoring B. The four calibration windows on 17--18 December also supplied its training labels. A and B use disjoint time slots but share dates and potentially addresses. We compare learning from pair labels alone (Pairs) with adding feature attributions and a reward for improving groups (Joint). \protect\hyperlink{AppendixK}{Appendix~K} examines each addition separately.

\begin{table}[!htbp]\centering
\hypertarget{Table12}{}\caption{Series B. At the same quota K per window we compare correct links out of K, pair precision and recall (\%), mean B-cubed F1 for groups and mean absolute error in volume concentration (HHI). Higher F1 and lower error indicate better reconstruction.}
\small\setlength{\tabcolsep}{4pt}\medskip
\begin{tabular}{@{}lrrrrrr@{}}
\toprule
Asset & Rule & Hits/K & P & R & B-cubed & HHI error\\
\midrule
BTC & Life48 & 14619/19657 & 74.37 & 4.26 & 0.1205 & 0.2545\\
BTC & Forest & 11161/19657 & 56.78 & 3.25 & 0.2335 & 0.0993\\
BTC & Pairs & 15755/19657 & 80.15 & 4.59 & 0.1164 & 0.2166\\
BTC & Joint & 15784/19657 & 80.30 & 4.60 & 0.1189 & 0.2561\\
\midrule
ETH & Life48 & 9090/11957 & 76.02 & 6.05 & 0.1815 & 0.2816\\
ETH & Forest & 8365/11957 & 69.96 & 5.57 & 0.2417 & 0.1601\\
ETH & Pairs & 10600/11957 & 88.65 & 7.05 & 0.1842 & 0.2311\\
ETH & Joint & 10605/11957 & 88.69 & 7.06 & 0.1868 & 0.3045\\
\midrule
SOL & Life48 & 4497/6087 & 73.88 & 6.66 & 0.1605 & 0.1390\\
SOL & Forest & 4565/6087 & 75.00 & 6.76 & 0.2268 & 0.1117\\
SOL & Pairs & 5550/6087 & 91.18 & 8.22 & 0.1688 & 0.1297\\
SOL & Joint & 5603/6087 & 92.05 & 8.30 & 0.1677 & 0.1345\\
\bottomrule
\end{tabular}
\end{table}
\protect\hyperlink{Table12}{Table~12} shows what the extra paths cost. On BTC and ETH the forest accepts many more wrong pairs, yet recovers more of the partition and brings estimated concentration closer to the address benchmark. On SOL all three point estimates improve. The forest spends its quota reaching more orders. Its advantage for grouping survives even when the replacement order is shuffled in series A.

The cost in mixed membership persists in B. On BTC the mean share of orders in groups spanning addresses rises from 6.55\% for Life48 to 17.22\% for Forest.

In B, Joint improves on Pairs by 0.15, 0.04 and 0.87 percentage points of precision on BTC, ETH and SOL. All three intervals include zero (\protect\hyperlink{Table66}{Table~66}). Mean absolute size-weighted HHI error increases by 0.0395, 0.0734 and 0.0048 respectively. ETH shows gains in group F1 for Joint and in precision for feature attributions alone (Feature). These are different contrasts. The main precision gain comes from reranking, with uncertain additional gains from explanations.

\hypertarget{Section8}{}
\section{Simulated markets and the limits of identification}
\subsection{What the simulator makes observable}
The exchange records identify the address behind an order. To learn how identification depends on a known strategy, we also run a market where each program has an assigned role. The engine is shared by the controlled experiments, but the population and prediction targets vary. The four-dealer reference market provides the example in \protect\hyperlink{Figure5}{Figure~5}. Appendices B and C detail the tests with known roles.

We simulate trading in one asset on two virtual venues, each with its own order book and balances. An external reference price moves in random steps and guides the dealers. Resting orders determine the best bid and ask. Their average is the midpoint. A purchase can exhaust the cheapest offer and raise the midpoint of the book while the reference stays put. Trades never feed back into the reference. Both venues charge zero fees in these experiments.

The simulator uses a discrete-event clock that jumps to the next event. Events scheduled for the same instant run in the order in which they entered the queue. Observing a price, deciding what to quote, receiving the order at the exchange and reporting a fill to the dealer are separate events. Another trader can take the available offer between the observation and the order's arrival.

A tick is the smallest price step and a lot is the unit of order size. The exchange checks available funds or assets. An incoming buy takes the lowest eligible ask first, a sell the highest eligible bid. At a given price the oldest resting order trades first, at its own price. A partial fill leaves the displayed remainder in place. An order can consume several levels within its limits. A resting limit order ties up cash or assets until execution, cancellation or expiry.

A dealer leaves a quote alone if its price and remaining size still match the plan. To change either, it cancels the order and submits a new one, losing its place. The replacement is post-only. If it would trade immediately, the exchange rejects it. A dealer trying to refresh both sides can therefore end up displaying only one.

Arbitrageurs trade on price discrepancies. In \protect\hyperlink{Figure5}{Figure~5} an arbitrageur can observe a price change before a dealer (market maker) learns of the fill. The research model only reads the event log.

\begin{figure}[!htbp]\centering\hypertarget{Figure5}{}\includegraphics[width=.98\linewidth]{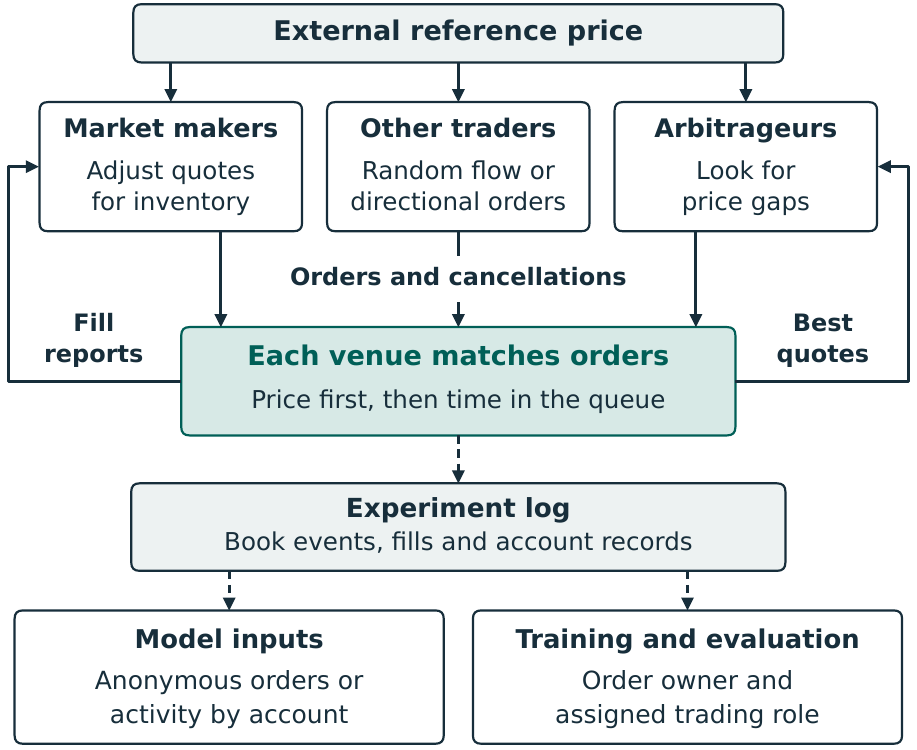}\caption{Solid arrows show trading and feedback. Dashed arrows show data for analysis. Local arbitrage uses the reference price, while cross-venue arbitrage compares quotes across exchanges.}\end{figure}
\begin{quote}\noindent The internal event log records time and sequence, submissions and rejections, openings, size changes, reasons for removal, trade counterparties and the inputs to dealer decisions. A private snapshot shows outstanding orders and owners, balances, reserves and the reference. For the pair test we extract orders that actually joined the primary book.\end{quote}
\subsection{Why a dealer moves both prices}
Each of the four dealers in the reference simulation has a random timer that requests a review about five times a second. A fill report can also trigger a review. The dealer skips requests while an update is pending. A review starts with the latest reference and the inventory known from primary venue reports. Under the standard rule in \protect\hyperlink{AppendixI}{Appendix~I}.1, the center of the quotes follows the reference. A jump since the last observation can widen the spread. Excess inventory pushes the center down, a shortfall pushes it up, and larger imbalances reduce the desired size on both sides.

Suppose the reference has stayed steady and a purchase raises reported inventory from the target of 24 lots to 26. The dealer lowers both prices by two ticks and cuts each intended order from four lots to three. The dealer also tries to sell on the second venue. This hedge can reduce total exposure if it fills, but the next quote calculation still uses inventory on the primary venue alone.

Background orders seek immediate execution or expire. Directional flow switches sides in runs. One arbitrageur compares quotes with the reference, two trade across venues in opposite sequences and face execution risk on the second leg (\protect\hyperlink{AppendixB}{Appendix~B} and \protect\hyperlink{AppendixI}{Appendix~I}).

\subsection{Can we distinguish dealers who behave alike?}
In the shared setting they use the same size and offset. In the distinct setting each dealer has a fixed individual size and one of seven offsets. Their inventory still moves quote centers. We keep a separate classifier fixed across both settings and vary the number of dealers. Its target is a shared simulated account, including other active accounts. The next test varies the background population (many), communication delay (micro, seconds), quote size (random), reference price update rate (quiet, volatile) or path (trend, crash, rebound).

\begin{table}[!htbp]\centering
\hypertarget{Table13}{}\caption{Correct/proposed same-account links for shared or individual dealer quotes. P is precision (\%) and B3 is mean group F1 over eight paired runs.}
\small\setlength{\tabcolsep}{4pt}\medskip
\begin{tabular}{@{}lrrrrrr@{}}
\toprule
Dealers & Shared & P & B3 & Distinct & P & B3\\
\midrule
2 & 1007/1374 & 73.3 & 0.209 & 1394/1500 & 92.9 & 0.194\\
5 & 880/1771 & 49.7 & 0.171 & 1835/1957 & 93.8 & 0.159\\
10 & 738/2369 & 31.2 & 0.136 & 2133/2465 & 86.5 & 0.164\\
20 & 665/3719 & 17.9 & 0.097 & 2971/3621 & 82.0 & 0.174\\
50 & 630/7559 & 8.3 & 0.061 & 4495/5660 & 79.4 & 0.167\\
\bottomrule
\end{tabular}
\end{table}
\begin{figure}[!htbp]\centering\hypertarget{Figure6}{}\includegraphics[width=.98\linewidth]{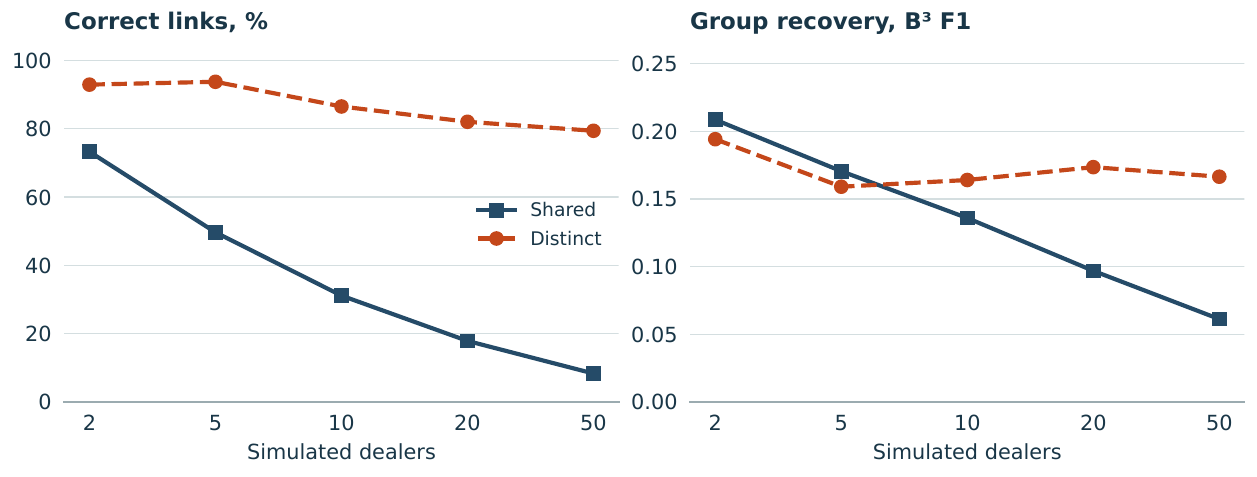}\caption{Simulated dealers share quote sizes and offsets or use individual settings. Left, same-account link precision. Right, recovery of account groups.}\end{figure}
\protect\hyperlink{Table13}{Table~13} and \protect\hyperlink{Figure6}{Figure~6} show two very different consequences of adding dealers. When quote signatures are shared, correct links become scarce. Distinct sizes keep precision high even in the most crowded setting. Giving each dealer a persistent size makes the simulation easier by construction. The comparison diagnoses a modeling assumption. It gives no estimate of the number of dealers on the exchange.

\begin{table}[!htbp]\centering
\hypertarget{Table14}{}\caption{Ten dealers, eight runs. Active is the mean count of accounts placing orders. The many setting allows 1,000 background accounts. P is same-account precision (\%) and B3 is mean group F1.}
\small\setlength{\tabcolsep}{4pt}\medskip
\begin{tabular}{@{}lrrrr@{}}
\toprule
Setting & Active & Hits/flags & P & B3\\
\midrule
standard & 106.5 & 1995/3410 & 58.5 & 0.098\\
many & 282.8 & 2021/3406 & 59.3 & 0.235\\
micro & 106.9 & 2025/3449 & 58.7 & 0.097\\
seconds & 107.0 & 431/895 & 48.2 & 0.330\\
quiet & 106.8 & 1759/2639 & 66.7 & 0.124\\
volatile & 106.0 & 2551/4841 & 52.7 & 0.069\\
trend & 106.8 & 2330/3852 & 60.5 & 0.087\\
crash & 106.1 & 1462/3280 & 44.6 & 0.100\\
rebound & 106.1 & 1831/3246 & 56.4 & 0.102\\
random & 106.5 & 985/5664 & 17.4 & 0.064\\
\bottomrule
\end{tabular}
\end{table}
In \protect\hyperlink{Table14}{Table~14}, randomizing the size at each dealer update sharply lowers precision. With long delays we see fewer proposals and a higher group score. Shorter histories are easier to cover and a singleton is already a complete group when an address appears only once. Changes in group F1 must therefore be read alongside the number and activity of participants.

The controlled experiment is a test of identifiability under particular rules. The exchange may contain several algorithms behind one address and several addresses controlled by one firm. Even a perfectly reconstructed address partition would leave those distinctions unresolved.

A separate test varies the cues that explain pair scores in the exchange data (\protect\hyperlink{AppendixK}{Appendix~K}). Randomizing quoted sizes sharply reduces precision. A delayed copy of one dealer creates a different ambiguity. Of 2,147 selected pairs involving the copy, 1,166 span accounts. The simulation demonstrates how two traders can share a recognizable pattern without sharing an identity.

\hypertarget{Section9}{}
\section{Liquidity under stress}
\subsection{Address profiles conditional on known groups}
We now restore the address field. This changes the unit of analysis from a pair of openings to the activity of one address in a window. In the grouped experiments we ask whether current actions reveal prior two-sided quoting. The later continuity test instead asks whether a provider remains present. Both rely on the observed grouping. Neither evaluates histories generated by a link predictor. Two-sided quoting means posting both buy and sell orders. For the historical profile we require activity on both sides and repeated simultaneous presence near the midpoint (\protect\hyperlink{AppendixD}{Appendix~D}).

A synchronized session covers the same part of an hour for all three contracts. In 32 such sessions the full model (F) improves on the size and timing baseline (B) by adding features for repricing, replacement and volume recovery. Here a signal selects one address in one window. Base and Life48 selected pairs of orders. Simple counts of buys and sells are strong competitors. A temporal convolutional neural network (CNN) looks for short patterns in each address's activity. It often matches a model that also uses neighbors, defined as addresses posting orders in a common second. Preserving address activity and market-wide bursts reproduces much of the density of this shared-second graph (the fraction of possible links present). Appendices D--F include tests on addresses absent from training.

\subsection{What changed during the declines?}
The broader screen covered 44 sessions and yielded four nonoverlapping five-minute declines on two dates. We selected them by the equal-weight mean return of the three contract midpoints. The cutoff was a fall of at least 0.5\%. The most pronounced episode in this screen began at 15:17:20 UTC on 19 December. \protect\hyperlink{AppendixG}{Appendix~G} gives the screening procedure, the trade-based comparison and the control windows.

We extended the order-status replay across hour boundaries using additional verified archive blocks. Phase A covers minutes -30 to -10 from onset, B covers -10 to -1, C the last minute, D the five-minute decline, E the next five minutes and F the following 25 minutes. The second event in the 15:00 UTC hour on 19 December lacks the final 40 seconds of F. We sample every 20 seconds, counting an address as persistent within a phase if it has quotes on both sides within ten basis points (0.1\% of the midpoint) on at least half the snapshots. This definition has no opening-count filter. The reference cohort is fixed in phase B.

\begin{table}[!htbp]\centering
\hypertarget{Table15}{}\caption{Four declines by UTC day, hour and onset second. Order rates are per second. Fractions track two-sided addresses from B during (D) and after (E) each fall. HHI is median near-mid volume concentration in D, scaled by 10,000.}
\small\setlength{\tabcolsep}{4pt}\medskip
\begin{tabular}{@{}lrrrrrrrr@{}}
\toprule
Asset & Day/hr & Sec & Return\% & Before/s & Fall/s & During & After & HHI\\
\midrule
BTC & 19/15 & 1040 & -1.20 & 739.2 & 926.8 & 32/166 & 113/166 & 1198\\
BTC & 19/15 & 1520 & -0.53 & 924.0 & 704.9 & 31/32 & 28/32 & 1005\\
ETH & 19/15 & 1040 & -1.72 & 586.5 & 846.2 & 15/73 & 30/73 & 1234\\
ETH & 19/15 & 1520 & -0.42 & 824.7 & 586.5 & 19/19 & 18/19 & 1454\\
SOL & 19/15 & 1040 & -1.57 & 287.2 & 366.1 & 16/35 & 28/35 & 1539\\
SOL & 19/15 & 1520 & -0.61 & 366.8 & 271.7 & 18/19 & 18/19 & 1244\\
BTC & 22/15 & 480 & -0.45 & 545.1 & 659.2 & 76/164 & 85/164 & 659\\
ETH & 22/15 & 480 & -0.66 & 388.8 & 516.8 & 100/141 & 79/141 & 1388\\
SOL & 22/15 & 480 & -0.40 & 143.1 & 216.2 & 28/38 & 28/38 & 652\\
BTC & 19/03 & 980 & -0.36 & 584.5 & 508.1 & 150/151 & 132/151 & 726\\
ETH & 19/03 & 980 & -0.81 & 518.6 & 511.4 & 127/163 & 87/163 & 1645\\
SOL & 19/03 & 980 & -0.76 & 177.8 & 189.2 & 28/30 & 24/30 & 785\\
\bottomrule
\end{tabular}
\end{table}
\begin{figure}[!htbp]\centering\hypertarget{Figure7}{}\includegraphics[width=.98\linewidth]{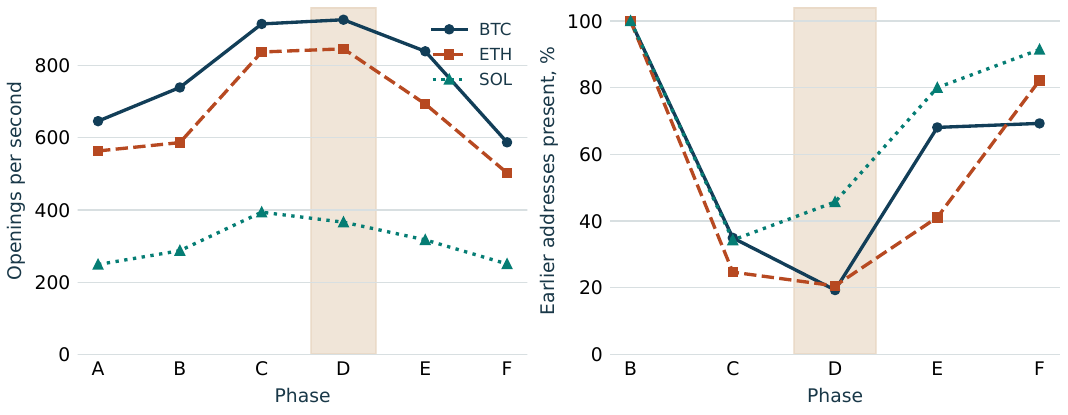}\caption{Decline from 15:17:20 UTC on 19 December (shaded). Left, orders per second. Right, the share of phase B addresses quoting on both sides in each phase.}\end{figure}
During the largest decline the BTC cohort contracts sharply even as submissions accelerate (\protect\hyperlink{Figure7}{Figure~7}). Many earlier addresses meet the criterion again in E. The later fall in that hour starts from a much smaller cohort and shows little further attrition (\protect\hyperlink{Table15}{Table~15}). The surrounding phases overlap. A moving midpoint can leave a resting order outside the band without any cancellation. These data identify a change in near-market availability, not a decision to exit or advance warning of the decline.

\subsection{Does stress also change link prediction?}
We revisit all four declines selected in \protect\hyperlink{AppendixG}{Appendix~G}. For each event we compare twenty seconds beginning six minutes before onset with twenty seconds beginning 140 seconds after onset. This is a local check. The earlier window for the second event in the 15:00 UTC hour on 19 December falls inside the first decline. Three events share one date. We make no independent-event significance claim.

\begin{table}[!htbp]\centering
\hypertarget{Table16}{}\caption{Same-address links before and during four declines. Correct/selected pairs and precision (P, \%) pool events. Group F1 (B3) averages windows, each at the 20\% quota.}
\small\setlength{\tabcolsep}{4pt}\medskip
\begin{tabular}{@{}lrrrrrrr@{}}
\toprule
Asset & Model & Before & During & P-pre & P-in & B3-pre & B3-in\\
\midrule
BTC & Base & 6536/12419 & 5279/9510 & 52.63 & 55.51 & 0.173 & 0.171\\
BTC & Life48 & 7963/12419 & 6532/9510 & 64.12 & 68.69 & 0.082 & 0.094\\
ETH & Base & 7433/11314 & 5543/8478 & 65.70 & 65.38 & 0.151 & 0.165\\
ETH & Life48 & 6677/11314 & 4974/8478 & 59.02 & 58.67 & 0.090 & 0.105\\
SOL & Base & 2776/4438 & 2325/3676 & 62.55 & 63.25 & 0.186 & 0.174\\
SOL & Life48 & 3327/4438 & 2790/3676 & 74.97 & 75.90 & 0.102 & 0.095\\
\bottomrule
\end{tabular}
\end{table}
The direction of the change in precision is not uniform across assets in \protect\hyperlink{Table16}{Table~16}. A change in the amount of quoting during stress does not tell us how easily we can associate the resulting orders. Those questions have different denominators.

\subsection{Will a provider still be there?}
We reserved twelve hourly segments for additional tests. To evaluate risk of first absence, we use the area under the receiver operating characteristic curve (ROC AUC). It measures how well the model ranks addresses that disappear by the horizon above those that remain. In each reserved hour, we start at second 440 and follow the first window's eligible addresses, including those subsequently inactive. We ask whether an address has simultaneous near-mid orders at a later horizon. Separately, among those present now, we measure time to first absence on a one-second grid. All cases are followed for 300 seconds. A participant can leave and return between grid points.

\begin{table}[!htbp]\centering
\hypertarget{Table17}{}\caption{Two-sided quoting. All grids and End track initially present addresses. Cases counts endpoint presence among all eligible addresses. State and Fit count hits for current state and logistic forecasts. AUC assesses first-absence predictions.}
\small\setlength{\tabcolsep}{4pt}\medskip
\begin{tabular}{@{}lrrrrrrrr@{}}
\toprule
Asset & Sec & \shortstack[r]{All\\grids} & End & Cases & Flags & State & Fit & AUC\\
\midrule
BTC & 1 & 334/340 & 334 & 352/912 & 232 & 227 & 228 & 0.616\\
BTC & 60 & 214/340 & 330 & 357/912 & 232 & 229 & 225 & 0.675\\
BTC & 300 & 142/340 & 326 & 358/912 & 232 & 225 & 224 & 0.686\\
ETH & 1 & 219/237 & 219 & 223/622 & 160 & 153 & 153 & 0.486\\
ETH & 60 & 142/237 & 225 & 250/622 & 160 & 159 & 134 & 0.511\\
ETH & 300 & 99/237 & 219 & 245/622 & 160 & 153 & 144 & 0.562\\
SOL & 1 & 209/214 & 209 & 212/432 & 112 & 110 & 111 & 0.601\\
SOL & 60 & 131/214 & 197 & 205/432 & 112 & 103 & 104 & 0.518\\
SOL & 300 & 79/214 & 197 & 211/432 & 112 & 105 & 105 & 0.555\\
\bottomrule
\end{tabular}
\end{table}
\begin{figure}[!htbp]\centering\hypertarget{Figure8}{}\includegraphics[width=.98\linewidth]{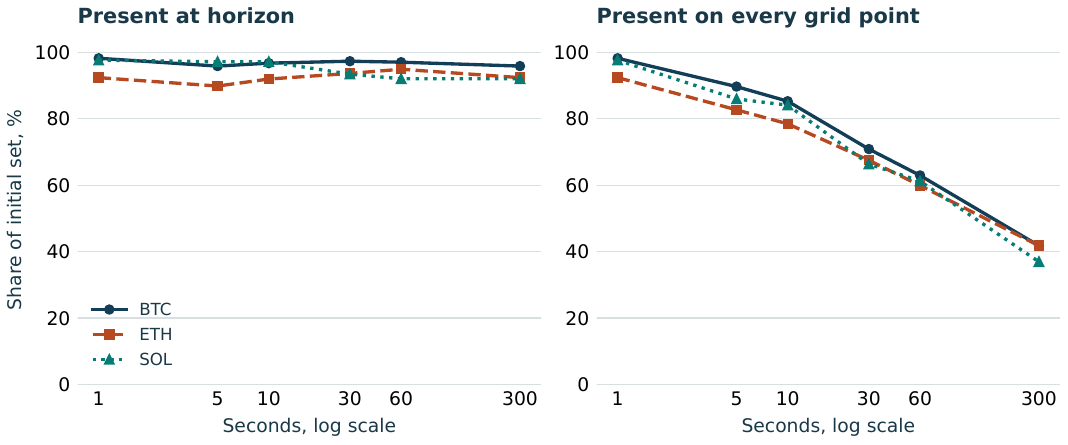}\caption{Of addresses initially quoting on both sides near the midpoint, what fraction do so at the horizon (left) or every second up to it (right)?}\end{figure}
The two curves separate rapidly (\protect\hyperlink{Figure8}{Figure~8}). On BTC most initial addresses are visible five minutes later, but fewer than half remain visible on every sampled second. The richer endpoint predictor fails to beat the simple state rule consistently (\protect\hyperlink{Table17}{Table~17}).

In the controlled withdrawal experiments the relevant counterfactual is observable. We replay the same initial path with a dealer enabled or disabled. Removing the largest displayed supplier leaves a greater mean deficit at the original prices than removing the most central dealer in the trade graph. The original prices and the new best prices can give opposite impressions of recovery. \protect\hyperlink{AppendixC}{Appendix~C} separates these quantities.

\hypertarget{Section10}{}
\section{Discussion}
\subsection{Which error matters?}
The two masked tests answer a different question from classifying an address that is already known. Given a fixed effort, a researcher checking examples might choose high-scoring pairs even when many come from one history. A researcher estimating concentration needs to know which histories remain split. The same choice of model can improve the first calculation and harm the second. A reconstruction should therefore report both the edge budget and a loss defined on the intended network quantity.

Inference from a book becomes harder as the claim moves from a single observation to an entire trading history. The snapshot classifier can recognize a likely dealer order without identifying its owner. The pair model must choose one particular earlier order. Reconstructing a dealer's market share requires many such decisions to be correct, especially for large orders. Neither model recovered enough information to support that attribution.

The liquidity experiments explain why the distinction matters. A dealer who repeatedly replaces a small order can supply substantial traded volume while displaying little at any one time. Likewise, a book can regain depth at new prices while a trader's original price limit still binds. The simulator lets us measure these differences because it records trades and lets us replay the same market with a dealer absent.

In the simulation, a dealer order, a dealer's trade and a dealer's decision to leave can all be traced to the same program. In the open records only part of that chain is visible. A return to the same price can be measured for a given address, but an order sent by a second address cannot be attributed to the same firm. The more reliable the address grouping, the easier it is to overlook this remaining gap.

The distinction is especially important during the decline in \protect\hyperlink{Section9}{Section~9}. The surge in orders and the narrow spread describe activity and best prices. The withdrawal experiment asks whether an order of a given size can still trade at the original prices. To connect the two, one would need reliable remaining quantities before and after the move. The mismatch between reconstructed prices and quantities in \protect\hyperlink{Section4}{Section~4} limits what the exchange sample can say about that question.

\subsection{What can travel to another sample?}
A single burst can change the number of true pairs much faster than the number of available review slots. Comparing recall across dates or contracts without showing the eligible pair count can therefore disguise a change in the denominator as a change in the model. The six sampled minutes per contract give a comparison at specified times. We cannot use them to estimate monthly performance.

The data also limit which conclusions can cross from simulation to observation. A deliberately distinctive order size helps recover links in the simulator. The same size on an exchange may be used by unrelated traders. Conversely, an individual dealer can change its order size when inventory or risk changes. \protect\hyperlink{AppendixC}{Appendix~C} quantifies the remaining mismatch between simulated and observed participation.

\subsection{Limits of the evidence}
The twelve reserved periods in \protect\hyperlink{AppendixA}{Appendix~A} add clock times, but every date was already represented in the synchronized panel. Repeated addresses, archive-specific status rules and shared development conditions limit generalization.

The dates, trading venue and order filters define the scope of the evidence. The primary comparison was recorded in a local protocol. The choice of this research question was informed by earlier results in the same archive. The other model variants and the stress examples are exploratory. We use no correction for multiple comparisons.

The masked-order evidence comes from one venue and one month. The main test has only five dates. A false merger can transfer an apparent pattern to unrelated orders. We report aggregates for evaluating reconstruction and avoid attributing trades, intentions or professional roles to identifiable individuals.

An explanation can identify a shortcut used by a classifier. It cannot certify a match. The group reward also depends on which other links were proposed and on the chosen metric. Replacing the reward with concentration error would change the question, as the four-order example in \protect\hyperlink{Section7}{Section~7} shows.

\hypertarget{Section11}{}
\section{Directions for future research}
\subsection{Does the ranking reversal persist?}
The first priority is to repeat the comparison of Base and Life48 on a month that played no part in model development. Before inspecting that month, we would fix the sampling times and the rules for candidate selection and link quotas from \protect\hyperlink{Section5}{Section~5}. We would use an earlier period for calibration and evaluate both methods on the same orders.

On a new month we would repeat the paired window and date checks from \protect\hyperlink{Table9}{Table~9}, resampling whole days jointly across contracts. We would also repeat the comparison on a second venue with comparable records. This would test whether the reversal persists across time and market design.

\subsection{Which links merit verification?}
A next test could reveal the labels of 1\%, 5\% or 10\% of proposed links on a new month. Compare random review, low confidence, bridge status and predicted impact under the same review budget. Hold the repair procedure fixed and measure group recovery, mixed membership and concentration error after review.

A second application to record linkage outside finance would show whether the value of checking bridges depends on the order book's time and side constraints \cite{alm}.

\subsection{Where are histories lost before scoring?}
With addresses reserved for evaluation, we would count fragments per address using all eligible true links. This count reflects time and side restrictions. Repeating the count after candidate selection reveals any extra fragmentation due to screening. We would then test same-side links and longer time limits separately. Since eligibility changes, we would compare group scores on identical orders and address histories at a fixed link budget.

\subsection{Can the network help predict available liquidity?}
How much of a repeat order could trade at the original limit or better after a fixed delay? We would define stress and comparison periods in advance. The replay must account for partial fills and reconcile remaining quantities with trades and independent depth snapshots.

We would forecast the available fraction of the original order size from spread, depth and recent trades, then add reconstructed concentration. Both forecasts would use only events observed by the first trade, excluding later order endings. Lower mean absolute error on held-out days would support the network's predictive value for displayed liquidity. Actual execution, queue position and trader motives would remain unknown.

\hypertarget{Section12}{}
\section{Conclusion}
On BTC, higher link precision coincides with poorer address reconstruction within all five primary dates. On ETH and SOL even the sign of the precision difference depends on weighting. Three restrictions matter before interpreting a model score. Time and side can disconnect a history, screening removes valid paths, and scarce links may be spent closing cycles. The BTC concentration ranking also changes when we count surviving openings instead of weighting them by initial size.

The later windows show why the choice of objective matters. Skipping cycles improves group recovery on all three contracts while sacrificing many correct links on two. A second ranking is useful for pair precision. We find no clear additional precision gain from explanations. Their strongest use here is to distinguish a convincing pair from a link that changes the network estimate.

Where addresses are available, side balance and temporal patterns carry information about past quoting. The contribution of a co-activity graph is sensitive to its construction, initialization and the market. Much of its density can be reproduced by preserving the timing of market-wide activity. A dense graph of shared seconds cannot be read as a map of counterparties.

During the largest decline, many earlier providers temporarily cease to qualify near the moving midpoint despite rapid order submission. The forward test likewise separates eventual presence from continuity. In simulation the most central dealer and the largest visible supplier often differ. The calibrated simulator still understates the number of participants, so its interventions support mechanism tests within the model and leave the size of real effects unresolved.

The order-level experiment, the simulation and the visible-address study measure different parts of the problem. A useful evaluation should state which relation is hidden, count the links lost before scoring, measure the resulting groups and check the market quantity those groups will be used to estimate. Causal conclusions about withdrawal apply only inside the simulator. The exchange evidence cannot establish professional status, manipulation or trading profitability.

\clearpage
\appendix
\hypertarget{AppendixA}{}
\section{Earlier masked-order tests}
\subsection{A single candidate per query}
In simulation the evaluator knows the designated dealers. On the exchange we can validate only the narrower proposition that two submitted orders share an address. We use retained openings from BTC, ETH and SOL perpetual contracts. An edge joins a later opening to an earlier one on the opposite side. The earlier order may have left the book. This is a proposed same-address link, distinct from an execution.

For every contract we fit a separate model on five consecutive 20-second windows starting at 00:07 UTC on 1 December 2025. We construct candidates within each window. At test time we take just the first scoring window of each session, from second 420 through second 440, excluding the right endpoint. The 32 sessions in \protect\hyperlink{AppendixE}{Appendix~E} were first studied with addresses visible. Before scoring the extension we recorded the rules and reserved all remaining synchronized hours passing the previous 35-minute timing screen for which no asset had a previous pilot or processed panel.

The twelve reserved prefixes add four minutes of masked scoring per asset. Their file headers and timing had been checked previously. Their hours differ from the earlier test, but dates, addresses and market regimes can recur. We treat this as an out-of-hour check inside a single retrospective archive. It cannot establish replication in another month.

Each method proposes its best candidate per query and ranks these proposals. We retain the top tenth of queries having a candidate, rounded up per window. The recency rule prefers short gaps. The size rule minimizes the absolute log size difference. The learned score estimates same-address probability among screened pairs.

\begin{table}[!htbp]\centering
\hypertarget{Table18}{}\caption{Correct same-address links at a 10\% quota, sampling 20 seconds per hour. Date intervals give tree precision (\%) and its gain over the size rule in percentage points.}
\small\setlength{\tabcolsep}{4pt}\medskip
\begin{tabular}{@{}lrrrrrrrr@{}}
\toprule
Asset & Hrs & Flags & Last & Size & Tree & Prec. & 95\% & \shortstack[r]{Gain\\95\%}\\
\midrule
BTC & 32 & 23574 & 317 & 12040 & 14940 & 63.37 & [60.3, 66.2] & [7.1, 16.7]\\
BTC & 12 & 4879 & 64 & 2896 & 2810 & 57.59 & [54.5, 61.1] & [-7.8, 3.0]\\
ETH & 32 & 18123 & 247 & 9302 & 15162 & 83.66 & [80.0, 87.3] & [31.0, 33.8]\\
ETH & 12 & 2040 & 71 & 1434 & 1858 & 91.08 & [88.6, 93.5] & [10.6, 32.6]\\
SOL & 32 & 7904 & 146 & 4841 & 4670 & 59.08 & [55.3, 63.6] & [-6.5, 2.3]\\
SOL & 12 & 1260 & 42 & 949 & 903 & 71.67 & [65.6, 77.4] & [-14.9, 6.9]\\
\bottomrule
\end{tabular}
\end{table}
On ETH the advantage over size survives in both panels (\protect\hyperlink{Table18}{Table~18}). On BTC it changes sign. On SOL the size rule leads by count in both panels. On BTC and SOL the intervals for the reserved differences include zero. A strong match on ETH therefore does not justify applying the same ranker to every market.

\begin{table}[!htbp]\centering
\hypertarget{Table19}{}\caption{Reserved windows. Partner and Kept count queries with a true match before and after screening. Pairs and Screened count true links at those stages. The final rates divide hits by Pairs and Partner, respectively.}
\small\setlength{\tabcolsep}{4pt}\medskip
\begin{tabular}{@{}lrrrrrrrrr@{}}
\toprule
Asset & Open & Queries & Partner & Kept & Pairs & Screened & Hits & Pair\% & Query\%\\
\midrule
BTC & 48929 & 48735 & 16526 & 12033 & 129453 & 32146 & 2810 & 2.17 & 17.00\\
ETH & 20500 & 20339 & 7381 & 5878 & 35637 & 16109 & 1858 & 5.21 & 25.17\\
SOL & 12586 & 12531 & 5866 & 4789 & 24912 & 14688 & 903 & 3.62 & 15.39\\
\bottomrule
\end{tabular}
\end{table}
The ETH ranker supplies 1,858 correct answers. There are 7,381 queries with a valid partner but 35,637 valid pairs (\protect\hyperlink{Table19}{Table~19}). A query with five partners contributes five pairs and can earn at most one hit. An address can also submit many orders before a matching order appears. The two recall denominators distinguish coverage of queries from coverage of order history.

\begin{figure}[!htbp]\centering\hypertarget{Figure9}{}\includegraphics[width=.98\linewidth]{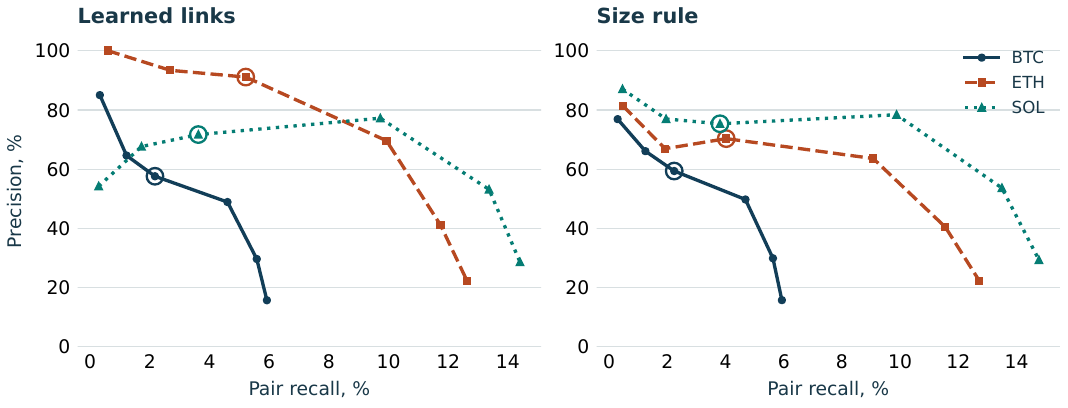}\caption{Same-address links in reserved hours. Precision versus recall for learned scores (left) and size matching (right) as quotas rise from 1\% to 100\%. Circles mark 10\%.}\end{figure}
\subsection{The network left by a correct shortlist}
We score the partition as defined in \protect\hyperlink{Section3}{Section~3}.

\begin{table}[!htbp]\centering
\hypertarget{Table20}{}\caption{Address group recovery over twelve windows. B3 measures precision, recall and F1 per order. Linked and Largest give shares of orders in groups of two or more and in the largest group.}
\small\setlength{\tabcolsep}{4pt}\medskip
\begin{tabular}{@{}lrrrrrrrr@{}}
\toprule
Asset & Rule & ARI & NMI & B3-P & B3-R & B3-F1 & Linked & Largest\\
\midrule
BTC & size & 0.022 & 0.644 & 0.966 & 0.069 & 0.128 & 0.116 & 0.019\\
BTC & boost & 0.045 & 0.648 & 0.962 & 0.077 & 0.142 & 0.112 & 0.031\\
ETH & size & 0.036 & 0.724 & 0.978 & 0.118 & 0.210 & 0.129 & 0.019\\
ETH & boost & 0.048 & 0.731 & 0.992 & 0.117 & 0.208 & 0.127 & 0.017\\
SOL & size & 0.030 & 0.709 & 0.979 & 0.111 & 0.199 & 0.132 & 0.019\\
SOL & boost & 0.087 & 0.712 & 0.972 & 0.115 & 0.205 & 0.118 & 0.039\\
\bottomrule
\end{tabular}
\end{table}
The coverage curve in \protect\hyperlink{Figure9}{Figure~9} and the partition results in \protect\hyperlink{Table20}{Table~20} show the distinction between links and groups. Even on ETH the learned model's edge advantage leaves B-cubed F1 close to the size benchmark. This is the empirical counterpart of the fragmentation seen in the simulator. The truth sets differ because the simulator additionally knows who is a dealer.

\subsection{Can an anonymous order be attributed without a complete group?}
In a separate test, the target is an opening from an address with the earlier profile and at least eight current openings. Less active addresses count as negatives even if previously two-sided. The model scores all openings at window end without their owners. Five basic inputs describe side, relative price, size, batch size and the time since the preceding batch. Six additional inputs describe other orders in the same window. We select a quarter of openings. This retrospective window score would not be available on arrival. To summarize errors in estimated volume shares, we report the mean absolute error (MAE) and the root mean squared error (RMSE). The latter gives greater weight to large misses.

\begin{table}[!htbp]\centering
\hypertarget{Table21}{}\caption{Identifying orders from previously two-sided addresses with at least eight new orders. Precision and recall are percentages. MAE and RMSE measure errors in near-mid volume share in percentage points, weighting books equally.}
\small\setlength{\tabcolsep}{4pt}\medskip
\begin{tabular}{@{}lrrrrrrrr@{}}
\toprule
Asset & Inputs & Positive & Hits/flags & Prec. & Rec. & Books & MAE & RMSE\\
\midrule
BTC & 5 & 22396 & 10051/12237 & 82.14 & 44.88 & 12 & 9.81 & 13.38\\
BTC & 11 & 22396 & 10541/12237 & 86.14 & 47.07 & 12 & 8.14 & 11.32\\
ETH & 5 & 9295 & 3831/5130 & 74.68 & 41.22 & 12 & 7.26 & 8.87\\
ETH & 11 & 9295 & 3825/5130 & 74.56 & 41.15 & 12 & 6.93 & 8.45\\
SOL & 5 & 7280 & 2905/3151 & 92.19 & 39.90 & 12 & 10.06 & 12.23\\
SOL & 11 & 7280 & 2942/3151 & 93.37 & 40.41 & 12 & 9.22 & 12.16\\
\bottomrule
\end{tabular}
\end{table}
For orders opened in the window and still visible within ten basis points at its end, we weight each predicted probability by reported opening size. The resulting estimated share has smaller mean absolute error with eleven inputs on each market (\protect\hyperlink{Table21}{Table~21}). This is an estimate for a recent cohort with approximate sizes. It excludes older resting orders and gives no estimate of the share of executed volume.

\subsection{What the first test could never recover}
Every eligible pair in \protect\hyperlink{Section3}{Section~3} joins two openings by one address on opposite sides within two seconds. One new order may have many true partners. If a method returns $K$ edges from a universe with $M$ true pairs, its recall cannot exceed $K/M$ when $K<M$. Even a perfect ranking at the original ETH budget could reach only 5.72\% recall. That ceiling is close to the observed result in \protect\hyperlink{Table19}{Table~19}.

Our first diagnostic kept the original top tenth of queries. For each selected query we admitted a second candidate only when its score strictly exceeded the last accepted first-choice score in that window. We then let the original method select exactly as many edges, using more queries. In the twelve previously studied ETH hours, permitting a second link raised recall to about eight percent while keeping precision around ninety percent. The second sample in \protect\hyperlink{Table22}{Table~22} shows why this precision should not be assumed elsewhere. With two links allowed, precision fell by about ten percentage points on ETH. The relative edge advantage over a single choice persisted on BTC and ETH.

\begin{table}[!htbp]\centering
\hypertarget{Table22}{}\caption{Correct links allowing one or up to two per query at equal quotas in twelve earlier and eighteen main windows. P2 and R2 give precision and recall (\%) with up to two. Gain gives the paired 95\% interval by date for precision (Two minus One, percentage points).}
\small\setlength{\tabcolsep}{4pt}\medskip
\begin{tabular}{@{}lrrrrrrr@{}}
\toprule
Asset & Win. & Flags & One & Two & P2 & R2 & \shortstack[r]{Gain\\95\%}\\
\midrule
BTC & 12 & 8182 & 4478 & 4670 & 57.08 & 3.61 & [0.2, 4.9]\\
BTC & 18 & 13371 & 7217 & 8324 & 62.25 & 2.28 & [5.3, 10.5]\\
ETH & 12 & 3182 & 2662 & 2873 & 90.29 & 8.06 & [1.5, 11.2]\\
ETH & 18 & 8825 & 6010 & 7087 & 80.31 & 2.71 & [0.4, 14.3]\\
SOL & 12 & 2193 & 1708 & 1609 & 73.37 & 6.46 & [-9.3, -0.1]\\
SOL & 18 & 3738 & 2520 & 2272 & 60.78 & 4.20 & [-9.5, 2.1]\\
\bottomrule
\end{tabular}
\end{table}
\clearpage
\hypertarget{AppendixB}{}
\section{Simulation of orders and dealer roles}
\subsection{Three orders and a trade}
In \protect\hyperlink{Table23}{Table~23} the best bid is 99 and the best ask is 101, a spread of two price units. One lot represents one token.

\begin{table}[!htbp]\centering
\hypertarget{Table23}{}\caption{Illustrative orders. Time is relative to the first submission. The account column is reserved for evaluation.}
\small\setlength{\tabcolsep}{4pt}\medskip
\begin{tabular}{@{}lrrrrr@{}}
\toprule
Order & Time (ms) & Side & Price & Lots & Account\\
\midrule
1 & 0 & Buy & 99 & 4 & D\\
2 & 15 & Sell & 101 & 2 & X\\
3 & 30 & Sell & 101 & 4 & D\\
\bottomrule
\end{tabular}
\end{table}
At 30 ms, X and D offer six lots in total at 101. A four-lot purchase at 35 ms fills the two lots from X first and then two from D, leaving D with two lots at 101.

D submitted orders 1 and 3. Both X and D supplied liquidity on this trade, but only D has the designated dealer role.

\subsection{Three networks for the same orders}
\begin{quote}\noindent Order links. The edge from order 3 to order 1 represents a proposed common account based in part on their equal sizes.\end{quote}
\begin{quote}\noindent Trades. Edges run from the resting trader to the incoming trader on either side of the book. X and D each supply two lots to the buyer.\end{quote}
\begin{quote}\noindent Displayed liquidity. Edge weights between accounts and price levels give resting quantities. At 101, the trade reduces the weight for D from four lots to two and removes the edge for X.\end{quote}
We infer links between orders. The simulator records trades and displayed quantities directly, so we can study liquidity without assuming that inferred links are correct. We also test whether a visible order is likely to belong to a dealer. This last question requires a role label but leaves open which dealer placed the order.

On the exchange, access to a record of orders grouped by address makes a further test possible. We can ask whether an address's current activity reveals how it quoted earlier. That test takes the grouping as given. It cannot tell us whether we could reconstruct it from anonymous orders.

\subsection{What changes between experiments}
In the four-dealer reference simulation each run lasts 35 seconds. The first five seconds give the program a short history. We use 24 runs to teach the models and 32 fresh runs to measure their performance. We then repeat the first 16 test runs with five separate changes to the rules. We leave the trained models unchanged so that we can see which patterns they rely on.

In the delay test we extend only the maximum gap between the two sides of a dealer update. The first side is chosen at random. The review clocks and the rules for data and order delays stay fixed. A longer gap can keep a dealer busy through the next review, so even the number of completed updates can change.

For the withdrawal test we rank dealers by their combined displayed volume at the best five prices on each side. We start the random number generator with the same seed in three runs. All dealers stay in the first. We disable the largest in the second and the smallest in the third. We check that the volume by account agrees just before intervention. We suppress further quotes from the chosen dealer, including those in transit, and send cancellations with a delay. Other traders continue to react. We track depth both at the original prices and at the new best levels.

\protect\hyperlink{AppendixD}{Appendix~D} introduces three competitors. One frequently replaces both quotes, another follows the reference at a fixed distance regardless of inventory, and a third posts a series on one side. A test-only program briefly posts a large order on a random side as a negative control. We keep the matching rules and alert budget rule fixed. Each regime uses different runs and can change several quoting parameters together. A difference across regimes cannot isolate the effect of speed alone.

For anonymous pairs and individual orders, account ownership and dealer role supply answers for training and evaluation. Two dealer accounts can belong to the same firm and still count as different owners in the pair test. Account identifiers and roles never enter the models as predictors. In the behavior study we use the account to group events before scoring a completed interval. On Hyperliquid the check concerns earlier two-sided quoting by an address. It cannot establish professional status or manipulation.

We pool counts across 32 runs before computing rates. Paired bootstrap intervals use the central 95\% of 10,000 resamples of 32 complete runs with replacement, with the same runs drawn for both models. Resampling preserves dependence within each order queue and holds training fixed.

\begin{table}[!htbp]\centering
\hypertarget{Table24}{}\caption{A guide to the simulated market. Each row asks a different question about the same book.}
\small\setlength{\tabcolsep}{4pt}\medskip
\begin{tabular}{@{}>{\raggedright\arraybackslash}p{32mm}>{\raggedright\arraybackslash}p{56mm}>{\raggedright\arraybackslash}p{64mm}@{}}
\toprule
Question & What we checked & What you can conclude\\
\midrule
One dealer behind two orders? & We checked each proposed link against the simulated account and its role. & A shortlist of possible links. A link does not mean the orders traded.\\
\midrule
Whose order is waiting? & We checked the role behind each visible order in simulated snapshots. & We can flag a likely dealer order without naming its owner.\\
\midrule
Who supplies volume? & We counted lots on display and lots traded against resting orders in the simulator. & A small share of the book can supply a large share of fills.\\
\midrule
What if a dealer leaves? & We replayed the same simulation with and without that dealer. & We can measure lost depth at the old prices even if the best five levels refill.\\
\bottomrule
\end{tabular}
\end{table}
\subsection{Evaluation units}
\protect\hyperlink{Table24}{Table~24} separates the questions by the evidence needed to answer them. For the pair test, a dealer must have placed a new order and an earlier order on the opposite side within two seconds. We allow one match for each of the highest scoring 10\% of new orders in each simulation. The snapshot test instead evaluates every resting order visible at the five best prices per side. An order that stays in the queue can appear in several snapshots.

\begin{table}[!htbp]\centering
\hypertarget{Table25}{}\caption{Two tests in 32 simulations. A correct pair links orders from one dealer. The ten-feature snapshot model identifies individual dealer orders. The pair model uses recent activity.}
\small\setlength{\tabcolsep}{4pt}\medskip
\begin{tabular}{@{}l>{\raggedright\arraybackslash}p{79mm}rrr@{}}
\toprule
Source & Question & Correct & Out of & Rate (\%)\\
\midrule
Simulation & Of the pairs flagged, how many were correct? & 4,041 & 5,193 & 77.82\\
Simulation & Of all eligible true pairs, how many did the model find? & 4,041 & 401,310 & 1.01\\
Simulation & Of the resting orders flagged, how many came from dealers? & 1,014 & 1,156 & 87.72\\
Simulation & Of all resting dealer orders observed, how many were flagged? & 1,014 & 1,174 & 86.37\\
\bottomrule
\end{tabular}
\end{table}
In \protect\hyperlink{Table25}{Table~25} the pair shortlist covers only a small fraction of eligible dealer links. The snapshot classifier covers a much larger fraction of resting dealer orders.

\subsection{Candidate selection for simulated pairs}
For each new resting order we consider opposite-side openings in the preceding two seconds, including orders that have already left the book. We exclude openings in the same millisecond because their sequence is unresolved.

We retain up to twelve candidates by size, price and recency. Each method may propose at most one link per new order.

\subsection{How do the methods choose a match?}
Time picks the most recent candidate. Size favors similar quantities and gives a small advantage to recent orders. These two rules require no training.

The comparison model (G) scores each pair in the context of all competing candidates. This lets it account for how common a matching size is on the opposite side.

The memory model (M) adjusts G scores using recent activity, including the frequency of matching sizes over the preceding quarter second and longer intervals.

The first letter identifies the scoring rule. The suffix identifies the training target (\protect\hyperlink{Table26}{Table~26}). For example, M-A uses recent history to find pairs from any one account, including nondealers. M-D requires both orders to come from the same designated dealer.

\begin{table}[!htbp]\centering
\hypertarget{Table26}{}\caption{Reading the simulation codes. The row gives the information used to score a pair. The column specifies which pairs count as positive during training.}
\small\setlength{\tabcolsep}{4pt}\medskip
\begin{tabular}{@{}lrr@{}}
\toprule
Scoring rule & Same account & Same designated dealer\\
\midrule
Compare candidates & G-A & G-D\\
Compare with recent history & M-A & M-D\\
\bottomrule
\end{tabular}
\end{table}
\subsection{What changes when we teach the model to find dealers?}
We rank new orders by the score of their best candidate and retain the top 10\% in each run, rounding down. Since this ranking uses scores from the entire run, a live system would have to set its cutoff differently.

\begin{figure}[!htbp]\centering\hypertarget{Figure10}{}\includegraphics[width=.98\linewidth]{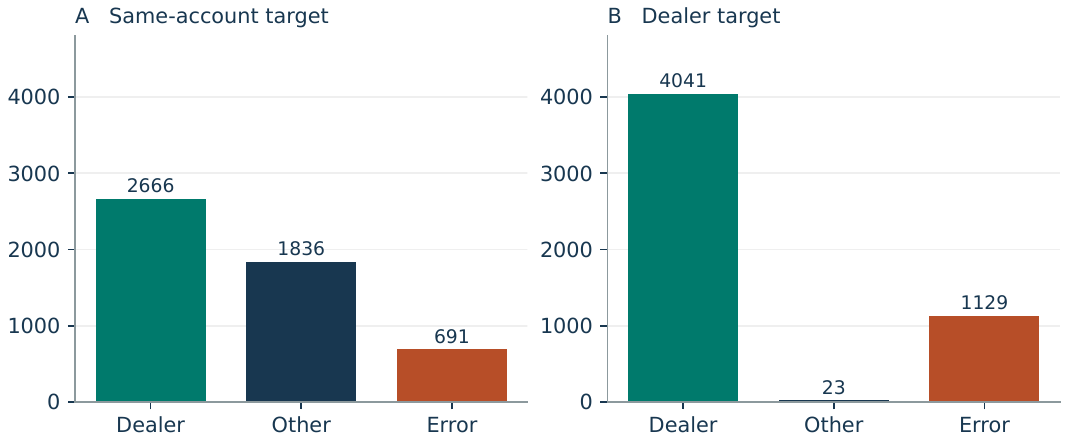}\caption{Each model selects 5,193 simulated pairs. M-A learned to match orders from any one account, M-D only from the same dealer. Green marks one dealer, blue one nondealer account and orange two different accounts.}\end{figure}
\protect\hyperlink{Figure10}{Figure~10} separates two reasons a proposed link can fail the dealer test. The model may join different accounts, or it may correctly match orders from a participant with another role. Training M-A to find any common account rewards the second kind of match.

With the same review budget, M-D makes more errors across accounts but selects far fewer pairs from other roles. The second effect dominates. This is why the model that does better at matching accounts can do worse at finding dealers.

\protect\hyperlink{Table27}{Table~27} isolates the effect of the training target from that of recent order history. Switching from M-A to M-D improved dealer precision substantially more than adding history to G-D. The paired 95\% intervals for the gains were 24.61 to 28.42 and 1.47 to 2.89 percentage points, respectively. For M-D itself the interval for precision was 74.77\% to 79.85\%.

\subsection{Why does the shortlist cover so few pairs?}
With one match per query, a buy following eight eligible sells from the same dealer can recover at most one of eight true links.

The bound matters more here than the loss from screening candidates. Across 32 runs we observe 60,975 openings including the first five seconds. Of the 36,968 scored dealer orders, 36,940 have a valid partner and 35,454 retain one among the twelve candidates. Even if every permitted answer were correct, the 10\% quota would cap pair recall at 1.29\%.

\begin{table}[!htbp]\centering
\hypertarget{Table27}{}\caption{Simulated order links. Compare (G) weighs the candidates together. With history (M) also uses recent orders. Training rewards any shared account (A) or one dealer (D). Quota is the percentage of new orders selected. Pair precision divides correct dealer links by flags. Local recall divides them by 401,310 eligible pairs. Group rates include indirect links. All rates are percentages.}
\small\setlength{\tabcolsep}{4pt}\medskip
\begin{tabular}{@{}lrrrrrrrr@{}}
\toprule
Method & Quota & Flags & \shortstack[r]{Same\\account} & \shortstack[r]{Same\\dealer} & \shortstack[r]{Pair\\precision} & \shortstack[r]{Local\\recall} & \shortstack[r]{Group\\precision} & \shortstack[r]{Group\\recall}\\
\midrule
Most recent & 10 & 5193 & 2187 & 2045 & 39.38 & 0.510 & 34.04 & 0.026\\
Similar size & 10 & 5193 & 2502 & 2381 & 45.85 & 0.593 & 39.74 & 0.031\\
Compare (G-A) & 10 & 5193 & 4355 & 2218 & 42.71 & 0.553 & 17.53 & 0.038\\
With history (M-A) & 10 & 5193 & 4502 & 2666 & 51.34 & 0.664 & 25.86 & 0.038\\
Compare (G-D) & 10 & 5193 & 3955 & 3928 & 75.64 & 0.979 & 64.67 & 0.057\\
With history (M-D) & 10 & 5193 & 4064 & 4041 & 77.82 & 1.007 & 67.84 & 0.057\\
With history (M-D) & 25 & 13001 & 8689 & 8622 & 66.32 & 2.148 & 49.25 & 0.147\\
With history (M-D) & 50 & 26018 & 14227 & 14049 & 54.00 & 3.501 & 33.19 & 0.455\\
With history (M-D) & 100 & 52050 & 21443 & 18325 & 35.21 & 4.566 & 13.92 & 66.006\\
\bottomrule
\end{tabular}
\end{table}
Relaxing the quota brings in weaker matches. Even when M-D answers every query, it still misses most eligible pairs and most of its proposed links fail the dealer test. Expanding the review budget alone cannot solve the one-answer constraint.

\subsection{Why we cannot put a whole account back together}
A single erroneous link between groups of three and four orders from different dealers introduces twelve false pairs.

At the 10\% quota M-D finds at least one correct pair for each of the four dealers in each of 32 runs. Yet only 6,447 of the 43,229 dealer orders belong to groups of at least two orders all from one dealer. At the 100\% quota that count drops to 22.

The rise in group recall in the last row of \protect\hyperlink{Table27}{Table~27} reflects the growth of mixed groups. They capture genuine dealer pairs at the cost of many more false links.

\subsection{Classifying a single resting order}
The classifier predicts the dealer role of each resting order without identifying the account.

We sample the book at seconds 10, 15, 20, 25 and 30. We require both sides of the book to be present and retain every order at the five best occupied prices on each side. Each appearance of an order counts as one observation.

The baseline uses size, age, distance from the same-side best price, spread and side. The extended model adds neighborhood features, including equal-size opposite orders within 40 ms and order counts at the same price.

We train gradient-boosted trees on 3,313 observations, including 881 dealer observations, and flag orders with scores of at least 0.5. The Brier score averages squared differences between predicted probabilities and the actual zero or one labels. A1 and A2 are the two arbitrageurs trading across venues.

\subsection{What do neighboring orders tell us?}
On the same 160 snapshots, the model with information about neighboring orders makes fewer false selections and misses fewer dealer orders (\protect\hyperlink{Table28}{Table~28}). Unlike the pair model, it can mark several orders from a single dealer without choosing which of them belong together. This helps explain why the two tasks yield such different coverage.

\begin{table}[!htbp]\centering
\hypertarget{Table28}{}\caption{Identifying individual dealer orders resting in the simulated book. The first two rows use identical snapshots with five or ten features. Later rows use ten. Precision and recall are percentages. Lower Brier scores mean smaller probability errors. Error is the mean absolute error in dealer depth share in percentage points.}
\small\setlength{\tabcolsep}{4pt}\medskip
\begin{tabular}{@{}lrrrrrrrr@{}}
\toprule
Snapshot test & Orders & \shortstack[r]{Dealer\\orders} & Flagged & Correct & Precision & Recall & Brier & \shortstack[r]{Error\\(pp)}\\
\midrule
Reference 5 & 4277 & 1174 & 1169 & 987 & 84.43 & 84.07 & 0.0589 & 3.46\\
Reference 10 & 4277 & 1174 & 1156 & 1014 & 87.72 & 86.37 & 0.0511 & 3.28\\
8 dealers & 2738 & 1203 & 1079 & 993 & 92.03 & 82.54 & 0.0777 & 6.40\\
Quiet & 1454 & 624 & 523 & 502 & 95.98 & 80.45 & 0.0796 & 6.61\\
2 lots & 2025 & 569 & 577 & 501 & 86.83 & 88.05 & 0.0497 & 2.89\\
300 ms & 1979 & 467 & 404 & 335 & 82.92 & 71.73 & 0.0706 & 4.69\\
No A1/A2 & 2391 & 567 & 572 & 498 & 87.06 & 87.83 & 0.0449 & 3.34\\
\bottomrule
\end{tabular}
\end{table}
The lower Brier score with neighborhood features shows that the improvement extends to probability estimates before thresholding.

\subsection{How much of the book belongs to dealers?}
We estimate the dealer share of displayed volume by weighting each order's predicted probability by its remaining size.

Errors on large orders can outweigh improvements on many small ones. The interval for the reduction in mean absolute share error spans zero (-0.19 to 0.58 percentage points). \protect\hyperlink{Table28}{Table~28} therefore offers little evidence that the extra features improve the volume estimate.

We also choose just one order per snapshot by multiplying size by score and taking the largest product. The chosen order belongs to a dealer in 154 of 160 snapshots. In 139 it belongs to a dealer with the largest combined visible volume, counting ties. We check the owner only after choosing the order. The largest single order by size alone belongs to a dealer just six times. The simulator deliberately includes large background orders.

\hypertarget{AppendixC}{}
\section{Simulated liquidity, withdrawal and transfer}
\subsection{Displayed and executed volume}
To measure displayed supply we record up to five prices per side every tenth of a second from second 5 through second 25. This gives 201 observations per run. We add the dealers' displayed quantities across all observations and divide by the total displayed quantity. To measure traded supply we add up lots executed against resting orders from second 5 up to, but excluding, second 25.

Dealers supplied a much larger share of the lots executed against resting orders than their share of visible depth. Across all 32 runs the corresponding shares were 65.73\% and 26.57\%. Each execution contributes once, whereas a resting lot contributes every time we sample the book. Faster replenishment and better placement in the queue could both explain the difference. These totals cannot separate their effects.

\begin{figure}[!htbp]\centering\hypertarget{Figure11}{}\includegraphics[width=.98\linewidth]{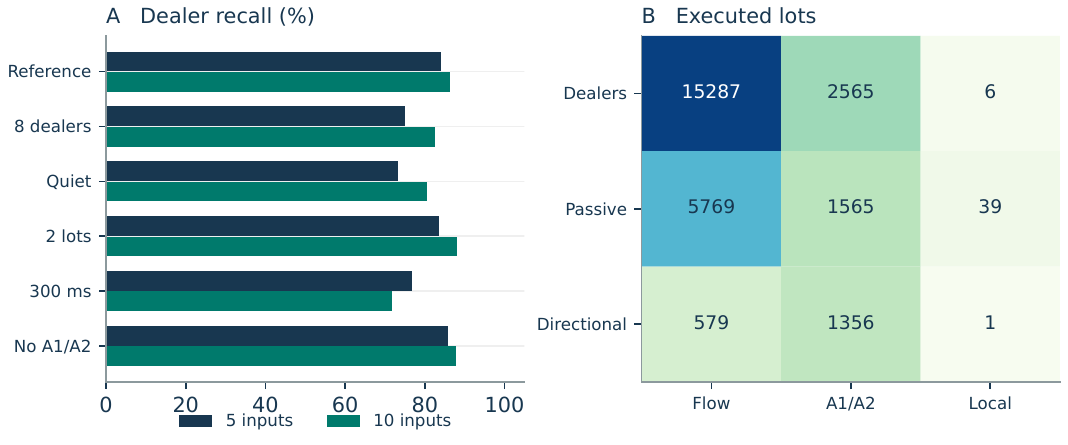}\caption{Left, the fraction of true dealer orders found in the snapshots. Right, lots traded on the main exchange. Read from the row of the waiting trader to the column of the incoming trader. Darker cells indicate more lots, with color scaled by the square root of the count.}\end{figure}
\protect\hyperlink{Figure11}{Figure~11} illustrates the difference from the other side of a trade. The two cross-venue arbitrageurs take liquidity from dealers, background traders and the directional trader. Together they account for about a fifth of the volume taken. A participant who frequently accepts standing prices can play a substantial part in trading while leaving few orders for a snapshot model to detect.

\subsection{What happens if trading habits change?}
To test whether the models rely on the simulator's quoting conventions, we change one scenario at a time. \protect\hyperlink{Table29}{Table~29} compares each scenario with the same first 16 test runs under the reference rules. The reference row therefore covers a smaller sample than the estimates for all 32 runs.

\begin{table}[!htbp]\centering
\hypertarget{Table29}{}\caption{First 16 simulated runs per scenario. Both models use recent order activity. Training targets any account (M-A) or a dealer (M-D). Both columns give correct same-dealer pairs as a percentage of flags at the 10\% quota. The next columns give dealers' shares of displayed and passively traded lots and the share of all traded lots taken by arbitrageurs A1 and A2. Spread is in ticks when both sides have orders.}
\small\setlength{\tabcolsep}{4pt}\medskip
\begin{tabular}{@{}lrrrrrr@{}}
\toprule
Run & \shortstack[r]{Any account\\(M-A)} & \shortstack[r]{Dealer only\\(M-D)} & \shortstack[r]{Dealer\\depth} & \shortstack[r]{Dealer\\fills} & \shortstack[r]{Taken by\\A1/A2} & Spread\\
\midrule
Reference & 49.98 & 76.81 & 26.49 & 64.45 & 19.71 & 3.34\\
8 dealers & 50.01 & 70.89 & 42.65 & 69.45 & 20.23 & 2.97\\
Quiet & 51.79 & 80.22 & 33.79 & 62.38 & 30.87 & 3.34\\
2 lots & 15.91 & 46.87 & 16.69 & 59.96 & 18.88 & 3.58\\
300 ms & 20.22 & 39.68 & 21.61 & 56.79 & 18.61 & 4.34\\
No A1/A2 & 48.87 & 79.50 & 28.75 & 63.98 & 0.00 & 2.75\\
\bottomrule
\end{tabular}
\end{table}
Two changes weaken the evidence for a link. Reducing the usual quote from four lots to two weakens matching by size, and allowing up to 300 milliseconds between sides instead of 40 weakens the timing cue. Pair precision falls sharply in both cases. In the delay experiment the snapshot model still makes relatively few false selections, but it misses more dealer orders (\protect\hyperlink{Table28}{Table~28}).

Slowing the simulated market improves pair precision under the particular rules we chose. A less active token might also have fewer dealers, a different tick size or longer delays. The quiet scenario alone gives no basis for predicting how those changes would interact.

Removing A1 and A2 reduced traded volume from 13,219 to 10,608 lots and narrowed the observed mean spread in these runs. We imposed a price difference between the venues and charged no fees. Both assumptions shape the opportunities available to arbitrageurs and limit what the comparison tells us about real spreads.

\subsection{Controlled withdrawal}
At second 25 we add up each dealer's lots at the five best prices on both sides. Average total depth is 59.31 lots. The dealer with the largest displayed position supplies 5.34 lots on average and the smallest supplies 2.19. In four of the 32 runs their totals are equal. We use account names to break ties consistently.

Each seed yields an uninterrupted run and two replays that disable the largest and smallest dealer, respectively. We verify identical displayed quantities by account before withdrawal, delay cancellations and suppress replacements in transit. Other traders continue to react.

For this experiment we know the true ranking from the simulator. The order chosen by our model belongs to a largest dealer at second 25 in 28 of 32 runs. Using that choice for the experiment might have changed the results.

\subsection{Did volume come back at the same price?}
\begin{quote}\noindent If five asks of two lots each at 101--105 shift to 102--106, total top-five depth stays at ten lots. A buyer with a limit of 105 can now access only eight lots.\end{quote}
We count both ways at 50, 250, 1,000 and 5,000 milliseconds. Each time we subtract the quantity in the uninterrupted run at that same instant.

\begin{table}[!htbp]\centering
\hypertarget{Table30}{}\caption{Milliseconds after withdrawal. High and Low give changes in lots at the original prices relative to uninterrupted trading after the largest or smallest dealer exits. The 95\% interval is for High minus Low. The last columns show changes in current top-five depth (lots) and spread (ticks) after the largest exit.}
\small\setlength{\tabcolsep}{4pt}\medskip
\begin{tabular}{@{}lrrrrrr@{}}
\toprule
Delay & High & Low & Difference & 95\% interval & Rolling high & Spread high\\
\midrule
50 & -5.062 & -2.250 & -2.812 & [-3.625 / -2.000] & -1.000 & 0.438\\
250 & -4.375 & -2.844 & -1.531 & [-2.281 / -0.781] & -1.562 & 0.250\\
1000 & -5.094 & -4.406 & -0.688 & [-2.125 / 0.750] & -0.750 & 0.094\\
5000 & -3.688 & -2.812 & -0.875 & [-2.375 / 0.562] & -0.188 & 0.406\\
\bottomrule
\end{tabular}
\end{table}
\begin{figure}[!htbp]\centering\hypertarget{Figure12}{}\includegraphics[width=.98\linewidth]{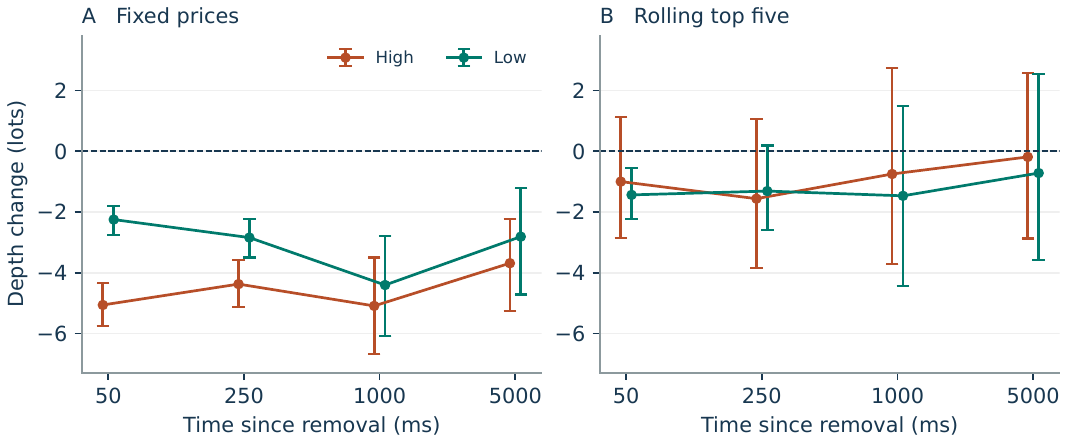}\caption{Depth after the largest or smallest dealer exits, minus depth at the same time without an exit. Negative values mean fewer lots at the original prices (left) or the current five best prices per side (right). Bars show paired 95\% intervals. Time points are equally spaced for display.}\end{figure}
The early loss at the original prices is greater when the largest dealer leaves (\protect\hyperlink{Table30}{Table~30}). We selected the dealers by displayed size, so an immediate difference is partly built into the comparison. The more demanding question is whether it persists. By one second the paired interval includes zero, leaving even the direction of the difference uncertain.

\protect\hyperlink{Figure12}{Figure~12} shows why the choice of prices matters. Five seconds after the largest dealer leaves, total depth at the current best levels is close to the uninterrupted run. At the original prices an average shortfall remains. A trader with a fixed limit may therefore see less volume available even when the headline depth has nearly recovered.

\subsection{Does network centrality identify the most consequential dealer?}
Weighted PageRank measures network importance using both the strength of trading links and the importance of linked counterparties. We replay 32 new simulator seeds. At second 25 we disable the dealer with the largest displayed depth, the highest weighted PageRank in the preceding trade graph, the most openings or a uniformly sampled dealer. A fifth intervention removes the PageRank leader and the dealer sharing the most weighted counterparty activity with it. These choices use only pre-intervention information. We compare with the uninterrupted run at matching times. In \protect\hyperlink{Table31}{Table~31}, Buy10 is the average price to buy ten lots and realized variation (RV) is the square root of the sum of squared changes in trade prices.

\begin{table}[!htbp]\centering
\hypertarget{Table31}{}\caption{Dealer removal rules compared with uninterrupted trading one second later. Removed is the initial loss in lots. Fixed and Moving are mean changes in lots at original and current prices. The interval applies to Fixed. Spread, average price to buy ten lots and realized price variation (RV) show changes in ticks.}
\small\setlength{\tabcolsep}{4pt}\medskip
\begin{tabular}{@{}lrrrrrrr@{}}
\toprule
Rule & Removed & Fixed & 95\% & Moving & Spread & Buy10 & RV\\
\midrule
depth & 5.03 & -4.38 & [-6.2, -2.8] & 0.75 & 0.38 & 0.44 & 1.25\\
central & 3.59 & -2.12 & [-3.4, -0.8] & 1.78 & 0.31 & 0.22 & 1.74\\
active & 3.56 & -2.75 & [-4.5, -1.1] & 0.72 & 0.31 & 0.26 & 1.48\\
random & 3.84 & -3.03 & [-4.4, -1.8] & 1.34 & 0.25 & 0.29 & 1.20\\
two & 6.75 & -7.84 & [-9.9, -5.9] & 7.03 & 1.44 & 0.75 & 4.39\\
\bottomrule
\end{tabular}
\end{table}
The PageRank leader and the depth leader coincide in eight runs. Removing the latter leaves a larger mean deficit at the original levels (\protect\hyperlink{Table31}{Table~31}). At the same instant, volume at the moving best levels can increase. The pair intervention removes more initial size and cannot isolate a network interaction. The ten-lot price is a hypothetical book sweep. In the pair row one unfillable comparison is excluded from that price only.

\subsection{Can a fitted simulator replace exchange training?}
We used 1 December alone to target median openings per second, spread and active address count. A Gaussian-process search compared eighteen parameter settings. Three additional seeds per selected setting give the validation means in \protect\hyperlink{Table32}{Table~32}. We then simulated six longer runs per asset and reconstructed a two-minute profile from order statuses, suppressing inventory and fill labels. Synthetic F in \protect\hyperlink{Table51}{Table~51} uses that behavioral target rather than assigned roles.

\begin{table}[!htbp]\centering
\hypertarget{Table32}{}\caption{How closely does the simulator match 1 December? Compare each market target with the simulator mean over three validation runs. Rates are new orders per second, spreads are in basis points and active accounts have at least eight new orders in the window.}
\small\setlength{\tabcolsep}{4pt}\medskip
\begin{tabular}{@{}lrrrrrrr@{}}
\toprule
Asset & Dealers & Target/s & Fit/s & \shortstack[r]{Target\\bp} & \shortstack[r]{Fit\\bp} & Active & \shortstack[r]{Fit\\active}\\
\midrule
BTC & 16 & 613.5 & 330.8 & 0.112 & 0.125 & 210.5 & 22.0\\
ETH & 16 & 518.2 & 330.8 & 0.342 & 0.125 & 209.0 & 22.0\\
SOL & 16 & 264.2 & 311.6 & 0.762 & 1.001 & 72.0 & 22.0\\
\bottomrule
\end{tabular}
\end{table}
A similar spread can coexist with a large shortfall in active participants. The search often reaches the largest permitted dealer population. The synthetic fit falls behind the real-data F on all three contracts. A useful next calibration would vary the composition of participants and jointly target size distributions, lifetimes, activity bursts and restoration. Matching three marginal statistics does not validate the simulated network.

\subsection{What the simulator should reproduce}
Two simplifications could make the original four-dealer test look easier than a real exchange. In that experiment all background orders share one account and the directional program also uses a single account. Both are easy sources of repeated matches. Also, one of our features measures a 40-millisecond interval that we chose because we know the simulator's timing rule. The model may recognize that rule.

In the crowding tests in \protect\hyperlink{Section8}{Section~8} we split background commands across many accounts and varied dealer timing and sizes. These controls expose the dependence on strategy design. They still do not reproduce the distribution of activity across real addresses.

The observed rate of openings is one measure of the calibration gap. Across 32 standard simulations the median between seconds 5 and 25 was 54.83 openings per second. \protect\hyperlink{Table33}{Table~33} compares the pilot with the synchronized observations using the same status filter for both exchange samples. An opening in the simulator and a retained status record need not represent exactly the same event.

\begin{table}[!htbp]\centering
\hypertarget{Table33}{}\caption{Market conditions in the pilot and synchronized samples. Rates are median new orders per second and spreads are medians in basis points. The last column isolates the five-minute decline beginning at 15:17:20 UTC on 19 December.}
\small\setlength{\tabcolsep}{4pt}\medskip
\begin{tabular}{@{}lrrrrr@{}}
\toprule
Asset & Pilot rate & Sync. rate & Pilot spread & Sync. spread & Decline rate\\
\midrule
BTC & 389.58 & 250.60 & 0.11 & 0.11 & 878.15\\
ETH & 22.23 & 152.05 & 0.34 & 0.34 & 860.50\\
SOL & 75.30 & 77.78 & 0.81 & 0.80 & 367.20\\
\bottomrule
\end{tabular}
\end{table}
ETH illustrates the danger of choosing a single arrival rate from a short extract. The median rises almost sevenfold between samples even though the typical spread barely changes. For BTC the rate moves in the opposite direction. A useful calibration would vary activity by session and test whether it reproduces the joint behavior of openings, spreads and same-price depth recovery. We did not refit the simulator to these test observations.

\hypertarget{AppendixD}{}
\section{Pilot study with address histories}
\subsection{Which part of the market can we observe?}
The pilot, the synchronized panel and the twelve reserved sessions share the same 1 December training source. The synchronized panel samples 32 sessions on fifteen dates. The twelve reserved sessions fall on nine of those dates. Their counts cannot be added to those of the pilot or to the masked pair tests.

The archive index points to compressed blocks. A block can start in the middle of an hourly file. We chose the block numbers before scoring later dates, decoded files from verified headers and retained complete records up to the last usable second. Two of fourteen sampled blocks contained no usable header. We extended two short prefixes into the next block. Together with the original development sample, this yielded three training files and the 23 later files in \protect\hyperlink{Table34}{Table~34}. Sampling by bytes can favor quiet hours, since more of them fit in a block.

\begin{table}[!htbp]\centering
\hypertarget{Table34}{}\caption{Pilot sample, December 2025 (UTC). Each row counted under Fit or Test is one address in a 20-second window. Only Fit uses 1 December. File durations on later dates include warm-up, histories and unused tails. A file can cover less than an hour.}
\small\setlength{\tabcolsep}{4pt}\medskip
\begin{tabular}{@{}lrrrrrr@{}}
\toprule
Asset & Days in December & Files & Seconds & Windows & Fit rows & Test rows\\
\midrule
BTC & 4, 12, 19, 29 & 4 & 4,939 & 134 & 4,189 & 16,176\\
ETH & 8, 27 & 8 & 25,845 & 862 & 4,199 & 22,152\\
SOL & 5, 11, 18, 26 & 11 & 33,066 & 1,086 & 1,442 & 55,320\\
\bottomrule
\end{tabular}
\end{table}
\subsection{How we define the earlier profile}
For two minutes we count each address's openings and sample the book after timestamp groups at least one second apart. An address qualifies if it opens at least ten orders per side and is present simultaneously on both sides within ten basis points of the midpoint in at least a tenth of the samples. We require at least 90 samples. Someone alternating between buying and selling may meet the count threshold but never have both quotes visible together.

We fix the profile list for the next five to twenty complete 20-second windows and recompute it after each subsequent two-minute history within the file. The classifier infers the earlier profile from current actions alone.

\subsection{What one account reveals over twenty seconds}
The pair study starts with anonymous orders and tries to reconstruct a link. We now take the grouping of orders by account as given. Can the pattern of an account's actions reveal the role assigned to it in the simulator? An observation is one account in a completed 20-second interval with at least eight new orders from that account. The intervals do not overlap. The same account can contribute again in a later interval. Anonymous depth alone cannot support this test.

\subsection{What counts as a correct signal?}
Both models flag the top quarter of eligible accounts at each interval end, rounding up and breaking ties by first appearance. We report precision, recall among eligible target observations and the false-positive rate among eligible observations outside the group.

Both models use the same gradient boosting settings (65 trees, up to seven leaves each, learning rate 0.075). The baseline uses order count, relative size, time gaps and the dispersion of sizes and gaps. The second model adds three measures of behavior. Does the account move its quotes on the same side with the midpoint within two seconds? Does it post again on that side within 500 ms of an order disappearing? When a level within 0.1\% of the midpoint loses at least half its volume, how often have total volume and the account's own volume recovered at that price one second later?

Only responses whose observation periods ended before the signal count. Account codes and roles are hidden from the trees. The simulator also distinguishes cancellations from fills. It lets us measure replenishment after a fill and compare quote changes with net passive purchases over the preceding two seconds, a rough proxy for inventory change. The model never sees the true position.

\subsection{When does behavior help?}
We trained on 40 runs under ordinary settings and tested on four disjoint sets of 32 new runs. Each run contributed two intervals after five seconds of warm-up. Of ten eligible accounts, four were dealers. The six controls included a frequent two-sided requoter, a price follower and a program placing successive orders on one side. The quota admits only three accounts per interval. Thus even a perfect ranking can cover at most 75\% of dealer observations.

\begin{table}[!htbp]\centering
\hypertarget{Table35}{}\caption{Recognizing simulated dealers from 20 seconds of account activity. Each regime has 32 runs and 640 account observations. Settings are order size in lots and maximum delay between sides in milliseconds. False/others counts flagged nondealer observations out of all nondealer observations.}
\small\setlength{\tabcolsep}{4pt}\medskip
\begin{tabular}{@{}lrrrrrr@{}}
\toprule
Regime (lots, ms) & Model & \shortstack[r]{Hits /\\flags} & \shortstack[r]{Precision\\(\%)} & \shortstack[r]{Hits /\\targets} & \shortstack[r]{Recall\\(\%)} & \shortstack[r]{False /\\others}\\
\midrule
Ordinary (4, 40) & Base & 192/192 & 100.0 & 192/256 & 75.0 & 0/384\\
Ordinary (4, 40) & Extended & 192/192 & 100.0 & 192/256 & 75.0 & 0/384\\
\midrule
Wide, slow (7, 300) & Base & 75/192 & 39.1 & 75/256 & 29.3 & 117/384\\
Wide, slow (7, 300) & Extended & 174/192 & 90.6 & 174/256 & 68.0 & 18/384\\
\midrule
Small, fast (2, 5) & Base & 192/192 & 100.0 & 192/256 & 75.0 & 0/384\\
Small, fast (2, 5) & Extended & 191/192 & 99.5 & 191/256 & 74.6 & 1/384\\
\midrule
Quiet (3, 180) & Base & 143/192 & 74.5 & 143/256 & 55.9 & 49/384\\
Quiet (3, 180) & Extended & 156/192 & 81.2 & 156/256 & 60.9 & 36/384\\
\bottomrule
\end{tabular}
\end{table}
The value of behavior depends on the quoting regime (\protect\hyperlink{Table35}{Table~35}). The largest improvement occurred with wide, slow quotes. The 95\% interval for the precision gain was 44.3 to 58.9 percentage points, based on 5,000 paired resamples of whole test runs with training fixed. The advantage disappeared when we restricted the model to features available without fill and cancellation labels. Several settings changed together, including update speed, so the comparison does not isolate a delay effect.

Under ordinary settings the baseline already reached the quota ceiling. The richer model offered no advantage with small, fast quotes and a smaller gain in the quiet market with a linear inventory adjustment. Even the strongest result concealed a weakness. With wide, slow quotes, false selections on artificial bursts of short-lived depth rose from 1 to 11 out of 64. A brief appearance and disappearance of depth alone establishes neither a trading role nor manipulation.

\subsection{What did the pilot find on later dates?}
We fit a new pair of models per asset on the first twenty windows of 1 December, a development date used in the pilot. Both models receive the same address groups in each later window. We give neither model the address code, its past profile, fills nor inventory. The baseline (B) uses size and timing. The full model (F) adds repricing, replacement and recovery. Our primary comparison fixes the features, eligibility rule and quota before scoring later days. Here and in the remaining address tests, a positive case is an address-window meeting the earlier quoting criterion. A hit is a selected positive case.

\begin{table}[!htbp]\centering
\hypertarget{Table36}{}\caption{Pilot test of prior two-sided quoting. Each case is one address in a 20-second window. Paired entries give the size and timing baseline (B) first and the behavioral model (F) second. Both select the same number. Gain is F minus B precision in percentage points.}
\small\setlength{\tabcolsep}{4pt}\medskip
\begin{tabular}{@{}lrrrrrr@{}}
\toprule
Asset & Positive & Flags & Hits B / F & Precision \% & Recall \% & Gain (pp)\\
\midrule
BTC & 6,914 & 4,095 & 2,798 / 3,651 & 68.33 / 89.16 & 40.47 / 52.81 & 20.83\\
ETH & 9,541 & 5,869 & 2,943 / 3,078 & 50.14 / 52.45 & 30.85 / 32.26 & 2.30\\
SOL & 30,904 & 14,243 & 11,790 / 12,306 & 82.78 / 86.40 & 38.15 / 39.82 & 3.62\\
\bottomrule
\end{tabular}
\end{table}
On BTC, roughly nine out of ten flags from the full model were correct, yet the shortlist missed nearly half the positive observations (\protect\hyperlink{Table36}{Table~36}). There were far more observations on the prior list than places available for review. In the same test, false flags fell from 1,297 to 444 among 9,262 negatives on BTC, from 2,926 to 2,791 among 12,611 on ETH and from 2,453 to 1,937 among 24,416 on SOL.

\protect\hyperlink{Figure13}{Figure~13} shows why pooling can mislead. The full model improved on all four BTC dates and all four SOL dates. On ETH it gained 156 hits out of 1,096 flags on 8 December and lost 21 out of 4,773 on 27 December. The latter day accounts for seven of eight ETH files. Dates differ across assets. An asset comparison can therefore reflect market conditions or simply which hours the archive yielded.

\begin{figure}[!htbp]\centering\hypertarget{Figure13}{}\includegraphics[width=.98\linewidth]{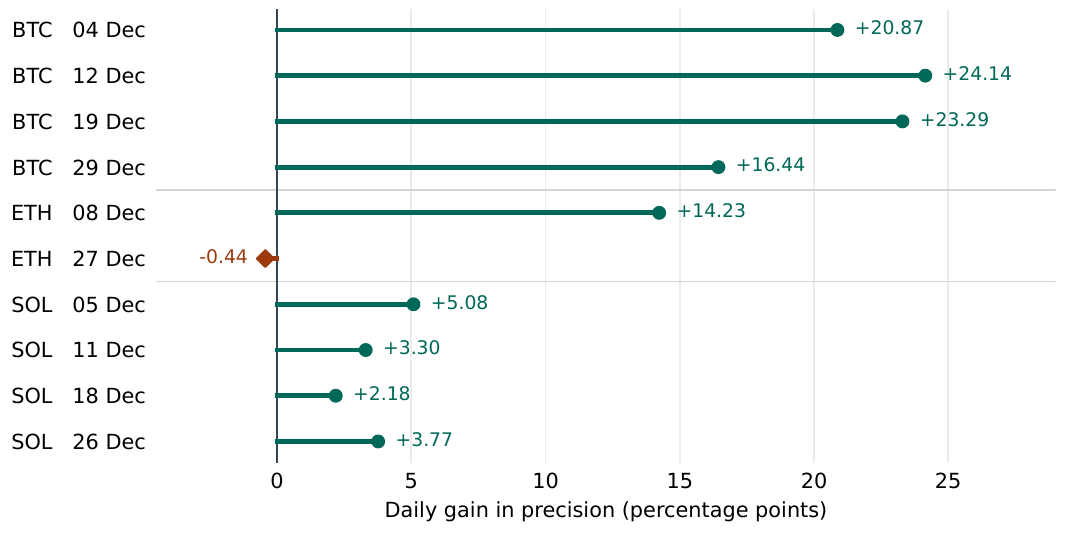}\caption{Pilot test of earlier two-sided quoting. Each point pools that day's alerts and shows behavioral minus baseline precision in percentage points. The contracts were sampled on different UTC dates in December 2025.}\end{figure}
Resampling whole dates gives central 95\% ranges of 17.76 to 23.82 percentage points on BTC, -0.44 to 14.23 on ETH and 2.55 to 4.78 on SOL. These are sensitivity summaries with only two or four date clusters. Removing one date at a time leaves gains of 19.77 to 22.44 points on BTC and 3.01 to 4.22 on SOL. Repeated addresses and a common history make the 2,082 windows dependent.

\subsection{Could we simply count buys and sells?}
After the main test we added three transparent checks. Count ranks by current openings. Min uses the smaller of the buy and sell counts. Share divides Min by Count. These checks directly exploit the persistence of two-sided activity without observing the earlier list.

\begin{table}[!htbp]\centering
\hypertarget{Table37}{}\caption{Correct selections of prior two-sided addresses in the pilot. Count uses all new orders, Min the smaller of buy and sell counts and Share their minimum divided by Count. Unseen excludes addresses used to train on that asset. We rerank and round the quota up within each window.}
\small\setlength{\tabcolsep}{4pt}\medskip
\begin{tabular}{@{}lrrrrrrrrr@{}}
\toprule
Asset & Scope & Rows & Positive & Flags & B & F & Count & Min & Share\\
\midrule
BTC & All & 16,176 & 6,914 & 4,095 & 2,798 & 3,651 & 2,117 & 2,719 & 3,312\\
BTC & Unseen & 3,059 & 1,204 & 815 & 440 & 608 & 261 & 442 & 625\\
ETH & All & 22,152 & 9,541 & 5,869 & 2,943 & 3,078 & 3,798 & 4,459 & 4,077\\
ETH & Unseen & 2,431 & 584 & 974 & 256 & 242 & 313 & 353 & 336\\
SOL & All & 55,320 & 30,904 & 14,243 & 11,790 & 12,306 & 8,710 & 10,647 & 11,373\\
SOL & Unseen & 7,648 & 4,385 & 2,333 & 1,717 & 1,727 & 2,018 & 2,063 & 1,775\\
\bottomrule
\end{tabular}
\end{table}
On ETH, even total activity beat both fitted trees. On the unseen subsets a simple rule beat F on every asset, although the winning rule differed (\protect\hyperlink{Table37}{Table~37}). The subsets contain 106, 85 and 83 distinct addresses, respectively. They can recur in the test. An unseen address need not represent a new owner. Excluding addresses with no openings in the preceding history instead preserves the sign of all three pooled gains.

\subsection{Do neighboring addresses add information?}
We connect two addresses if they both opened orders during the same second. The weight counts such seconds. A temporal convolutional network (CNN) summarizes each address's own activity. The graph version adds the weighted average of its neighbors' summaries, following the general idea of neighborhood aggregation \cite{hamilton,kipf}. Two traders reacting to the same price move can become neighbors without ever trading with each other.

\begin{table}[!htbp]\centering
\hypertarget{Table38}{}\caption{Prior two-sided quoting in the pilot. Entries count correct alerts at the quota on the right. The first three models use behavioral features trained on the named contract. Logistic regression, CNN and the graph model train on the test contract shown in each row.}
\small\setlength{\tabcolsep}{4pt}\medskip
\begin{tabular}{@{}lrrrrrrr@{}}
\toprule
Test & BTC fit & ETH fit & SOL fit & Logit & CNN & Graph & Flags\\
\midrule
BTC & 3,651 & 3,563 & 3,319 & 3,199 & 3,527 & 3,590 & 4,095\\
ETH & 3,133 & 3,078 & 3,673 & 3,610 & 3,822 & 3,510 & 5,869\\
SOL & 12,368 & 12,584 & 12,306 & 12,829 & 13,368 & 13,340 & 14,243\\
\bottomrule
\end{tabular}
\end{table}
Adding neighbors improved the CNN on BTC and reduced hits on ETH and SOL (\protect\hyperlink{Table38}{Table~38}). The CNN alone led the fitted models on SOL. On ETH the model fitted on SOL beat the domestic tree, yet still trailed the simple minimum count. The transfer exercise allows the same address to operate across assets. It tests a change of market, without guaranteeing a change of participants.

\subsection{Which responses mattered?}
\begin{table}[!htbp]\centering
\hypertarget{Table39}{}\caption{Pilot hits after refitting without repricing (A), replacement (B) or volume recovery (C) at the quotas in \protect\hyperlink{Table36}{Table~36}. In a separate matched test, Paired counts how often the baseline and behavioral model rank the address with prior two-sided quotes above its control. Pairs gives the denominator.}
\small\setlength{\tabcolsep}{4pt}\medskip
\begin{tabular}{@{}lrrrrrr@{}}
\toprule
Asset & Full & Omit A & Omit B & Omit C & Paired B / F & Pairs\\
\midrule
BTC & 3,651 & 3,138 & 3,605 & 3,328 & 4,109 / 4,904 & 5,756\\
ETH & 3,078 & 3,520 & 2,914 & 3,106 & 3,116 / 3,177 & 5,651\\
SOL & 12,306 & 11,769 & 12,476 & 12,067 & 14,361 / 15,445 & 19,433\\
\bottomrule
\end{tabular}
\end{table}
Removing repricing hurt most on BTC and helped on ETH (\protect\hyperlink{Table39}{Table~39}). Permuting the mismatch between quote and midpoint changes within windows cost the fitted model 1,394, 893 and 1,672 hits on BTC, ETH and SOL. A fitted model can rely heavily on a variable even when training without its whole group works better. The permutation measures reliance and can disrupt correlations. It establishes no causal effect.

For the paired check we match positive and negative observations in the same window, closest first by log opening count, within a factor of 1.5 and without replacement. Both face the same spread and volatility summary. A win requires a strictly higher score for the positive case. The modest separation on ETH is consistent with instability across regimes. Below or at its median midpoint variation the precision difference was -13.14 points, above it +9.58. The ETH median was zero.

\subsection{Liquidity and the next price move}
We now use the observed earlier list directly, without classifier selection. At each window end we total the reported sizes within ten basis points of the midpoint. For each price and side that lost at least half its volume, we count an affected eligible address if its own size fell. We check whether that address restored its own size at that price one second later. The same loss can affect several addresses.

\begin{table}[!htbp]\centering
\hypertarget{Table40}{}\caption{Addresses with prior two-sided quotes. Share is their fraction of near-mid volume. The next columns count restorations at the same price after one second out of affected cases, by profile. All and Profile count correct 20-second midpoint forecasts using all orders or only profile orders. Moves excludes flat prices.}
\small\setlength{\tabcolsep}{4pt}\medskip
\begin{tabular}{@{}lrrrrrrr@{}}
\toprule
Asset & Share \% & Own, profile & Own, other & Flat / total & All & Profile & Moves\\
\midrule
BTC & 91.51 & 4,625 / 103,811 & 452 / 66,644 & 8 / 126 & 62 & 68 & 118\\
ETH & 72.67 & 7,214 / 57,519 & 671 / 23,994 & 533 / 818 & 184 & 186 & 285\\
SOL & 86.14 & 10,775 / 115,421 & 2,016 / 56,911 & 151 / 1,031 & 496 & 496 & 880\\
\bottomrule
\end{tabular}
\end{table}
The prior list accounted for a majority of measured size in all three samples (\protect\hyperlink{Table40}{Table~40}). Its addresses more often restored their own size after a loss. These associations depend on the reconstruction in \protect\hyperlink{Section4}{Section~4}. The profile already selects persistent quotes near the midpoint, so part of the contrast follows from the definition.

We use the sign of bid size minus ask size to predict the sign of the midpoint change over the next 20 seconds. We compare adjacent eligible windows only, dropping flat moves and requiring both signals to be nonzero. Restricting orders to the prior list adds six correct calls on BTC, two on ETH and none on SOL. Flat periods dominate ETH. This conditional exercise provides little evidence for incremental forecasting power. We did not simulate execution or costs here.

\clearpage
\hypertarget{AppendixE}{}
\section{Synchronized tests of address behavior}
The pilot left an ambiguity on ETH. A single date supplied most files, and the gain from behavioral features changed sign between the two dates. To reduce this dependence on the calendar, we compare contracts during exactly the same seconds. We keep the original training date, the earlier profile, the input variables and the rule for allocating review slots. This design changes the test population without giving the model new training examples.

\subsection{A common clock for three markets}
We fit each model on its own market on 1 December, using one history from 00:05 to 00:07 and twenty subsequent windows ending at 00:13:40. We then evaluate on 17--31 December. Pilot file sizes suggested that the last fifteen days would provide more coverage within the download allowance. The design fixed three target hours per day and allowed a common shift of up to two hours on that date, preferring the nearest hour and then the earlier one. File availability and time checks determined the final schedule before scoring.

\begin{figure}[!htbp]\centering\hypertarget{Figure14}{}\includegraphics[width=.98\linewidth]{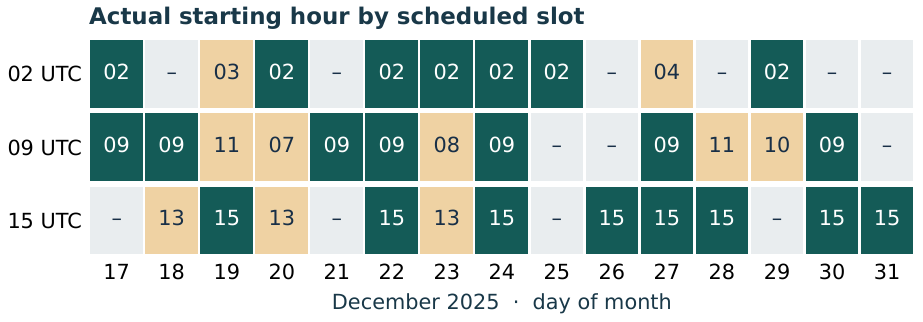}\caption{Synchronized sampling for BTC, ETH and SOL in December 2025. Rows give scheduled UTC hours. Each of the 45 cells shows an exact match (dark), a replacement hour (light, numbered) or a missed slot (dash).}\end{figure}
The additional download used 4.95 GB of a 5 GB budget, with earlier extracts reused. Of 52 candidate hours with three streams of statuses, five failed time checks. Four had nonmonotone timestamps on 20 or 21 December and one started too late. Some candidates cover the same target. \protect\hyperlink{Figure14}{Figure~14} shows the 32 retained sessions, 22 exactly on schedule. Every date contributes at least one exact slot. Only 22 and 24 December supply all three exact slots. Missing sessions limit inference about time of day.

Each session uses the first 35 minutes of an hourly file. Five minutes of warm-up precede four cycles. Each cycle starts with a two-minute history followed by consecutive 20-second scoring windows. The four cycles contain 20, 20, 20 and 6 windows. The earlier label stays fixed within a cycle. The last window in a full cycle begins 380 seconds after history ends. The train and test hours are disjoint, but neighboring observations share labels and market conditions.

We reject a history or scoring interval with a missing side or a best bid equal to the best ask (locked) or above it (crossed). An address needs at least eight openings in the scoring window. Absence from the earlier qualifying set counts as a negative, including inactivity in that history. We retain only common valid windows. All 2,112 scheduled scoring windows in the retained sessions survived for each market, or 11 hours 44 minutes of scored time per asset. \protect\hyperlink{Table41}{Table~41} separates repeated observations from distinct addresses.

\begin{table}[!htbp]\centering
\hypertarget{Table41}{}\caption{Synchronized study across 32 sessions. Train and Test count observations of one address in one 20-second window. Positive counts test cases with earlier two-sided quotes. Quota sums selections across windows. The final columns count distinct test addresses and those unseen in same-market training.}
\small\setlength{\tabcolsep}{4pt}\medskip
\begin{tabular}{@{}lrrrrrr@{}}
\toprule
Market & Train & Test & Positive & Quota & Addresses & New\\
\midrule
BTC & 4189 & 201616 & 83823 & 51211 & 563 & 304\\
ETH & 4199 & 180449 & 84944 & 45908 & 444 & 205\\
SOL & 1442 & 104091 & 55037 & 26815 & 229 & 143\\
\bottomrule
\end{tabular}
\end{table}
The three markets contribute 486,156 address-windows in total. An active address can recur across windows, and several windows refer to the same history. Pooling the rows as independent trials would give a misleading impression of precision. We therefore repeat the date-level comparison used in the pilot.

\subsection{Uncertainty and reuse of dates}
The prespecified contrast in this panel is the difference in precision of F and B. For each comparison we resample whole UTC dates in pairs across models and recompute the ratio of summed hits to summed quotas. The tables give central 95\% bootstrap intervals in percentage points. These intervals condition on the fitted models and observed dates. They capture neither variation across training days nor all dependence induced by recurring addresses. We use no multiplicity correction for exploratory comparisons.

The pilot in \protect\hyperlink{AppendixD}{Appendix~D} included 18, 19, 26, 27 and 29 December. Three asset-hour files recur directly. We therefore also analyze the remaining ten dates and, separately, sessions exactly on schedule. These are overlapping checks on the same study. The graph diagnostics and the decline analysis were motivated by observed results.

\subsection{Holding the number of signals fixed}
Here $i$ denotes an address and $P$ counts positive cases. For each window $w$, let $n_w$ be the number of eligible addresses, $S_w$ the shortlist and $y_{iw}$ an indicator equal to one if address $i$ had the earlier profile and zero otherwise. Following \protect\hyperlink{AppendixD}{Appendix~D}, we use the quarter rule with ties settled by first appearance. We sum the number of flags $K$, the number of positive observations $P$ and the hits $T$ across windows within a market.

\[
|S_w|=\lceil n_w/4\rceil,\quad K=\sum_w |S_w|,\quad P=\sum_{w,i}y_{iw},\quad T=\sum_w\sum_{i\in S_w}y_{iw}.
\]
\[
\mathrm{Precision}=T/K,\qquad \mathrm{Recall}=T/P.
\]
A false flag uses one of the $K-T$ review slots assigned to cases outside the profile. The $P-T$ misses include cases that even a perfect ranking could not admit when positives outnumber slots in a window. This distinction also explains why the fractions here cannot be compared directly with the pair and order results in \protect\hyperlink{Table25}{Table~25}.

At equal quotas F finds more prior two-sided profiles on every market (\protect\hyperlink{Table42}{Table~42}). The direction holds on 13 of 15 BTC dates and every ETH and SOL date. Giving dates equal weight instead of pooling selections preserves the ordering. The smaller gain on SOL coincides with a stronger baseline. These comparisons do not isolate an effect of an asset's liquidity.

\begin{table}[!htbp]\centering
\hypertarget{Table42}{}\caption{Detecting prior two-sided quoting in synchronized windows. B and F count correct alerts from the baseline and behavioral models. Precision and recall are percentages. Gain and its 95\% interval by date measure F minus B precision in percentage points. \protect\hyperlink{Table41}{Table~41} gives denominators.}
\small\setlength{\tabcolsep}{4pt}\medskip
\begin{tabular}{@{}lrrrrrrrr@{}}
\toprule
Asset & B & F & Prec. B & Prec. F & Rec. B & Rec. F & Gain & 95\%\\
\midrule
BTC & 32932 & 40644 & 64.31 & 79.37 & 39.29 & 48.49 & 15.06 & [11.63, 17.91]\\
ETH & 31417 & 36231 & 68.43 & 78.92 & 36.99 & 42.65 & 10.49 & [8.91, 12.13]\\
SOL & 21099 & 22501 & 78.68 & 83.91 & 38.34 & 40.88 & 5.23 & [4.40, 5.97]\\
\bottomrule
\end{tabular}
\end{table}
The choice of benchmark changes the interpretation (\protect\hyperlink{Table43}{Table~43}). On BTC the share rule actually finds more cases than F. The date interval for F minus share spans zero. On ETH and SOL the extended model has a higher pooled count than the share rule. A comparison restricted to size and timing would miss how much of the target can be recovered by measuring the two sides directly.

\begin{table}[!htbp]\centering
\hypertarget{Table43}{}\caption{Correct alerts for prior two-sided quoting at equal quotas. Count uses all new orders, Min the smaller side count and Share the ratio of Min to Count. Compare the full behavioral model (F) with refits omitting repricing (A), replacement (B) or depth recovery (C).}
\small\setlength{\tabcolsep}{4pt}\medskip
\begin{tabular}{@{}lrrrrrrrr@{}}
\toprule
Market & Quota & Count & Min & Share & F & Omit A & Omit B & Omit C\\
\midrule
BTC & 51211 & 23646 & 36701 & 41210 & 40644 & 35890 & 39664 & 37025\\
ETH & 45908 & 20905 & 28014 & 34579 & 36231 & 32747 & 35797 & 35906\\
SOL & 26815 & 15959 & 19261 & 20572 & 22501 & 21120 & 22681 & 22076\\
\bottomrule
\end{tabular}
\end{table}
Removing repricing costs the most hits among the three omissions on every market. Recovery adds relatively little on ETH. On SOL omitting replacement increases the hit count. These are conditional comparisons after refitting. Several signals can reflect the same underlying activity and recovery is particularly sensitive to measurement of size.

\subsection{How selective is a shared second?}
The co-activity graph in \protect\hyperlink{Table38}{Table~38} helped on BTC in the pilot. One explanation is that the neighbors capture more context than an address's own sequence. Another is that almost everyone trades in the same seconds during a busy period. To tell these possibilities apart, we examine the network before interpreting the scores.

The underlying graph connects addresses to the seconds in which they opened orders. Its projection connects addresses to one another and weights each link by the number of shared seconds. Activity on the same side qualifies. Even the maximum weight is compatible with two addresses never having traded with each other. Let $W^{\mathrm{time}}_{ij}$ denote this weight after excluding self-links. We normalize the weights and calculate an effective number of neighbors for each connected address. The normalized weights $p_{ij}$ give each neighbor's share of the total weight for address $i$. The effective count $d_i^{\mathrm{eff}}$ is smaller when a few neighbors dominate.

\[
p_{ij}=\frac{W^{\mathrm{time}}_{ij}}{\sum_j W^{\mathrm{time}}_{ij}},\qquad d_i^{\mathrm{eff}}=\frac{1}{\sum_j p_{ij}^2}.
\]
We assign zero to isolates. This diagnostic helps distinguish a dense graph with a few influential edges from one that averages over much of the market.

The network projection leaves almost every pair connected (\protect\hyperlink{Table44}{Table~44}). This persists after accounting for edge weights. For BTC the typical effective neighborhood spans roughly four fifths of the typical node count. A shared second is an easy condition to meet when every retained address has opened several orders.

\begin{table}[!htbp]\centering
\hypertarget{Table44}{}\caption{Two addresses are linked if they submitted orders in the same second. Degree counts neighbors and Effective discounts weak ties. We average these within each graph and report medians across 2,112 graphs per market. Isolates counts all observations without neighbors.}
\small\setlength{\tabcolsep}{4pt}\medskip
\begin{tabular}{@{}lrrrrr@{}}
\toprule
Market & Nodes & Density,\% & Degree & Effective & Isolates\\
\midrule
BTC & 97 & 98.11 & 93.60 & 77.46 & 0\\
ETH & 78 & 98.42 & 75.31 & 65.08 & 1\\
SOL & 52 & 99.09 & 50.55 & 43.66 & 0\\
\bottomrule
\end{tabular}
\end{table}
The temporal CNN has the highest pooled hit count in this initial comparison on each market (\protect\hyperlink{Table45}{Table~45}). It observes separate buy and sell channels and local timing. F has no explicit buy and sell counts. Consequently this comparison changes both the representation and the estimator. A matched-input comparison would be required to attribute the gain to convolution.

\begin{table}[!htbp]\centering
\hypertarget{Table45}{}\caption{Prior two-sided quoting at equal quotas. The temporal CNN columns give hits out of quota, precision and recall (\%). Graph counts hits after adding neighbors. Differences compare CNN with behavioral trees (F) and the graph model with CNN, in percentage points of precision with 95\% intervals by date.}
\small\setlength{\tabcolsep}{4pt}\medskip
\begin{tabular}{@{}lrrrrrrrr@{}}
\toprule
Market & CNN/Quota & Prec. & Rec. & CNN-F & 95\% & Graph & G-CNN & 95\%\\
\midrule
BTC & 43339/51211 & 84.63 & 51.70 & 5.26 & [2.58, 8.86] & 43029 & -0.61 & [-1.81, 0.45]\\
ETH & 38591/45908 & 84.06 & 45.43 & 5.14 & [1.87, 8.99] & 37340 & -2.73 & [-6.48, 0.42]\\
SOL & 24745/26815 & 92.28 & 44.96 & 8.37 & [5.18, 12.45] & 24700 & -0.17 & [-0.32, -0.01]\\
\bottomrule
\end{tabular}
\end{table}
The graph variant loses correct selections on all three markets in aggregate. The intervals include zero for BTC and ETH. On SOL the loss is small and the upper endpoint is close to zero. \protect\hyperlink{Figure15}{Figure~15} shows reversals on individual dates. Averaging over a broad neighborhood could dilute local distinctions. Density alone cannot establish that mechanism. The larger classifier, training variation and the one-second discretization are competing explanations.

\begin{figure}[!htbp]\centering\hypertarget{Figure15}{}\includegraphics[width=.98\linewidth]{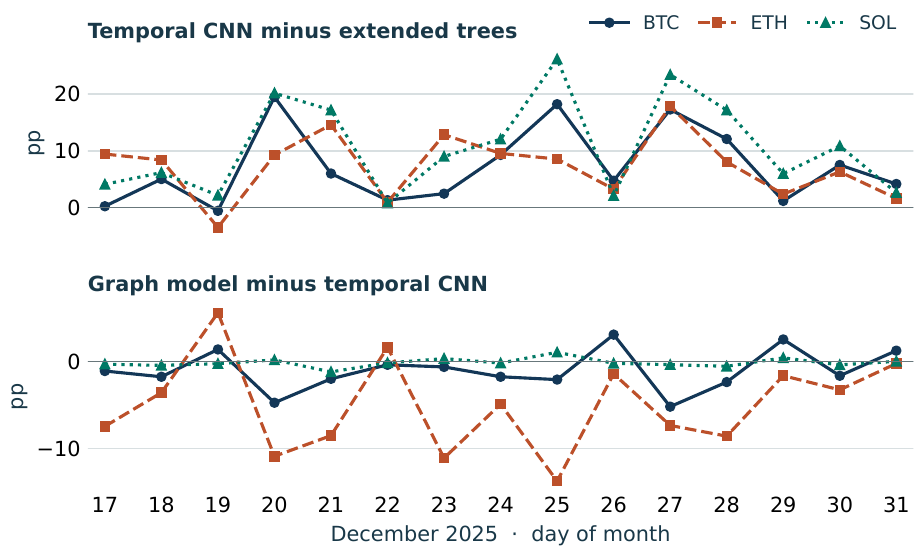}\caption{Daily differences in precision for identifying prior two-sided quoting at equal quotas. Top, temporal CNN minus behavioral trees. Bottom, graph model minus CNN. Positive values favor the first model. Scales differ and both use percentage points.}\end{figure}
\subsection{Which results depend on the sample?}
The main ordering of F versus B survives both restrictions in \protect\hyperlink{Table46}{Table~46}. The CNN also remains ahead of F in each pooled subset. Exact slots remove time shifts. Removing pilot dates addresses the influence of prior inspection. Neither restriction changes the single development date, which could favor activity patterns specific to that day.

\begin{table}[!htbp]\centering
\hypertarget{Table46}{}\caption{Two overlapping checks on the synchronized sample. Exact keeps 22 sessions on schedule (15 dates). Excluding pilot dates leaves 21 sessions (10 dates). Models report correct alerts. Gain is behavioral minus baseline precision in percentage points with a 95\% interval by date.}
\small\setlength{\tabcolsep}{4pt}\medskip
\begin{tabular}{@{}lrrrrrrrr@{}}
\toprule
Market & Sample & Quota & B & F & Gain & 95\% & CNN & Graph\\
\midrule
BTC & Exact & 36484 & 23525 & 29437 & 16.20 & [12.69, 18.58] & 31256 & 31125\\
BTC & No pilot & 30918 & 18630 & 23738 & 16.52 & [11.74, 19.36] & 25775 & 25343\\
ETH & Exact & 32303 & 22089 & 25716 & 11.23 & [9.61, 12.56] & 27424 & 26645\\
ETH & No pilot & 27799 & 18635 & 21740 & 11.17 & [9.14, 12.78] & 23725 & 22324\\
SOL & Exact & 19046 & 15200 & 16138 & 4.92 & [3.91, 5.75] & 17609 & 17562\\
SOL & No pilot & 16784 & 12817 & 13721 & 5.39 & [4.11, 6.50] & 15323 & 15298\\
\bottomrule
\end{tabular}
\end{table}
\subsection{Addresses absent from training}
We next restrict each window to addresses absent from that asset's training rows and recompute its quota. This population can include established accounts that happened to be inactive or ineligible during training. We retain the scores calculated with the original market context. Neural networks were not evaluated on this restriction.

\begin{table}[!htbp]\centering
\hypertarget{Table47}{}\caption{Detecting earlier two-sided quoting among addresses absent from same-market training. We rerank within each window after exclusion. Model columns count hits. F minus B is the precision gain of behavioral over baseline features in percentage points with a 95\% interval.}
\small\setlength{\tabcolsep}{4pt}\medskip
\begin{tabular}{@{}lrrrrrrrrr@{}}
\toprule
Market & Cases & Positive & Quota & B & F & Min & Share & F-B & 95\%\\
\midrule
BTC & 45060 & 15275 & 12043 & 6024 & 8173 & 6580 & 8596 & 17.84 & [14.37, 20.36]\\
ETH & 29602 & 11429 & 8232 & 4689 & 5239 & 4978 & 5722 & 6.68 & [4.55, 8.26]\\
SOL & 17308 & 8648 & 5138 & 2950 & 2918 & 4310 & 3491 & -0.62 & [-4.18, 2.93]\\
\bottomrule
\end{tabular}
\end{table}
The share rule beats F in pooled hits on all three markets in \protect\hyperlink{Table47}{Table~47}. SOL gives the clearest warning. Its earlier advantage over the baseline disappears and the minimum-side count produces the most correct selections. The high precision for the full SOL sample offers little guidance about which model to choose for unfamiliar addresses.

\subsection{Training on a different contract}
We apply each fitted F model directly to each target market (\protect\hyperlink{Table48}{Table~48}). For BTC the within-market model leads. ETH comes close to a tie between BTC and ETH training. On SOL the ETH fit even exceeds the local fit. These comparisons share synchronized market conditions and may include the same addresses across contracts. They cannot establish transport to another venue.

\begin{table}[!htbp]\centering
\hypertarget{Table48}{}\caption{Can a behavioral model trained on one market detect prior two-sided quoting on another? Rows identify the test market and columns the training market. Compare correct alerts within a row at its fixed quota.}
\small\setlength{\tabcolsep}{4pt}\medskip
\begin{tabular}{@{}lrrrr@{}}
\toprule
Test & Quota & BTC & ETH & SOL\\
\midrule
BTC & 51211 & 40644 & 38506 & 35450\\
ETH & 45908 & 36110 & 36231 & 33025\\
SOL & 26815 & 21523 & 22867 & 22501\\
\bottomrule
\end{tabular}
\end{table}
\subsection{Which pilot findings changed?}
With synchronized clocks, F improved on B on every ETH date. Yet a stronger comparator still changes the interpretation. For ETH the gain of F over the share rule is 3.60 percentage points, with a date interval from -0.71 to 6.93. As on BTC, zero remains plausible. Only on SOL is the corresponding interval wholly positive, from 2.03 to 11.65 points. Restricting the ranking to unfamiliar addresses reverses even that comparison. For applications to new participants, \protect\hyperlink{Table47}{Table~47} provides a more relevant warning than the high pooled precision in \protect\hyperlink{Table45}{Table~45}.

The sign of the BTC comparison between the graph and the temporal CNN reverses from \protect\hyperlink{Table38}{Table~38} to \protect\hyperlink{Table45}{Table~45}. Within the selected decline, the graph gains on ETH despite its lower pooled count. The first contrast warns against choosing an architecture from a short pilot. The second suggests testing an interaction with market activity on a new sample. The data do not establish that adding edges is useful in falling markets.

\hypertarget{AppendixF}{}
\section{Activity graphs and robustness checks}
\subsection{A ceiling on recall in the grouped test}
For the remaining address tests we restore grouping and use all 66 scoring windows of each prefix. The twelve reserved sessions yield 792 aligned windows per market and 107,460 address-windows in total. The positive label is again earlier two-sided quoting. If $P_w$ addresses qualify and the quota is $K_w$, even an oracle can return only $\min(P_w,K_w)$ correct signals. Writing $C$ for the attainable number of hits, we report both ordinary recall and the fraction of attainable hits recovered.

\[
C=\sum_w\min(P_w,K_w),\qquad \mathrm{Recall}_{\max}=C/P,\qquad \mathrm{Efficiency}=T/C.
\]
\begin{table}[!htbp]\centering
\hypertarget{Table49}{}\caption{How many prior two-sided profiles can the CNN find when it selects a quarter of eligible addresses per window? Ceiling sums the smaller of profile count and quota in each window. Max. gives the resulting recall limit, Eff. the fraction of attainable hits recovered. Hrs counts sampled hour segments.}
\small\setlength{\tabcolsep}{4pt}\medskip
\begin{tabular}{@{}lrrrrrrrr@{}}
\toprule
Asset & Hrs & Positive & Flags & Ceiling & Hits & Rec. & Max.\% & Eff.\%\\
\midrule
BTC & 32 & 83823 & 51211 & 50686 & 43339 & 51.70 & 60.47 & 85.50\\
BTC & 12 & 19221 & 12347 & 12135 & 10023 & 52.15 & 63.13 & 82.60\\
ETH & 32 & 84944 & 45908 & 45556 & 38591 & 45.43 & 53.63 & 84.71\\
ETH & 12 & 15284 & 8974 & 8816 & 7355 & 48.12 & 57.68 & 83.43\\
SOL & 32 & 55037 & 26815 & 26786 & 24745 & 44.96 & 48.67 & 92.38\\
SOL & 12 & 13653 & 6461 & 6441 & 5884 & 43.10 & 47.18 & 91.35\\
\bottomrule
\end{tabular}
\end{table}
On SOL in the 32-session panel, 28,251 of the 30,292 missed cases exceed available capacity. Another 2,041 misses could be recovered by a different ranking (\protect\hyperlink{Table49}{Table~49}). These are counts, and we cannot identify which particular addresses the quota prevented us from selecting. \protect\hyperlink{Figure16}{Figure~16} varies the budget and shows why a high fraction of attainable hits still leaves many addresses outside the list.

\begin{figure}[!htbp]\centering\hypertarget{Figure16}{}\includegraphics[width=.98\linewidth]{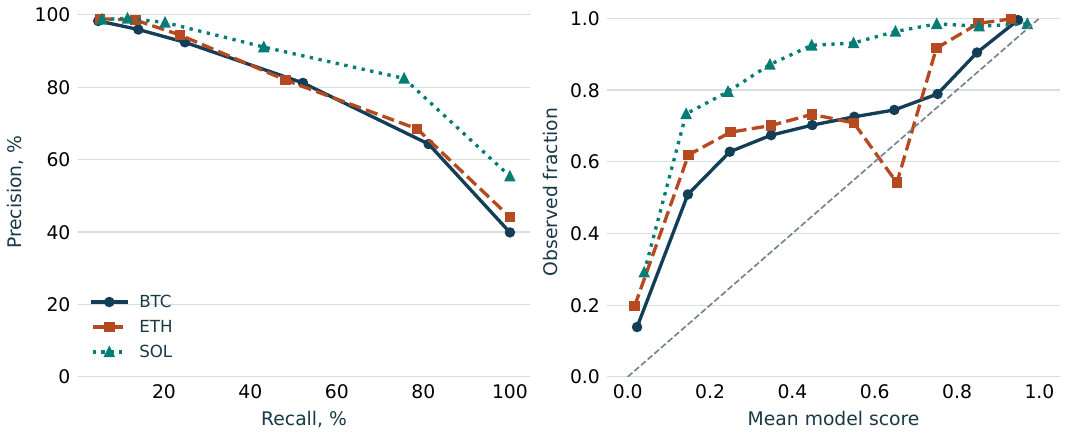}\caption{Temporal CNN on reserved hours. Left, precision and recall for earlier two-sided quoting as more addresses are selected. Right, how often the profile is observed at each predicted probability, averaged in bins of width 0.1. The diagonal marks perfect calibration.}\end{figure}
\newpage
\subsection{Two explanations for a dense graph}
If addresses independently occupy $k_i$ and $k_j$ seconds out of twenty uniformly without replacement, their overlap $X$ follows the hypergeometric law.

\[
\Pr(X=x)=\frac{\binom{k_i}{x}\binom{20-k_i}{k_j-x}}{\binom{20}{k_j}}.
\]
We first average the probability of at least one overlap. We also apply the Benjamini--Hochberg (BH) procedure for multiple testing at 0.05 to screen for unusually large overlaps across unordered pairs separately in each window. The second benchmark randomizes the binary incidence matrix by swapping complementary entries of two rows in two columns. This preserves activity by address and by second. We make five rounds of random disjoint row pairings with at most one switch per pair per round.

\begin{table}[!htbp]\centering
\hypertarget{Table50}{}\caption{Mean density (\%) of 792 shared-second graphs per asset. Row preserves each address's activity, Both also preserves activity per second. BH filters links for unusually frequent overlap. Empty counts graphs left without links. Price uses all submitters in the first window of each session and requires the same side and price.}
\small\setlength{\tabcolsep}{4pt}\medskip
\begin{tabular}{@{}lrrrrrr@{}}
\toprule
Asset & Observed & Row & Both & BH & Empty & Price\\
\midrule
BTC & 97.07 & 87.92 & 97.51 & 6.85 & 400 & 24.62\\
ETH & 95.71 & 81.31 & 95.54 & 5.91 & 338 & 26.12\\
SOL & 96.38 & 84.46 & 96.40 & 5.45 & 369 & 38.63\\
\bottomrule
\end{tabular}
\end{table}
The two-margin control comes within half a percentage point of observed mean density on every market (\protect\hyperlink{Table50}{Table~50}). Uniform timing misses a common market rhythm. Five switch rounds do not guarantee uniform sampling, and overlapping tests share nodes. We use BH as a sparsification rule. Neither a retained edge nor the difference from the uniform benchmark establishes coordination.

\subsection{Equal inputs and changing training dates}
To separate information from architecture, we give the logistic model, boosted trees, LightGBM, temporal convolutions, recurrent networks and a Transformer the same four log-count series \cite{light,dilated,attention}. For the flat models, we concatenate the four series into a single list of 80 inputs. Two other comparisons change the information set. One combines behavioral variables and all sequence entries. The other refits trees every three dates on the original training data plus earlier nonreserved sessions. No reserved outcomes update the weights. The four series count buys, sells, orders near the midpoint and removals each second. Dilated CNN skips positions within its filters to span a longer interval. GRU (gated recurrent unit) and LSTM (long short-term memory) networks carry information from one second to the next.

\begin{table}[!htbp]\centering
\hypertarget{Table51}{}\caption{Prior two-sided quoting in reserved hours. The first three columns count hits out of 12,347 BTC, 8,974 ETH and 6,461 SOL alerts. The next three give precision (\%). Rolling fits use more training data. Synthetic F trains only on simulated profiles.}
\small\setlength{\tabcolsep}{4pt}\medskip
\begin{tabular}{@{}lrrrrrr@{}}
\toprule
Method & BTC & ETH & SOL & BTC\% & ETH\% & SOL\%\\
\midrule
Side minimum & 10489 & 7129 & 5534 & 85.0 & 79.4 & 85.7\\
Side share & 10200 & 7021 & 5166 & 82.6 & 78.2 & 80.0\\
Base & 7152 & 5333 & 4419 & 57.9 & 59.4 & 68.4\\
Behavior & 8521 & 6097 & 4676 & 69.0 & 67.9 & 72.4\\
Flat trees & 8501 & 5164 & 5827 & 68.9 & 57.5 & 90.2\\
Logistic & 7986 & 5575 & 5280 & 64.7 & 62.1 & 81.7\\
LightGBM & 8501 & 5164 & 5827 & 68.9 & 57.5 & 90.2\\
CNN & 10023 & 7355 & 5884 & 81.2 & 82.0 & 91.1\\
Dilated CNN & 9871 & 7384 & 5836 & 79.9 & 82.3 & 90.3\\
GRU & 9517 & 6422 & 5596 & 77.1 & 71.6 & 86.6\\
LSTM & 10049 & 7654 & 5666 & 81.4 & 85.3 & 87.7\\
TRANSFORMER & 10524 & 7279 & 5993 & 85.2 & 81.1 & 92.8\\
Trees + series & 8678 & 5850 & 5027 & 70.3 & 65.2 & 77.8\\
Rolling F & 10540 & 7722 & 5903 & 85.4 & 86.0 & 91.4\\
Rolling flat & 10841 & 7554 & 6007 & 87.8 & 84.2 & 93.0\\
Synthetic F & 8183 & 5789 & 4612 & 66.3 & 64.5 & 71.4\\
\bottomrule
\end{tabular}
\end{table}
On the same inputs the CNN exceeds the flat trees on each market, but other sequence encoders also perform well (\protect\hyperlink{Table51}{Table~51}). On BTC even the side minimum exceeds this particular CNN fit. Updating the sample improves both tree variants on every contract. Calendar adaptation and additional training volume change together, so we cannot separate their effects. Model comparisons beyond the original baseline are exploratory.

\subsection{A selective neighborhood or a market average?}
We compare the full weighted graph with a mean over all other addresses, then restrict each address to at most eight neighbors. Alternatives use overlap above its independent expectation, activity followed one second later by a neighbor's activity, simultaneous removals and neighbors' openings, cosine similarity of log totals, BH links and switched incidence. A four-layer mean combines excess, lead, removal and similarity. The attention model learns weights over the strongest co-activity links \cite{gat}. A temporal memory control updates a recurrent state from own counts and mean contemporaneous counts of other active addresses while the focal address is active \cite{rossi}. These last two tests are small window-local variants.

\begin{table}[!htbp]\centering
\hypertarget{Table52}{}\caption{Does adding information from other addresses help identify prior two-sided quoting? Each rule uses the same reserved cases and quotas. Columns give correct alerts by market, then precision (\%). The last two rows average probabilities over ten fits before ranking.}
\small\setlength{\tabcolsep}{4pt}\medskip
\begin{tabular}{@{}lrrrrrr@{}}
\toprule
Method & BTC & ETH & SOL & BTC\% & ETH\% & SOL\%\\
\midrule
CNN & 10023 & 7355 & 5884 & 81.2 & 82.0 & 91.1\\
Shared seconds & 9692 & 6520 & 5885 & 78.5 & 72.7 & 91.1\\
Market mean & 9570 & 6411 & 5896 & 77.5 & 71.4 & 91.3\\
Top eight & 10034 & 6585 & 5881 & 81.3 & 73.4 & 91.0\\
Excess & 10422 & 6907 & 5878 & 84.4 & 77.0 & 91.0\\
Lead & 10142 & 7026 & 5866 & 82.1 & 78.3 & 90.8\\
Remove/open & 9945 & 6651 & 5861 & 80.5 & 74.1 & 90.7\\
Similarity & 10651 & 7134 & 5856 & 86.3 & 79.5 & 90.6\\
BH filter & 9709 & 6910 & 5473 & 78.6 & 77.0 & 84.7\\
Rewired & 9985 & 6795 & 5868 & 80.9 & 75.7 & 90.8\\
Four layers & 6485 & 6375 & 5867 & 52.5 & 71.0 & 90.8\\
Attention & 5578 & 6371 & 5887 & 45.2 & 71.0 & 91.1\\
Temporal memory & 9944 & 6099 & 5518 & 80.5 & 68.0 & 85.4\\
Mean CNN & 10474 & 7036 & 5968 & 84.8 & 78.4 & 92.4\\
Mean graph & 9706 & 7042 & 5972 & 78.6 & 78.5 & 92.4\\
\bottomrule
\end{tabular}
\end{table}
Some sparse choices improve on the CNN for BTC. The same choice can lose on ETH. On SOL the full graph and the CNN differ by one hit at the reference initialization (\protect\hyperlink{Table52}{Table~52}). The graph's contribution therefore depends on the connection rule and the market. A simultaneous removal and opening does not establish replacement at the same price. We keep that signal separate from measured level recovery in \protect\hyperlink{AppendixD}{Appendix~D}.

\begin{table}[!htbp]\centering
\hypertarget{Table53}{}\caption{Range of correct alerts on the same reserved windows across ten training runs. Wins counts graph victories over the CNN for matched seeds. The final columns give precision differences from the CNN in percentage points for the reference fits. Intervals resample dates and addresses.}
\small\setlength{\tabcolsep}{4pt}\medskip
\begin{tabular}{@{}lrrrrrr@{}}
\toprule
Asset & Flags & CNN & Graph & Wins & G-CNN & Min-CNN\\
\midrule
BTC & 12347 & 8997--10697 & 5374--10467 & 1 & [-5.4, 0.2] & [-4.4, 11.8]\\
ETH & 8974 & 3892--7670 & 6297--7584 & 5 & [-16.0, -2.7] & [-15.0, 7.8]\\
SOL & 6461 & 5783--6041 & 5830--6035 & 5 & [-0.9, 0.9] & [-16.6, 1.9]\\
\bottomrule
\end{tabular}
\end{table}
The large variation across fits on BTC and ETH makes any claim of a universal winner premature (\protect\hyperlink{Table53}{Table~53}). Test-date uncertainty and sensitivity to initialization answer separate questions. Matched seeds do not force identical initial weights when the classifier dimensions change.

\subsection{Unfamiliar addresses and label sensitivity}
\begin{table}[!htbp]\centering
\hypertarget{Table54}{}\caption{Reserved test restricted to addresses absent from same-market training. Cases counts address observations and Positive counts those with prior two-sided quoting. Each method reports correct alerts after recalculating the quarter quota within each window.}
\small\setlength{\tabcolsep}{4pt}\medskip
\begin{tabular}{@{}lrrrrrrrr@{}}
\toprule
Asset & Cases & Positive & Flags & Min & Share & F & CNN & Graph\\
\midrule
BTC & 9762 & 2696 & 2751 & 1672 & 1818 & 1522 & 1832 & 1842\\
ETH & 4409 & 1237 & 1420 & 825 & 810 & 506 & 751 & 669\\
SOL & 3699 & 2084 & 1244 & 1042 & 872 & 604 & 914 & 910\\
\bottomrule
\end{tabular}
\end{table}
\begin{table}[!htbp]\centering
\hypertarget{Table55}{}\caption{How the definition changes the count of prior two-sided profiles in the first window of each reserved session. Each variant changes only the distance from the midpoint (basis points), minimum orders per side or required share of two-sided snapshots. Cases counts all evaluated observations.}
\small\setlength{\tabcolsep}{4pt}\medskip
\begin{tabular}{@{}lrrrrrrr@{}}
\toprule
Asset & Main & 5bp & 20bp & 5/side & 20/side & 25\% & Cases\\
\midrule
BTC & 350 & 327 & 353 & 364 & 287 & 331 & 912\\
ETH & 277 & 265 & 289 & 280 & 230 & 255 & 622\\
SOL & 224 & 211 & 228 & 231 & 189 & 215 & 432\\
\bottomrule
\end{tabular}
\end{table}
For unfamiliar addresses the minimum count beats the CNN on ETH and SOL. On BTC the graph leads the displayed rules by a small number of cases (\protect\hyperlink{Table54}{Table~54}). Widening the band has a smaller effect on positive counts than doubling the required openings per side in these first windows (\protect\hyperlink{Table55}{Table~55}). Changing the label also changes the scientific target. These checks do not determine an optimal definition of a liquidity provider.

\subsection{Ranking, calibration and explanations}
Average precision (AP) summarizes precision as recall increases across thresholds. Expected calibration error (ECE) measures the mean absolute gap between predicted probabilities and observed frequencies, weighting each probability bin by its sample size.

\begin{table}[!htbp]\centering
\hypertarget{Table56}{}\caption{Predicting prior two-sided quoting in reserved hours. The 95\% interval refers to precision (\%). Average precision (AP) and ROC area (AUC) measure ranking. Lower Brier scores and ten-bin calibration errors (ECE) indicate smaller probability errors. These metrics pool all eligible observations.}
\small\setlength{\tabcolsep}{4pt}\medskip
\begin{tabular}{@{}lrrrrrrr@{}}
\toprule
Asset & Model & Hits/flags & 95\% & AP & AUC & Brier & ECE\%\\
\midrule
BTC & cnn & 10023/12347 & [79.0, 83.6] & 0.806 & 0.842 & 0.185 & 16.4\\
BTC & flat & 8501/12347 & [67.0, 71.1] & 0.671 & 0.772 & 0.190 & 4.1\\
BTC & graph & 9692/12347 & [75.4, 81.8] & 0.754 & 0.819 & 0.204 & 18.0\\
ETH & cnn & 7355/8974 & [76.9, 86.2] & 0.814 & 0.839 & 0.219 & 21.9\\
ETH & flat & 5164/8974 & [53.5, 61.3] & 0.573 & 0.637 & 0.233 & 5.3\\
ETH & graph & 6520/8974 & [67.4, 77.5] & 0.709 & 0.778 & 0.208 & 14.2\\
SOL & cnn & 5884/6461 & [88.8, 93.1] & 0.885 & 0.869 & 0.313 & 34.5\\
SOL & flat & 5827/6461 & [87.8, 92.7] & 0.845 & 0.802 & 0.359 & 38.8\\
SOL & graph & 5885/6461 & [88.8, 93.1] & 0.882 & 0.864 & 0.356 & 38.8\\
\bottomrule
\end{tabular}
\end{table}
Good ordering need not give trustworthy probabilities (\protect\hyperlink{Table56}{Table~56}). For the CNN on SOL, the gap between scores and observed frequencies is particularly pronounced. A deployable probability would need a separate calibration period. Integrated gradients trace how each input changes the neural score along a path from a reference input to the observed one. SHAP (Shapley additive explanations) allocates the difference from a reference prediction among the features. TreeSHAP computes these contributions for decision trees.

\begin{table}[!htbp]\centering
\hypertarget{Table57}{}\caption{Explaining the prior-profile score. The first four columns give absolute integrated gradients for CNN inputs. SHAP measures the near-mid contribution in LightGBM. The last three give mean absolute probability changes in percentage points after masking or shuffling near-mid activity or retaining two neighbors in the attention model.}
\small\setlength{\tabcolsep}{4pt}\medskip
\begin{tabular}{@{}lrrrrrrrr@{}}
\toprule
Asset & Buy & Sell & Near & Gone & SHAP & Mask & Shuffle & Edges\\
\midrule
BTC & 1.67 & 1.24 & 1.86 & 1.27 & 1.04 & 14.8 & 13.7 & 11.4\\
ETH & 2.97 & 2.20 & 6.98 & 1.09 & 1.00 & 33.3 & 17.1 & 8.1\\
SOL & 0.90 & 0.52 & 1.13 & 0.75 & 1.19 & 18.6 & 17.2 & 3.7\\
\bottomrule
\end{tabular}
\end{table}
Near-mid activity has the largest absolute integrated-gradient score on all three assets (\protect\hyperlink{Table57}{Table~57}). This agrees with the definition of the earlier profile, which rewards presence near the midpoint. Integrated gradients, TreeSHAP and optimized edge masks describe the fitted functions \cite{ig,shap,expl}. They do not reveal a participant's intent.

\clearpage
\hypertarget{AppendixG}{}
\section{Trades and the selection of stress intervals}
The two examples below answer different questions. On the training date we can inspect trades and trace a subset of order outcomes. During the synchronized evaluation we can compare model rankings during a large observed move. \protect\hyperlink{Figure17}{Figure~17} keeps these price measurements separate. We selected the examples after observing prices and make no claim about the largest fall of the month.

\begin{figure}[!htbp]\centering\hypertarget{Figure17}{}\includegraphics[width=.98\linewidth]{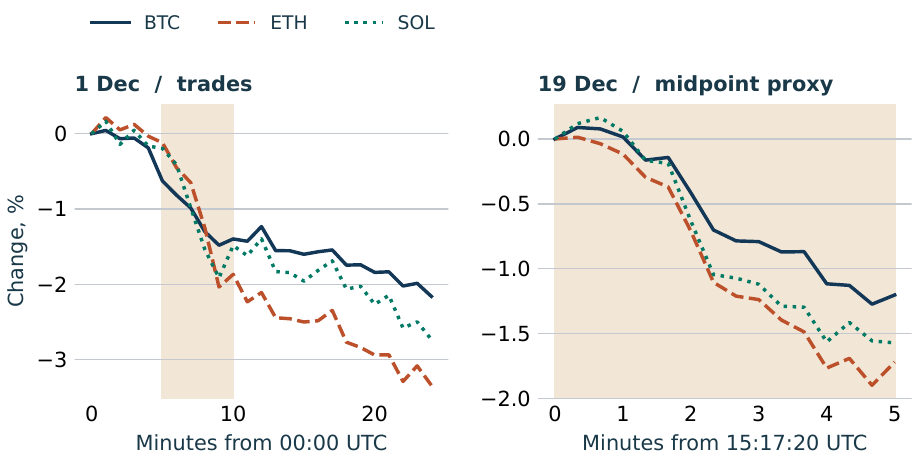}\caption{Two declines measured with different prices. Left, the last trade of each minute relative to the first trade on 1 December, with 00:05--00:10 UTC highlighted. Right, the reconstructed midpoint every 20 seconds relative to its value at 15:17:20 UTC on 19 December.}\end{figure}
\subsection{1 December, 00:05--00:10 UTC}
The local extracts contain trades, book changes and statuses for the opening minutes of December. \protect\hyperlink{Table58}{Table~58} uses the first and last trades of the half-open five-minute interval. We sum price times size and use the recorded aggressor side to estimate the fraction initiated by sellers. We found no timestamp reversals in the trade extracts. The three within-interval lows occurred within 2.68 seconds of one another. The timing is consistent with a shared disturbance but does not identify a leading asset or a cause.

Across the first 24 minutes, first-to-last trade returns were -2.16\% for BTC, -3.34\% for ETH and -2.73\% for SOL. Moving a five-minute window in one-minute steps gives 20 overlapping comparisons. The largest equal-weight decline occurred at 00:04--00:09, with returns of -1.29\%, -2.00\% and -1.76\%, respectively. Its first minute belongs to book warm-up. We keep the 00:05 boundary for the order-event comparison.

\begin{table}[!htbp]\centering
\hypertarget{Table58}{}\caption{Trades from 00:05 to 00:10 UTC on 1 December. Return compares the last trade price with the first. Time gives the minute and second of the low after midnight UTC. USD(m) is turnover in millions of dollars. Sell is the percentage of turnover initiated by sellers.}
\small\setlength{\tabcolsep}{4pt}\medskip
\begin{tabular}{@{}lrrrrrrrr@{}}
\toprule
Market & First & Last & Return,\% & Low & Time & Trades & USD(m) & Sell,\%\\
\midrule
BTC & 89759.00 & 89064.00 & -0.77 & 88840.00 & 08:57.38 & 13326 & 136.55 & 60.14\\
ETH & 2986.40 & 2934.30 & -1.74 & 2920.20 & 08:54.71 & 11757 & 93.07 & 69.19\\
SOL & 133.16 & 131.43 & -1.30 & 130.73 & 08:56.58 & 5596 & 25.98 & 76.22\\
\bottomrule
\end{tabular}
\end{table}
For BTC we additionally link visible book changes to terminal statuses, requiring an observed opening and trusted timestamps at both endpoints. We count 5,840 resting bids and 2,251 resting asks ending as filled, alongside 97,520 bids and 101,386 asks explicitly marked canceled. The following five minutes contain 3,852 filled bids and 2,356 filled asks. These are counts of terminal order events. They exclude partial fills as separate transactions and cannot be equated to traded volume. High cancellation counts on both sides do not establish coordinated withdrawal.

The interval overlaps the label history and scoring windows used for training. It supplies descriptive evidence only. We have no equivalent linkage audit for ETH or SOL terminal outcomes in this episode.

\subsection{19 December, 15:17:20--15:22:20 UTC}
Within each synchronized session we take pairs of observed endpoints exactly five minutes apart. For each pair we average the three simple midpoint returns with equal weights. Among 1,248 overlapping comparisons the lowest mean was approximately -1.50\%, with BTC down 1.20\%, ETH 1.72\% and SOL 1.57\%. The next lowest session minimum came on 22 December at 15:11--15:16 UTC, with a mean decline of 0.73\%. These are status-based midpoint estimates. We did not independently verify them against trades or raw book changes for those hours.

The selected five minutes contain fifteen consecutive scoring windows sharing one earlier profile. For context we compare the same offsets from the hour in the other 31 sessions (465 windows per market). Opening intensity rose sharply across all three assets while median spreads stayed close to comparison values (\protect\hyperlink{Table59}{Table~59}). Our reconstruction does not establish how much size could actually have been executed there.

\begin{table}[!htbp]\centering
\hypertarget{Table59}{}\caption{The decline on 19 December at 15:17:20 UTC. The first two columns compare median orders per window and spread (basis points) during the decline with the same offsets in 31 other sessions. Remaining columns cover the decline alone, giving earlier two-sided cases out of all cases, quota and correct alerts.}
\small\setlength{\tabcolsep}{4pt}\medskip
\begin{tabular}{@{}lrrrrrrrr@{}}
\toprule
Market & Openings & Spread & Profiles & Quota & B & F & CNN & Graph\\
\midrule
BTC & 17563/5053 & 0.113/0.114 & 2578/3955 & 994 & 984 & 990 & 949 & 956\\
ETH & 17210/3133 & 0.336/0.338 & 1822/3620 & 911 & 610 & 674 & 781 & 816\\
SOL & 7344/1509 & 0.794/0.802 & 617/1336 & 339 & 309 & 335 & 332 & 332\\
\bottomrule
\end{tabular}
\end{table}
During this decline F ranks first among the displayed models for BTC and SOL. The graph model leads for ETH. On BTC most selections are already correct under B and the number of earlier positives far exceeds the quota. Near-perfect precision therefore coexists with many misses. This single selected interval cannot estimate a general stress effect. The reference sessions differ in clock hour, and 19 December was a pilot date.

\subsection{Who actually traded?}
For 1 December, we also read the two endpoint addresses on each recorded trade. In a separate undirected graph we connect counterparties and add traded notional across repeated trades. We exclude self-links. This measures a different relation from order ownership and shared seconds. A single address can link to many others through one large order.

\begin{table}[!htbp]\centering
\hypertarget{Table60}{}\caption{Trades on 1 December, 00:05--00:10 UTC. Each link joins two addresses that traded with each other. Core gives the highest minimum degree attained by a nonempty subgraph. The top ten addresses' share and concentration index (HHI) count traded value at both ends of each trade.}
\small\setlength{\tabcolsep}{4pt}\medskip
\begin{tabular}{@{}lrrrrrrr@{}}
\toprule
Asset & Trades & Nodes & Links & Density\% & Core & Top10\% & HHI\\
\midrule
BTC & 13326 & 2046 & 6476 & 0.310 & 17 & 43.31 & 0.0291\\
ETH & 11757 & 1557 & 7049 & 0.582 & 23 & 51.80 & 0.0436\\
SOL & 5596 & 944 & 2865 & 0.644 & 12 & 48.80 & 0.0360\\
\bottomrule
\end{tabular}
\end{table}
Even in a burst of selling, only a small fraction of possible counterparty edges occur (\protect\hyperlink{Table60}{Table~60}). The graphs in \protect\hyperlink{Table50}{Table~50} have different nodes, inclusion criteria and timescales. Their density cannot substitute for trade density. In particular, the ten largest endpoints include liquidity takers, so their share cannot be interpreted as a dealer share.

\subsection{Expanding the stress screen}
We require all fifteen consecutive scoring windows between the two endpoints. This stricter criterion rules out intervals spanning an unscored history and explains why some earlier examples move in the ranking. Over 44 sessions it leaves 660 overlapping comparisons. We sort the equal-weight mean returns from low to high and retain nonoverlapping declines of at least 0.5\%. There are four events on two dates. A 0.25\% threshold gives twelve events. We chose the cutoffs after knowing the original examples and before extending the screen.

We compare each event with the same offsets in the other 43 sessions. The average opening rate across the twelve event-contract combinations is about 525 per second. The average of their corresponding control medians is about 135. The reference hours vary by time of day. None of the four primary events comes from the reserved hours. These are selected case studies, not four independent stress tests.

\clearpage
\hypertarget{AppendixH}{}
\section{Definitions for the simulated experiments}
\subsection{Which pairs count as correct?}
In this simulation appendix the symbols refer to orders and accounts. In particular, $p_i$ is a price, $C_i$ a candidate list and $A_i$ its subset of acceptable matches. For order $i$ we record the opening time $t_i$ in milliseconds, price $p_i$ in ticks, side $s_i$, quantity $q_i$ and account $a_i$. A trade that leaves no order waiting creates no opening. We keep dealer accounts in a set $D$ and count each separately even when accounts share a firm. The set of correct earlier dealer orders is

\[
T_i^D=\{j:0<t_i-t_j\le 2000\ \mathrm{ms},\ s_i\ne s_j,\ a_i=a_j\in D\}.
\]
An earlier order $j$ qualifies for the common-account target $T_i^A$ under the same time, side and account conditions, regardless of dealer status.

Let $S$ be the number of alerts. Let $H_A$ count those with a common account and $H_D$ those with a common dealer. Provided the denominators are positive, dealer precision $P_D$ and local recall $R_D$ are

\[
P_D=\frac{H_D}{S}=\frac{H_A}{S}\frac{H_D}{H_A},\qquad R_D=\frac{H_D}{\sum_i |T_i^D|}.
\]
Dealer precision factors into account precision and the dealer share of correct account matches. The recall denominator includes all links in $T_i^D$ for each order $i$ before screening.

With $R$ queries retaining a true partner, the maximum number of correct links under the one-answer rule is $\min(S,R)$. The quota binds when $S$ is smaller than $R$.

\subsection{How do we choose twelve candidates?}
For each earlier order on the opposite side within the time window we calculate a distance $d_{ij}$ that now combines size, price and time. We use natural logarithms.

\[
d_{ij}=|\log(q_i/q_j)|+0.002\min(|p_i-p_j|,100)+10^{-5}(t_i-t_j).
\]
Doubling or halving the size carries the same penalty. We cap the price difference at 100 ticks. For equal quantities, prices two ticks apart and a gap of 30 milliseconds, the three terms give $0+0.004+0.0003=0.0043$. We keep up to twelve orders with the smallest totals in $C_i$.

The Time rule chooses the smallest time gap in this list. Size minimizes the first term capped at five, plus 0.02 times the fraction of the two-second window elapsed. Neither rule sees any account or order number.

\subsection{Loss for multiple acceptable matches}
Each candidate receives a numerical score $z_{ij}$. We also allow the answer that none fits, with score zero. Let $A_i$ be the acceptable candidates among the twelve. In the account task $A_i=C_i\cap T_i^A$. In the dealer task $A_i=C_i\cap T_i^D$.

\[
\ell_i=\log\left(1+\sum_{j\in C_i}e^{z_{ij}}\right)-\log\left(\mathbf{1}_{A_i=\varnothing}+\sum_{j\in A_i}e^{z_{ij}}\right).
\]
The loss $\ell_i$ is the negative log probability assigned collectively to the acceptable candidates, or to the empty choice if none qualify.

For a nondealer query in the dealer task, only the empty choice is correct. The two training tasks differ only in the definition of acceptable answers.

\subsection{How do groups turn into pairs?}
With at most one strictly earlier partner per order, the selected links form a forest. For $N$ orders and $S$ links, all methods yield $N-S$ groups including singletons. At fixed quotas, only the composition of these groups varies.

A group of $x$ orders contains $b(x)=x(x-1)/2$ distinct pairs. Let $n_{ka}$ count orders of account $a$ in group $k$. A dot in place of an index means we sum over it. Here $U_D$ counts same-dealer pairs recovered within the inferred groups. Group precision and recall include pairs linked indirectly.

\[
U_D=\sum_k\sum_{a\in D}b(n_{ka}),\quad P_{\mathrm{group}}=\frac{U_D}{\sum_k b(n_{k\cdot})},\quad R_{\mathrm{group}}=\frac{U_D}{\sum_{a\in D}b(n_{\cdot a})}.
\]
$U_D$ counts correct dealer pairs inside the groups. For precision we divide by every pair the grouping suggests. For recall we divide by all true dealer pairs in a whole run, including the initial five seconds, with no side or time restrictions. Merging groups of sizes $m$ and $n$ adds $mn$ pairs. If a dealer has $u_a$ orders in the first and $v_a$ in the second, it accounts for $u_av_a$ correct additions. We sum that product over dealers.

\subsection{How do we measure trades, depth and prediction error?}
For each trade $e$ during interval $I$ we know its size $v_e$, the trader who was waiting (maker) and the trader who accepted the price (taker). We also know which orders $O_t$ remain in the book at time $t$. A price level $\ell$ includes the side as well as the price. In the depth calculation $q_i(t)$ is the remaining size and $\ell_i$ is the level of order $i$.

\[
W_{ab}(I)=\sum_{e\in I}v_e\,\mathbf{1}_{\mathrm{maker}(e)=a,\ \mathrm{taker}(e)=b},\quad L_{a\ell}(t)=\sum_{i\in O_t}q_i(t)\,\mathbf{1}_{a_i=a,\ \ell_i=\ell}.
\]
$W_{ab}$ adds the lots that trader $a$ supplied to trader $b$. Only after matching the trades do we combine accounts into roles. $L_{a\ell}$ adds the visible lots that trader $a$ still offers at level $\ell$. Order 3 in our example contributes four lots to this second sum before the purchase and two lots afterwards.

For the five best levels per side, $O_t^5$, the absolute error $e_t$ measures the discrepancy in the dealer share of depth. We compare the model's score $\hat p_i$ with the known dealer indicator. We weight each difference by the remaining visible quantity.

\[
e_t=\left|\frac{\sum_{i\in O_t^5} q_i(t)(\hat p_i-\mathbf{1}_{a_i\in D})}{\sum_{i\in O_t^5} q_i(t)}\right|.
\]
Within each snapshot, errors of opposite sign can offset each other before the absolute value is taken. We report the mean of $e_t$ across snapshots multiplied by 100 in percentage points.

\hypertarget{AppendixI}{}
\section{Replication parameters}
\subsection{Dealer prices and order sizes}
The reference price starts at 10,000 ticks. It jumps on average twice a second by one or two ticks either way, with equal probabilities for the four changes. Let $f$ and $f_-$ denote its current and previous observed values. Let $\delta$ be the dealer's reported inventory minus 24 lots. The dealer computes a center $c$, a quantity $q$ and a distance $h$ on either side of that center. Here $Q$ is the standard order size and $h_a$ is dealer $a$'s base offset from the quote center.

\[
c=f-\mathrm{clip}(\delta,-3,3),\quad q=\max(1,Q-\lfloor|\delta|/2\rfloor),\quad h=h_a+\min(3,|f-f_-|).
\]
Clipping limits the shift to three ticks in either direction. Every two lots away from the target cut size by one lot, with a minimum size of one. The standard size $Q$ is four. The base distance $h_a$ alternates between two and three ticks across dealers. A moving reference can add up to three ticks. The bid is $c-h$ and the offer is $c+h$.

A dealer can omit one side at an inventory limit. If price and remaining quantity still match the desired quote, the old order keeps its place. The two sides arrive in random order up to 40 ms apart. Data and order delays each range from 2 to 4 ms. A dealer fill on the main exchange triggers a hedge request after 10 ms. The second venue refreshes two prices per side every 80 ms, eight lots each, around a reference five ticks higher.

\subsection{Other traders and test settings}
The independent order stream proposes 28 orders per second on average. With probability 0.55 it seeks an immediate trade. Otherwise it places an order three to ten ticks from the reference for five seconds. Sizes are drawn uniformly from the list $(1,1,1,2,3,5)$. The directional program posts two lots every 300 ms and switches direction after twelve steps.

A1 starts on the primary venue and A2 on the secondary. They check prices every 70 and 140 ms, respectively. Their minimum price advantage is 0.5 basis points and each attempts up to two lots. Their entry delays are 3 and 10 ms and their hedge delays 6 and 20 ms.

We use seeds 47100 through 47123 for training and 48200 through 48231 for testing. The five variations use 48200 through 48215. We double both dealer count and total update rate, reduce order and reference rates to 10 and 1 per second, set $Q=2$, extend the maximum delay to 300 ms or remove A1 and A2. The last variation leaves local arbitrage and dealer hedging active.

For \protect\hyperlink{AppendixD}{Appendix~D}, setup in simulate.py extends the main configuration in exchange\_run.py to 45 seconds. Training uses seeds 62100 through 62139. The ordinary, wide and slow, small and fast, and quiet linear tests each use 32 consecutive seeds starting at 63100, 64100, 65100 and 66100, respectively. The extra test program submits a post-only order for 12 lots with a lifetime capped at 50 ms.

In the wide, slow regime the standard size is seven lots, the base distances are four and five ticks, the gap cap is 300 ms, and the dealer clocks together request 12 reviews per second on average. Data and order delays each range from 8 to 16 ms. For small, fast quotes the corresponding settings are two lots, one and two ticks, 5 ms and 40 reviews per second, with ordinary delays. Reference jumps and background order proposals average five and 48 per second.

In the quiet linear regime each excess lot lowers the center by two ticks and each missing lot raises it by two, without clipping. Size stays at three lots and the distance from the center no longer responds to reference changes. The gap cap is 180 ms. Per second the clocks average 14 review requests, 12 background orders and one reference jump.

\subsection{Model settings}
G describes each order with six numbers. They represent the log of its scaled value, how often this size appeared on this side recently, the side itself and divisibility of size by 10, 100 and 1,000. Some divisibility tests give constant values here. The same neural network converts these inputs into twelve numbers for each order.

For a pair, G combines differences and products of the two descriptions with twelve further details about time, size, price, rank and the number of alternatives. Attention weights the competing pairs.

M keeps G fixed. At each end of a proposed link it counts activity in the previous 250 ms, 2 s, 10 s and up to 60 s without crossing the run boundary. A recurrent network called a GRU \cite{gru} updates eight memory values as it reads up to four strictly earlier orders of the same size. M uses both histories, their differences, the original pair features and a bounded score from G to adjust G's prediction.

There are 38,845 training queries. For each task we set the PyTorch seed to 1437 and use the AdamW optimizer with step size 0.004 and batches of 768. We make eight passes through the data for G and eight for M. We select the highest probability among actual candidates and rank queries by that probability, preserving input order for ties. A full quota forces a choice even if the empty answer scores higher. The NumPy seed for bootstrap draws is 625. We report the planned comparisons without filtering them by statistical significance.

The five extra snapshot features are the smallest time gap to any live opposite order, the same gap for equal size, the count of equal-size opposite orders within 40 ms, all opposite orders within 300 ms and the order count at the same price on the same side including the order itself. Gaps are absolute differences in opening times. If there is no equal-size match, we enter 60 seconds. Both tree models use histogram gradient boosting, 70 iterations, at most 12 leaves, learning rate 0.07, random seed 8 and no early stopping.

\subsection{Replaying the open records}
We read little-endian 54-byte status records in nondecreasing nanosecond order. In the pilot we clip each file to its nominal UTC hour and stop before its last observed second. We require status 1, positive price and size, no trigger and time-in-force code 0 or 1. Terminal codes are 2, 4, 5, 7, 10, 11, 12, 13, 14 and 16. We ignore unmatched endings and process equal timestamps together. The midpoint before a timestamp group anchors new orders. Histories and windows with empty or crossed books after a group fail eligibility. None of the 107 pilot test histories or their scored windows failed these checks. The largest elapsed gap between retained events was under 2.2 seconds. This does not certify stream completeness.

For the grouped-address comparison the median order size is divided by the median of those medians in the current window. For repricing, we compare consecutive same-side median prices per timestamp within two seconds. When the midpoint changes, we record direction agreement and the mean absolute difference between quote and midpoint changes divided by the absolute midpoint change, capped at four per comparison. We also count the fraction of price changes. Replacement includes same-time reposting. Recovery has a one-second cooldown per price and side. We use 14 observations per leaf as a minimum, a quadratic (L2) penalty of 2, no early stopping and seed 420. For date sensitivity we draw the observed number of dates with replacement 10,000 times (seed 821), keeping each date's two hit counts and quota together.

For proportions of aligned or changed quotes, reposting and recovery we use $(x+0.5)/(n+1)$ for $x$ successes in $n$ opportunities. Loss count per opening is unsmoothed. For depth recovery the level must be within ten basis points of the preceding midpoint and the address must have lost size there. A missing prior order is never created from its terminal status.

\subsection{Synchronized samples and event checks}
We read the first 2,100 seconds per selected file. Across the 96 retained prefixes the largest gap between retained events was 2.021 seconds or less. A timing check cannot certify completeness. The matched panel contains 66 scoring windows for each of the 32 sessions per asset. The three reused files cover ETH at 04 and 09 UTC on 27 December and BTC at 02 UTC on 29 December. The date exclusion in \protect\hyperlink{Table46}{Table~46} is deliberately broader.

For the BTC event example we use only linked records with known status timestamps at the running time maximum. This rule excludes backward timestamps. For the trade panel each minute uses the final observed trade before its right boundary. For the synchronized screen a midpoint uses all retained updates strictly before its endpoint. The ranking statistic averages percentage changes rather than price levels.

\subsection{Temporal and network controls}
At each second we count buy openings, sell openings, openings within ten basis points and removals. We transform each count $x$ to $\log(1+x)$. Two padded convolutions of width three with 16 and 12 channels and rectified linear units (ReLU), which set negative values to zero, precede time averaging. Let $H_{it}$ indicate any opening by address $i$ in second $t$ of the window. We set the diagonal to zero and normalize each nonempty row of the shared-seconds matrix. The vector $h_i$ summarizes address $i$. The graph model forms $h_i^*$ by adjoining a weighted average of its neighbors' vectors.

\[
W^{\mathrm{time}}_{ij}=\mathbf{1}_{i\ne j}\sum_t H_{it}H_{jt},\qquad h_i^{*}=\left[h_i,\frac{\sum_j W^{\mathrm{time}}_{ij}h_j}{\max(1,\sum_j W^{\mathrm{time}}_{ij})}\right].
\]
Both models use a 12-unit rectified layer and one output, binary cross entropy and Adam with step 0.01 for 45 full-batch passes (seed 420). The logistic control uses standardized inputs. Volatility is the square root of the sum of squared relative midpoint changes within a window. The permutation check shuffles one feature at a time within windows once (seed 720). These exploratory comparisons use the same test observations, without a separate selection sample.

The graph version doubles the input width to the final hidden layer. In the original comparison we use one training seed for each model and have no independent sample for selecting a neural architecture. To obtain \protect\hyperlink{Table33}{Table~33} we divide the number of retained openings in each scored window by twenty before taking the median. The spread is first summarized by its median across timestamp groups within each window.

\subsection{Masked tests and robustness protocol}
The held-out hours in December UTC were 17/03, 20/03, 20/11, 21/11, 22/10, 23/07, 25/01, 25/03, 27/16, 28/13, 28/14 and 29/11 (day/hour). Each status prefix is 35 minutes. Selection used the existing timing screen and excluded processed panels on any asset. The 10\% pair budget and primary comparators were recorded before scoring those hours. The order attribution, detailed model variants, sensitivity checks and intervention analyses are exploratory. We use the word reserved for these clock hours only.

The edge features use the log of one plus the gap in milliseconds, absolute log size difference, equal size, signed and absolute price separation in basis points relative to the query, both log sizes, query side, gap below 100 ms and positive signed separation. The signed separation is positive for an earlier sell above a later buy or an earlier buy below a later sell. We use 50 boosting rounds with at most 12 leaves, step 0.1, at least 40 rows per leaf and seed 420. We break equal edge scores by smaller gap, then keep the original query order for ties across queries. The permutation seed for openings is 809 plus the window start in seconds.

For the individual opening test we normalize signed price against the mean price of its timestamp batch. The additional variables describe the gap, size difference and price distance to a preceding opposite opening, recent opposite count within 40 ms, opposite equal-size count and same-price own-side count over the window. We fit 50 rounds with 12 leaves, seed 420 and no early stopping. The model may exploit recurring sizes or the selection of active addresses. The role of the observed owner is unknown.

\subsection{Additional models and interpretation}
The extension uses the same 45 full-batch passes as the reference CNN. Sequence alternatives use 12 hidden units for a GRU or LSTM, dilation two in the second convolution or one Transformer layer with three heads, learned positions and a feedforward width of 32. The temporal graph control uses a GRU with four additional channels of current peer means. Its memory resets each window. It does not implement a persistent event-store TGN. The attention control uses additive attention over the top eight shared-second neighbors. The excess weight is the positive part of shared seconds minus $k_i k_j/20$. Missing neighbors give zero messages.

We compare 65-round seven-leaf tree fits with LightGBM using the same round and leaf limits. The logistic comparison uses standardized inputs. Expanding fits begin on 17, 20, 23, 26 and 29 December, using only earlier nonreserved data from the panel plus the original fit. Neural seeds run from 420 to 429 for CNN and full graph, with 420 elsewhere. For crossed uncertainty we independently resample the observed dates and the addresses selected by at least one of the four compared rankings, multiplying their multiplicities for each fixed decision. We use 2,000 draws, seed 832. The intervals condition on the realized rankings.

Attributions use a systematic subsample of 2,000 reserved rows per market. Integrated gradients use a zero baseline and 32 midpoint steps. We sum absolute contributions over seconds before averaging over observations. We also zero or permute whole channels and mask five-second blocks. For the first twenty reserved windows we fit soft masks over fixed attention messages for 60 steps and measure the score change when retaining the two strongest mask entries. This is a local perturbation inspired by GNNExplainer. It does not refit the network or explain an economic decision.

\subsection{Forward and simulation details}
The forward models train on one anchor per asset on 1 December. Horizons are 1, 5, 10, 30, 60 and 300 seconds. A logistic fit uses log-transformed order summaries, current presence, near-mid share of opening-size depth, the final high-state probability from a two-state Poisson hidden Markov model and the next intensity from a discrete self-exciting count model with decay 0.5. We fit the hidden states in twenty expectation-maximization steps and estimate nonnegative excitation by Poisson likelihood. The Cox risk score uses a quadratic penalty and Breslow ties. We average first-absence ROC areas across hours with both outcomes. With complete follow-up the fraction without a first exit is the empirical survival curve.

The intervention uses seeds 81200--81231. We weight counterparty edges by lots traded from second 5 to 25 and score the same initial prefix for each removal rule. We measure paired outcomes after 50, 250, 1,000 and 5,000 ms. Calibration searches dealer count, update and flow rates, quote lag, half-spread and starting tick price using nine initial settings and nine Gaussian-process proposals. We minimize Euclidean distance on log summaries. We simulate 165 seconds per transfer run, including five seconds of warm-up, 120 seconds of history and two scoring windows. As in the exchange proxy, the replay ignores partial size updates.

\subsection{Repeating the extended reconstruction}
In \protect\hyperlink{Section4}{Section~4} the six UTC day/hour labels in December 2025 are 20/12, 21/12, 23/03, 27/11, 28/12 and 28/19. We checked member availability across assets, required a first timestamp no later than five seconds after the hour, monotonic records and data through second 540. We use the status filter from \protect\hyperlink{Section4}{Section~4}. Scoring starts at offsets 420, 460 and 500 seconds. The longest gap between retained openings, including window boundaries, was 1.513 seconds or less. This does not certify feed completeness. No scored window was removed for poor performance.

Per asset, fit on the same first five windows as in \protect\hyperlink{Section4}{Section~4}. Calibrate on the first scoring window in each of 17/02, 17/09, 18/09 and 18/13. Resample UTC dates with replacement 10,000 times using seed 821. Intervals use the 2.5 and 97.5 percentiles. The paired comparisons rerun aggregation with identical dates. The files include the additional two-, three- and twelve-edge diagnostics. For the latter two, all additional links must pass the same strict threshold as the second edge.

Life48 uses LightGBM with 90 rounds, 24 leaves, learning rate 0.09, at least 40 training examples per leaf and seed 420. Per fitting window we sample up to 120,000 candidate edges without replacement. Basic48 uses the same sample. Added features measure batch size and price position, local opening counts, gaps to repeated quotes and paired ending times. A terminal record is linked to its own opening by the local order key before masking. We do not infer a cancellation from a loss of volume. An order still present receives the common right endpoint and a censoring flag. Counts of repeating sizes and prices can use the full window. Censoring means that the window ends before the true lifetime is known.

\subsection{Neural controls and partitions}
From the 48 candidates keep the six smallest sums of absolute log size difference and 0.035 times the log of one plus the gap in milliseconds. Use a shared 24-unit encoder and 12-dimensional output. The final pair scorer combines the learned order vectors (embeddings) with the first 17 pair features. The Siamese variant uses a loss that favors the true match over a competing candidate (triplet loss) with margin 0.5 and weight 0.4. The closest negative in the retrieval ranking for the same query serves as a hard negative. Positive class weight is four. Each model takes eight passes, one sampled batch per fitting window per pass, Adam step 0.009, seed 821. Batch caps are 16,384 edges or 4,096 for the enclosing model.

SAGE averages earlier neighbors. GAT learns additive attention. TGAT uses cosine features of log delays in dot-product attention. The graph Transformer uses local dot products, a residual feedforward layer and normalization. The TGN variant uses a GRU memory for each earlier opening, initialized from that opening and updated in time order with messages from its first six incoming candidate edges. It resets at the window boundary and reads the final state. The SEAL variant samples up to two parents per endpoint, removes the focal link, labels the roots and their neighbors and runs two rounds of mean aggregation on the induced graph. These are small, single-seed adaptations. No persistent cross-window identity is available.

For Signed we sum log odds of calibrated scores across the proposed cut, clipping to [0.01, 0.99] and ignoring scores below 0.01. Visit edges in descending order above 0.5 and accept only a positive sum between distinct groups. This greedy approximation does not solve a global optimum. For Iter we start from the best Life48 edges and rebuild the partition three times. With group sizes $a,b$, score $p$ and distance $d$ between profiles, the updated priority is $U$

\[
U=p[0.55+0.45(1/a+1/b)]-0.08(1-p)\log(1+ab)-0.04d.
\]
The distance is the absolute difference in mean log size plus one tenth the absolute difference in mean log duration in milliseconds with one added, capped at five. Rare subtracts 0.055 and 0.03 times log one plus the respective size frequencies from the normalized Base rank for the new and old opening. Cover follows descending calibrated scores and postpones joining two existing nonsingleton components.

\subsection{Simulated crowding controls}
Six training seeds 96000--96005 with five standard dealers fit a separate 50-round histogram tree model on the ten pair features. It ranks the twelve-candidate pool without a per-query cap. Test seeds 96100--96107 are paired across twenty conditions. We score seconds 5--25. The refresh clock has aggregate rate ten times dealer count. Background and flow commands are assigned randomly to a pool of 100 funded accounts, or 1,000 in many. Other programs remain. We count accounts with an opening, not all funded wallets.

Shared uses four lots and two ticks. Distinct sets lots to dealer index plus one and offset to one plus the index modulo seven. Random draws one to ten lots per side update. The micro and seconds settings fix communication delays at 50 microseconds and one second. Quiet and volatile change reference event rates from three per second to one and ten. Trend adds one tick each second from second 6 to 24. Crash removes 25 reference ticks at second 10. Rebound also restores 25 ticks at second 15. Reference shocks need not equal changes in transaction prices.

\hypertarget{AppendixJ}{}
\section{Data and reproducibility}
The empirical source is the December 2025 archive described in \protect\hyperlink{Section4}{Section~4} \cite{zenodo,license}. The simulator uses generated orders. The source package for this paper contains the manuscript, bibliography and vector figures. The accompanying research materials contain aggregate tables and code. Neither package includes raw order identifiers or address lists.

The expanded study of declines used thirteen additional blocks compressed in XZ format verified by byte range and checksum. The protocols, sample inventories, aggregation rules and commands for checking reported estimates are documented in research/hidden\_networks/README.md and research/reconstruction/README.md. Repeating the event-level experiments requires the locally indexed archive, the simulation engine and previous processing stages. The aggregate checks alone do not verify the source events.

The research archive includes the engine, a seeded example and a check of the primary time mask. Its root README gives the current section numbers and dependencies. The controls require saved order-level arrays and scores to regenerate the window aggregates. These inputs are excluded from the archive. Checks on the supplied tables can verify arithmetic and sample alignment without validating reconstruction from raw events.

The follow-up analysis is documented in research/xai\_links/README.md. The accompanying research/xai\_novelty/audit.py checks the algebra on finite examples and reconciles the contrasts with the archived summaries.

\hypertarget{AppendixK}{}
\section{Explaining and changing the selected network}
\subsection{Two later samples with the same clocks}
We retain five of seven common hours in December 2025. All times are UTC. On the 29th we use 02 and 10, on the 30th 09 and 15 and on the 31st 15. Coverage on the 29th was insufficient at 03 for BTC and ETH and at 11 for BTC. In each hour the earlier panels end by minute 35. Series A starts twenty-second windows at minutes 37, 39 and 41. Series B starts them at 43, 45 and 47. The local protocol for A preceded scoring. We designed the second ranking after seeing A and fixed its variants before scoring B. The two samples share dates and may share addresses.

We fit separate models by contract on five windows starting at 00:07 on 1 December. Four calibration windows start seven minutes into 02 and 09 on 17 December and 09 and 13 on 18 December. These four windows also supply labels for the second ranking. The two-second eligibility rule, offline information and budget $K=\lceil 0.20 Q_w\rceil$ follow \protect\hyperlink{Section5}{Section~5}. \protect\hyperlink{Table61}{Table~61} shows the ceiling on recall from the budget alone, $100K/M$ for $M$ eligible true pairs.

\begin{table}[!htbp]\centering
\hypertarget{Table61}{}\caption{Fifteen windows per asset and series. True pairs counts eligible same-address pairs. The recall ceiling is the percentage of these pairs that K selections could recover if every selection were correct, ignoring losses at screening.}
\small\setlength{\tabcolsep}{4pt}\medskip
\begin{tabular}{@{}lrrrrr@{}}
\toprule
Asset & Series & Openings & True pairs & K & Ceiling (\%)\\
\midrule
BTC & A & 108008 & 475636 & 21524 & 4.53\\
BTC & B & 98786 & 343449 & 19657 & 5.72\\
\midrule
ETH & A & 63116 & 159182 & 12572 & 7.90\\
ETH & B & 59855 & 150275 & 11957 & 7.96\\
\midrule
SOL & A & 30742 & 62849 & 6104 & 9.71\\
SOL & B & 30523 & 67538 & 6087 & 9.01\\
\bottomrule
\end{tabular}
\end{table}
\subsection{Replacing links at a fixed budget}
In \protect\hyperlink{Table62}{Table~62}, Shuffle keeps the first $K$ candidates in score order and shuffles the next $3K$ once per window before applying the forest rule. The gain over Life48 persists. On BTC this control even scores slightly higher than the ordered forest on grouping. Simply reaching new components accounts for part of the improvement.

\begin{table}[!htbp]\centering
\hypertarget{Table62}{}\caption{Series A at equal quotas K. Shuffle randomizes the order of replacement links. Penalty discounts risky mergers. Columns show correct links out of K, pair precision and recall (\%), mean B-cubed F1 for groups and mean absolute concentration error (HHI), as in \protect\hyperlink{Table12}{Table~12}.}
\small\setlength{\tabcolsep}{4pt}\medskip
\begin{tabular}{@{}lrrrrrr@{}}
\toprule
Asset & Rule & Hits/K & P & R & B-cubed & HHI error\\
\midrule
BTC & Base & 10825/21524 & 50.29 & 2.28 & 0.1823 & 0.2028\\
BTC & Life48 & 16121/21524 & 74.90 & 3.39 & 0.1137 & 0.2664\\
BTC & Forest & 12177/21524 & 56.57 & 2.56 & 0.2181 & 0.1191\\
BTC & Shuffle & 12182/21524 & 56.60 & 2.56 & 0.2214 & 0.1224\\
BTC & Penalty & 14872/21524 & 69.09 & 3.13 & 0.1274 & 0.1808\\
\midrule
ETH & Base & 8576/12572 & 68.22 & 5.39 & 0.1984 & 0.2666\\
ETH & Life48 & 9473/12572 & 75.35 & 5.95 & 0.1761 & 0.2600\\
ETH & Forest & 8750/12572 & 69.60 & 5.50 & 0.2284 & 0.1789\\
ETH & Shuffle & 8149/12572 & 64.82 & 5.12 & 0.2193 & 0.1827\\
ETH & Penalty & 9115/12572 & 72.50 & 5.73 & 0.2051 & 0.1924\\
\midrule
SOL & Base & 4236/6104 & 69.40 & 6.74 & 0.2020 & 0.1181\\
SOL & Life48 & 4208/6104 & 68.94 & 6.70 & 0.1599 & 0.1334\\
SOL & Forest & 4292/6104 & 70.31 & 6.83 & 0.2310 & 0.1020\\
SOL & Shuffle & 4060/6104 & 66.51 & 6.46 & 0.2215 & 0.1098\\
SOL & Penalty & 4297/6104 & 70.40 & 6.84 & 0.2114 & 0.1108\\
\bottomrule
\end{tabular}
\end{table}
The penalty weight $\tau$ sets how strongly a possible merger reduces the ranking score. Penalty updates priorities among the leading $4K$ candidates as components merge. With isotonic calibration score $p$, component sizes $a,b$ and surviving volume shares $u,v$, the priority between components is

\[
p-\tau\left[0.45\left(1-\frac{1}{2a}-\frac{1}{2b}\right)+0.75(1-p)\left(1-\frac{1}{ab}+\min(1,2uv)\right)\right].
\]
Within a component we use $p-2\tau$. We set the volume term to zero if nothing survives. The risk proxy $1-p$ concerns the pair. It cannot measure the probability of mixing whole groups. We choose $\tau$ from $\{0,0.025,0.1,0.25,0.5,1\}$ to maximize mean group F1 less one tenth each of the mixed share and absolute HHI error, allowing up to two percentage points of precision loss against Life48. Calibration selects 0.1 for BTC, 0.25 for ETH and SOL and 1 in simulation. The initial protocol specified the tolerance but left coefficients open.

Only SOL meets the joint criterion of better grouping and acceptable precision loss at the point estimates for Penalty in A. Even there the interval extends below the tolerance (\protect\hyperlink{Table63}{Table~63}). We resample entire dates in pairs across methods 10,000 times, recomputing pooled proportions and equal-window averages. With three dates there are just 27 ordered resamples. The percentile intervals describe sensitivity to those dates. Exploratory comparisons have no multiplicity correction.

\begin{table}[!htbp]\centering
\hypertarget{Table63}{}\caption{Each rule minus Life48. Positive changes in pair precision (percentage points) and group F1 favor the rule. Paired 95\% intervals resample dates. A negative change in mean absolute HHI error means a closer estimate of volume concentration.}
\small\setlength{\tabcolsep}{4pt}\medskip
\begin{tabular}{@{}lrrrrr@{}}
\toprule
Asset & Set & Rule & Change in P & Change in F1 & HHI\\
\midrule
BTC & A & Penalty & -5.80 [-8.07, -4.15] & 0.0137 [0.0092, 0.0153] & -0.0856\\
BTC & A & Forest & -18.32 [-21.60, -14.45] & 0.1043 [0.1008, 0.1076] & -0.1472\\
BTC & B & Forest & -17.59 [-19.46, -15.24] & 0.1130 [0.1112, 0.1153] & -0.1552\\
BTC & B & Pairs & 5.78 [4.19, 6.67] & -0.0041 [-0.0056, 0.0010] & -0.0379\\
\midrule
ETH & A & Penalty & -2.85 [-8.53, 3.80] & 0.0291 [0.0236, 0.0488] & -0.0676\\
ETH & A & Forest & -5.75 [-10.02, -0.07] & 0.0523 [0.0490, 0.0652] & -0.0810\\
ETH & B & Forest & -6.06 [-9.88, -4.76] & 0.0603 [0.0559, 0.0702] & -0.1215\\
ETH & B & Pairs & 12.63 [7.90, 18.93] & 0.0028 [-0.0010, 0.0114] & -0.0505\\
\midrule
SOL & A & Penalty & 1.46 [-4.66, 6.04] & 0.0516 [0.0380, 0.0980] & -0.0227\\
SOL & A & Forest & 1.38 [-5.04, 5.39] & 0.0711 [0.0522, 0.1060] & -0.0314\\
SOL & B & Forest & 1.12 [-2.87, 3.92] & 0.0663 [0.0565, 0.0748] & -0.0273\\
SOL & B & Pairs & 17.30 [14.78, 23.17] & 0.0083 [0.0038, 0.0137] & -0.0094\\
\bottomrule
\end{tabular}
\end{table}
\subsection{What deletion misses}
\protect\hyperlink{Table64}{Table~64} decomposes \protect\hyperlink{Figure4}{Figure~4}. A change within $10^{-12}$ counts as zero. For shared credit we use 16 random orderings per window. On twelve diagnostic windows and simulation runs, correlations with estimates from 128 orderings including the first 16 range from 0.700 to 0.989. The total is fixed by telescoping, but even the order of individual links can be unstable.

\begin{table}[!htbp]\centering
\hypertarget{Table64}{}\caption{Life48, series A. Match indicates a shared address. Gain and Loss count links that raise or lower group F1 compared with removing that link. Credit is the mean per-window sum of Shapley values. Off bridge gives the part from links whose removal leaves groups intact.}
\small\setlength{\tabcolsep}{4pt}\medskip
\begin{tabular}{@{}lrrrrrrr@{}}
\toprule
Asset & Match & Links & Bridges & Gain & Loss & Credit & Off bridge\\
\midrule
BTC & Y & 16121 & 1587 & 1587 & 0 & 0.0365 & 0.0297\\
BTC & N & 5403 & 1174 & 867 & 307 & 0.0107 & 0.0085\\
\midrule
ETH & Y & 9473 & 1300 & 1300 & 0 & 0.0404 & 0.0308\\
ETH & N & 3099 & 290 & 212 & 78 & 0.0076 & 0.0062\\
\midrule
SOL & Y & 4208 & 684 & 684 & 0 & 0.0283 & 0.0202\\
SOL & N & 1896 & 169 & 97 & 72 & 0.0098 & 0.0080\\
\bottomrule
\end{tabular}
\end{table}
\subsection{Explaining a score and testing an alternative}
\protect\hyperlink{Table57}{Table~57} explains a prediction made with address histories visible. Here we explain pair scores with addresses hidden. For up to 96 sampled links per window, we sum TreeSHAP contributions within a feature family before taking the absolute value on the logit scale (the logarithm of the odds). Size dominates for both correct and incorrect links (\protect\hyperlink{Table65}{Table~65}). A depth-three surrogate for Life48 first splits on absolute log size difference on every contract. Shuffling all size columns together on equal numbers of selected and rejected candidates, up to 225 each per window, increases Brier loss. Shuffling correlated columns can generate combinations absent from trading.

We then change only the later order's size to the nearest distinct size observed in the window, breaking ties downward. We recompute size and repetition features while fixing the candidate list and cutoff. Originally equal pairs often cross below the cutoff. Holding the query fixed and inspecting its best rejected partner instead would correct only 1,152 of 5,403 BTC errors, 362 of 3,099 ETH errors and 574 of 1,896 SOL errors, even with labels to identify mistakes. These are isolated substitutions. Simultaneous changes could compete for the same partner.

\begin{table}[!htbp]\centering
\hypertarget{Table65}{}\caption{Series A. True and False give mean absolute size contributions to Life48 scores. Brier is the loss increase after shuffling size features. Fractions count links falling below the cutoff after resizing, by original size equality. Mask and Random give mean absolute neural probability changes in percentage points.}
\small\setlength{\tabcolsep}{4pt}\medskip
\begin{tabular}{@{}lrrrrrrr@{}}
\toprule
Asset & True & False & Brier & Equal & Unequal & Mask & Random\\
\midrule
BTC & 5.77 & 5.62 & 0.2085 & 8181/8527 & 1892/12997 & 1.44 & 1.98\\
ETH & 7.67 & 6.72 & 0.3461 & 5377/6062 & 980/6510 & 1.11 & 1.25\\
SOL & 7.05 & 6.98 & 0.2770 & 1229/1232 & 955/4872 & 1.39 & 1.69\\
\bottomrule
\end{tabular}
\end{table}
For the refitted attention network with six candidates, integrated gradients \cite{ig} use 32 midpoints from standardized zero to the 17 direct inputs with node embeddings fixed. Exact size equality leads on all three contracts. A message mask adapted from GNNExplainer \cite{expl} minimizes squared logit displacement plus 0.01 times total mask weight over 32 steps. We retain up to two incoming messages per endpoint without renormalizing attention. Against ten random masks of the same size, the learned mask better preserves predictions on average. The refit itself differs from archived probabilities by up to 1.31, 0.44 and 6.59 percentage points on BTC, ETH and SOL.

\subsection{Which part of the second ranking helps?}
The training target $t_e$ for link $e$ can include an estimated Shapley contribution $\widehat\phi_e$, multiplied by the number $N$ of orders in that window. Each variant scores the first $2K$ Life48 pairs and retains $K$. Inputs include the original pair features, score and rank, endpoint degrees, frequency and competition at the same size, relative price and minimum log duration. A histogram gradient boosting regressor uses 50 iterations, at most eight leaves, step 0.07, minimum leaf size 40 and L2 penalty one. Pairs predicts the common-address indicator $y_e$. Feature adds five grouped TreeSHAP inputs. Reward keeps the original inputs and changes the training target to

\[
t_e=y_e+\tfrac12\max\{-1,\min(1,N\widehat\phi_e)\}.
\]
We estimate the contribution on the training pool of $2K$ links with 32 orderings. Joint combines both changes. It corresponds to the graph reward plus SHAP inputs in the accompanying analysis. The fitted scores serve only for ranking. No test address enters them. \protect\hyperlink{Table66}{Table~66} isolates each change relative to Pairs. On ETH the group score increases for Joint even as concentration error rises. On SOL the point estimate of the group change is negative. None of the three precision intervals for Joint excludes zero.

\begin{table}[!htbp]\centering
\hypertarget{Table66}{}\caption{Series B. Feature adds explanations to the inputs, Reward changes the training target and Joint does both. Hits counts correct links at the quotas of \protect\hyperlink{Table12}{Table~12}. Changes follow \protect\hyperlink{Table63}{Table~63} but use Pairs as the reference. Lower HHI error means a better estimate of concentration.}
\small\setlength{\tabcolsep}{4pt}\medskip
\begin{tabular}{@{}lrrrrr@{}}
\toprule
Asset & Change & Hits & Change in P & Change in F1 & HHI\\
\midrule
BTC & Feature & 15654 & -0.51 [-0.96, -0.14] & -0.0002 [-0.0022, 0.0012] & 0.0035\\
BTC & Reward & 15472 & -1.44 [-1.64, -1.32] & 0.0015 [-0.0004, 0.0024] & 0.0465\\
BTC & Joint & 15784 & 0.15 [-0.67, 0.83] & 0.0025 [-0.0004, 0.0046] & 0.0395\\
\midrule
ETH & Feature & 10723 & 1.03 [0.28, 1.94] & 0.0036 [-0.0023, 0.0062] & 0.0129\\
ETH & Reward & 10659 & 0.49 [-0.66, 1.48] & 0.0008 [-0.0014, 0.0025] & 0.0450\\
ETH & Joint & 10605 & 0.04 [-0.80, 0.79] & 0.0025 [0.0012, 0.0033] & 0.0734\\
\midrule
SOL & Feature & 5566 & 0.26 [-0.06, 0.71] & 0.0000 [-0.0004, 0.0002] & 0.0018\\
SOL & Reward & 5625 & 1.23 [-0.23, 2.03] & -0.0007 [-0.0022, 0.0015] & 0.0001\\
SOL & Joint & 5603 & 0.87 [-0.52, 1.44] & -0.0011 [-0.0020, 0.0007] & 0.0048\\
\bottomrule
\end{tabular}
\end{table}
Two checks on A illustrate the distinction between limiting losses and achieving high precision. Restricting changes to $\lfloor K/50\rfloor$ slots bounds precision loss by two points because each swap costs at most one hit. For BTC the restricted Joint model returns 16,437 correct links from 21,524 but leaves mean group F1 near 0.114. Allowing abstention instead, we maximize calibration coverage at 90\% empirical precision with at least 50 signals and no split ties. Life48 issues no BTC signals and gets only 96 of 129 right on SOL. Even a perfect 1,485 of 1,485 for Base on ETH covers less than one percent of eligible pairs.

\subsection{Controlled changes in quoting}
Each simulation lasts 25 seconds including five for warm-up. We keep positive lifetimes, refit on six standard runs (seeds 127000--127005), calibrate on four (127006--127009) and compare eight regimes on the same twelve seeds (127010--127021). The 106 runs give twelve paired test units per comparison. The label permutation reuses the standard runs. \protect\hyperlink{Table67}{Table~67} reports paired intervals over seeds.

Standard has five dealers, 100 background accounts, two arbitrageurs, a nominal four lots and a delay up to 40 ms. Small starts at two lots. Random draws one to ten lots per side. Slow allows 300 ms. Flat substitutes target inventory in decisions, changing size and side constraints as well as prices. Same sets a common two-tick half-spread and four lots with individual centers. Crowd raises the dealer count to twenty and increases total activity. Mimic copies the first dealer's decision after five milliseconds. This synthetic access to another decision is unavailable in the archive.

\begin{table}[!htbp]\centering
\hypertarget{Table67}{}\caption{Simulated quoting regimes. Life48 hits out of K, precision (\%) and change from Standard in percentage points with 95\% intervals. B-cubed and Forest give group F1 for Life48 and Forest. Pairs and Joint give pair precision (\%). Dashes mark comparisons not made.}
\small\setlength{\tabcolsep}{4pt}\medskip
\begin{tabular}{@{}lrrrrrrr@{}}
\toprule
Regime & Hits/K & P & Change in P & F1 & Forest & Pairs & Joint\\
\midrule
Standard & 2893/3686 & 78.49 & - & 0.1262 & 0.1263 & 86.16 & 86.35\\
Small & 2529/3973 & 63.65 & -14.83 [-17.12, -12.13] & 0.1171 & 0.1172 & 72.97 & 73.35\\
Random & 1360/5025 & 27.06 & -51.42 [-56.19, -46.07] & 0.0962 & 0.0981 & 26.21 & 27.54\\
Slow & 1047/2663 & 39.32 & -39.17 [-42.19, -35.51] & 0.1693 & 0.1694 & 40.67 & 40.86\\
Flat & 1054/2196 & 48.00 & -30.49 [-34.90, -25.40] & 0.2023 & 0.2030 & 42.17 & 43.76\\
Same & 1781/2675 & 66.58 & -11.91 [-14.10, -10.01] & 0.1700 & 0.1700 & 69.64 & 70.06\\
Crowd & 5124/8219 & 62.34 & -16.14 [-18.97, -12.75] & 0.0687 & 0.0688 & 74.06 & 73.87\\
Mimic & 3109/4653 & 66.82 & -11.67 [-14.60, -8.11] & 0.1018 & 0.1018 & 75.97 & 76.64\\
Permuted & 457/3686 & 12.40 & -66.09 [-70.55, -60.93] & 0.1230 & - & - & -\\
\bottomrule
\end{tabular}
\end{table}
The simulation separates two sources of ambiguity. Random sizes remove an informative cue, while a common quoting rule makes it less distinctive. Even the forest has little room to improve grouping in the standard regime. When we permute account labels, Life48 precision falls sharply but the group score barely moves. With a sparse budget, many orders remain singletons under either labeling. A group score in isolation can hide a substantial loss of information about pairs.

The most informative discrepancy concerns what the models learn. Order endings and lifetimes rank first by mean absolute grouped TreeSHAP in every simulated regime. Size ranks first on each contract in A. We compare ranks within each model because logit scales differ. Orders still open at the window boundary share a censoring time. An apparent common ending therefore need not be a coordinated cancellation. Matching the frequency of repeated sizes and distinguishing censored lifetimes are priorities for simulation calibration.

\clearpage
\phantomsection

\addcontentsline{toc}{section}{References}
\begin{thebibliography}{99}
\small\setlength{\itemsep}{2pt}
\bibitem{zenodo} J. Albers, M. Cucuringu, S. Howison and A. Y. Shestopaloff. \href{https://doi.org/10.5281/zenodo.18184441}{\emph{An Open Book: Level 4 Order Book Data from the Hyperliquid Exchange}}. Zenodo, v1.0, doi 10.5281/zenodo.18184441 (2026).
\bibitem{albers} J. Albers, M. Cucuringu, S. Howison and A. Y. Shestopaloff. \href{https://doi.org/10.2139/ssrn.6465720}{\emph{An Open Book: Level 4 Order Book Data from the Hyperliquid Exchange}}. SSRN working paper 6465720 (2026).
\bibitem{mellor} A. Mellor. \href{https://arxiv.org/abs/1706.02128}{\emph{The temporal event graph}}. arXiv:1706.02128 (2017).
\bibitem{percol} M. Kivela, J. Cambe, J. Saramaki and M. Karsai. \href{https://doi.org/10.1038/s41598-018-29577-2}{\emph{Mapping temporal-network percolation to weighted, static event graphs}}. Scientific Reports 8, 12357 (2018).
\bibitem{peixoto} T. P. Peixoto. \href{https://arxiv.org/abs/1806.07956}{\emph{Reconstructing networks with unknown and heterogeneous errors}}. arXiv:1806.07956 (2018).
\bibitem{steorts} R. C. Steorts, R. Hall and S. E. Fienberg. \href{https://doi.org/10.1080/01621459.2015.1105807}{\emph{A Bayesian approach to graphical record linkage and deduplication}}. Journal of the American Statistical Association 111 (2016).
\bibitem{baas} J. Baas, M. Dastani and A. Feelders. \href{https://doi.org/10.1007/978-3-030-80418-3_20}{\emph{Exploiting transitivity for entity matching}}. The Semantic Web: ESWC 2021 Satellite Events, 109-114 (2021).
\bibitem{men} D. Menestrina, S. Whang and H. Garcia-Molina. \href{https://doi.org/10.14778/1920841.1920871}{\emph{Evaluating entity resolution results}}. Proceedings of the VLDB Endowment 3 (2010).
\bibitem{binette} O. Binette, Y. Baek, S. Engineer, C. Jones, A. Dasylva and J. P. Reiter. \href{https://arxiv.org/abs/2404.05622}{\emph{How to evaluate entity resolution systems: An entity-centric framework with application to inventor name disambiguation}}. arXiv:2404.05622 (2024).
\bibitem{triple} F. Schroff, D. Kalenichenko and J. Philbin. \href{https://arxiv.org/abs/1503.03832}{\emph{FaceNet: A Unified Embedding for Face Recognition and Clustering}}. CVPR (2015).
\bibitem{hamilton} W. L. Hamilton, R. Ying and J. Leskovec. \href{https://arxiv.org/abs/1706.02216}{\emph{Inductive Representation Learning on Large Graphs}}. NeurIPS (2017).
\bibitem{gat} P. Velickovic et al.. \href{https://arxiv.org/abs/1710.10903}{\emph{Graph attention networks}}. ICLR (2018).
\bibitem{xu} D. Xu, C. Ruan, E. Korpeoglu, S. Kumar and K. Achan. \href{https://arxiv.org/abs/2002.07962}{\emph{Inductive representation learning on temporal graphs}}. ICLR (2020).
\bibitem{rossi} E. Rossi, B. Chamberlain, F. Frasca, D. Eynard, F. Monti and M. Bronstein. \href{https://arxiv.org/abs/2006.10637}{\emph{Temporal graph networks for deep learning on dynamic graphs}}. arXiv:2006.10637 (2020).
\bibitem{graphtr} V. P. Dwivedi and X. Bresson. \href{https://arxiv.org/abs/2012.09699}{\emph{A Generalization of Transformer Networks to Graphs}}. arXiv:2012.09699 (2020).
\bibitem{seal} M. Zhang and Y. Chen. \href{https://arxiv.org/abs/1802.09691}{\emph{Link Prediction Based on Graph Neural Networks}}. NeurIPS (2018).
\bibitem{corr} N. Bansal, A. Blum and S. Chawla. \href{https://doi.org/10.1023/B:MACH.0000033116.57574.95}{\emph{Correlation Clustering}}. Machine Learning 56, 89--113 (2004).
\bibitem{pours} F. Poursafaei, S. Huang, K. Pelrine and R. Rabbany. \href{https://arxiv.org/abs/2207.10128}{\emph{Towards better evaluation for dynamic link prediction}}. NeurIPS (2022).
\bibitem{tgb} S. Huang et al.. \href{https://arxiv.org/abs/2307.01026}{\emph{Temporal Graph Benchmark for machine learning on temporal graphs}}. NeurIPS (2023).
\bibitem{select} Y. Geifman and R. El-Yaniv. \href{https://proceedings.mlr.press/v97/geifman19a.html}{\emph{SelectiveNet: A deep neural network with an integrated reject option}}. Proceedings of Machine Learning Research 97, 2151-2159 (2019).
\bibitem{pr} T. Saito and M. Rehmsmeier. \href{https://doi.org/10.1371/journal.pone.0118432}{\emph{The precision-recall plot is more informative than the ROC plot when evaluating binary classifiers on imbalanced datasets}}. PLOS ONE 10, e0118432 (2015).
\bibitem{zhao} S. Zhao and H. T. Ng. \href{https://aclanthology.org/C10-1147/}{\emph{Maximum metric score training for coreference resolution}}. COLING, 1308--1316 (2010).
\bibitem{clark} K. Clark and C. D. Manning. \href{https://aclanthology.org/D16-1245/}{\emph{Deep reinforcement learning for mention-ranking coreference models}}. EMNLP (2016).
\bibitem{malis} S. C. Turaga, K. L. Briggman, M. Helmstaedter, W. Denk and H. S. Seung. \href{https://arxiv.org/abs/0911.5372}{\emph{Maximin affinity learning of image segmentation}}. Advances in Neural Information Processing Systems 22 (2009).
\bibitem{idr} A. Idrissou, F. van Harmelen and P. van den Besselaar. \href{https://doi.org/10.3233/SW-200410}{\emph{Network metrics for assessing the quality of entity resolution between multiple datasets}}. Semantic Web 12, 21--40 (2021).
\bibitem{alm} A. Primpeli and C. Bizer. \href{https://www.uni-mannheim.de/media/Einrichtungen/dws/Files_Research/Web-based_Systems/pub/Primpeli-Bizer-ALMSER-ISWC2021-Preprint.pdf}{\emph{Graph-boosted active learning for multi-source entity resolution}}. ISWC (2021).
\bibitem{lauren} E. Lauren, L. White, T. G. Bell and J. Bor. \href{https://arxiv.org/abs/2610.00566}{\emph{Probabilistic linkage with graphs: Leveraging cluster structure to improve the accuracy of entity resolution at scale}}. arXiv:2610.00566 (2026).
\bibitem{lemon} N. Barlaug. \href{https://arxiv.org/abs/2110.00516}{\emph{LEMON: Explainable entity matching}}. arXiv:2110.00516 (2021).
\bibitem{shap} S. Lundberg and S. Lee. \href{https://arxiv.org/abs/1705.07874}{\emph{A unified approach to interpreting model predictions}}. NeurIPS (2017).
\bibitem{treeshap} S. M. Lundberg et al.. \href{https://arxiv.org/abs/1905.04610}{\emph{Explainable AI for trees: From local explanations to global understanding}}. arXiv:1905.04610 (2019).
\bibitem{remove} I. Covert, S. Lundberg and S. I. Lee. \href{https://jmlr.org/papers/v22/20-1316.html}{\emph{Explaining by removing: A unified framework for model explanation}}. Journal of Machine Learning Research 22 (2021).
\bibitem{borm} P. Borm, G. Owen and S. Tijs. \href{https://doi.org/10.1137/0405023}{\emph{On the position value for communication situations}}. SIAM Journal on Discrete Mathematics 5 (1992).
\bibitem{aziz} H. Aziz, O. Lachish, M. Paterson and R. Savani. \href{https://www.dcs.warwick.ac.uk/~msp/papers/ALPS.pdf}{\emph{Power indices in spanning connectivity games}}. AAIM, LNCS 5564, 55--67 (2009).
\bibitem{edgeshap} A. Mastropietro, G. Pasculli, C. Feldmann, R. Rodriguez-Perez and J. Bajorath. \href{https://doi.org/10.1016/j.isci.2022.105043}{\emph{EdgeSHAPer: Bond-centric Shapley value-based explanation method for graph neural networks}}. iScience 25, 105043 (2022).
\bibitem{gnnshap} S. Akkas and A. Azad. \href{https://arxiv.org/abs/2401.04829}{\emph{GNNShap: Scalable and accurate GNN explanation using Shapley values}}. ACM Web Conference (2024).
\bibitem{sgul} H. Chi, Q. Wu, Z. Zhou and Y. Ma. \href{https://proceedings.iclr.cc/paper_files/paper/2025/hash/419b6c974712adb884bfbbeea8e94d1b-Abstract-Conference.html}{\emph{Shapley-guided utility learning for effective graph inference data valuation}}. ICLR (2025).
\bibitem{alex} M. Alexandre, T. C. Silva and F. A. Rodrigues. \href{https://doi.org/10.1016/j.jedc.2026.105393}{\emph{The systemic impact of edges in financial networks}}. Journal of Economic Dynamics and Control 191, 105393 (2026).
\bibitem{saar} J. T. Linnainmaa and G. Saar. \href{https://doi.org/10.1093/rfs/hhs002}{\emph{Lack of anonymity and the inference from order flow}}. Review of Financial Studies 25, 1414-1456 (2012).
\bibitem{hft} M. Goudarzi and F. Bazzana. \href{https://doi.org/10.1016/j.ribaf.2023.102078}{\emph{Identification of high-frequency trading: A machine learning approach}}. Research in International Business and Finance 66, 102078 (2023).
\bibitem{cluster} Y. Zhang, M. Cucuringu, A. Y. Shestopaloff and S. Zohren. \href{https://doi.org/10.1080/14697688.2026.2665153}{\emph{ClusterLOB: Enhancing trading strategies by clustering orders in limit order books}}. Quantitative Finance 26, 1285-1309 (2026).
\bibitem{mah} M. Mahfouz, T. Balch, M. Veloso and D. Mandic. \href{https://arxiv.org/abs/2110.01325}{\emph{Learning to classify and imitate trading agents in continuous double auction markets}}. arXiv:2110.01325 (2021).
\bibitem{cohen} E. Cohen-Cole, A. Kirilenko and E. Patacchini. \href{https://doi.org/10.1016/j.jfineco.2014.04.007}{\emph{Trading networks and liquidity provision}}. Journal of Financial Economics 113, 235-251 (2014).
\bibitem{tum} M. Tumminello, F. Lillo, J. Piilo and R. N. Mantegna. \href{https://doi.org/10.1088/1367-2630/14/1/013041}{\emph{Identification of clusters of investors from their real trading activity in a financial market}}. New Journal of Physics 14, 013041 (2012).
\bibitem{mus} F. Musciotto, J. Piilo and R. N. Mantegna. \href{https://doi.org/10.1073/pnas.2015573118}{\emph{High-frequency trading and networked markets}}. Proceedings of the National Academy of Sciences 118, e2015573118 (2021).
\bibitem{barone} D. Barone and F. Lillo. \href{https://arxiv.org/abs/2606.15715}{\emph{Trading in the Sunshine or in the Shade: Market Impact and Adverse Selection on Hyperliquid}}. arXiv:2606.15715 (2026).
\bibitem{zhai} D. Zhai. \href{https://arxiv.org/abs/2608.04373}{\emph{Public trader identity: Adverse selection and return predictability}}. arXiv:2608.04373 (2026).
\bibitem{ding} J. Ding and D. Zhai. \href{https://arxiv.org/abs/2611.05218}{\emph{Beyond anonymous order flow: Wallet identity as a feature for short-horizon return prediction}}. arXiv:2611.05218 (2026).
\bibitem{deeplob} Z. Zhang, S. Zohren and S. Roberts. \href{https://arxiv.org/abs/1808.03668}{\emph{DeepLOB: Deep Convolutional Neural Networks for Limit Order Books}}. IEEE Transactions on Signal Processing 67, 3001-3012 (2019).
\bibitem{bip} M. Tumminello, S. Micciche, F. Lillo, J. Piilo and R. N. Mantegna. \href{https://arxiv.org/abs/1008.1414}{\emph{Statistically validated networks in bipartite complex systems}}. PLOS ONE 6, e17994 (2011).
\bibitem{glosten} L. R. Glosten and P. R. Milgrom. \href{https://doi.org/10.1016/0304-405X(85)90044-3}{\emph{Bid, ask and transaction prices in a specialist market with heterogeneously informed traders}}. Journal of Financial Economics 14, 71-100 (1985).
\bibitem{as} M. Avellaneda and S. Stoikov. \href{https://doi.org/10.1080/14697680701381228}{\emph{High-frequency trading in a limit order book}}. Quantitative Finance 8, 217-224 (2008).
\bibitem{menk} A. J. Menkveld. \href{https://doi.org/10.1016/j.finmar.2013.06.006}{\emph{High frequency trading and the new market makers}}. Journal of Financial Markets 16, 712-740 (2013).
\bibitem{huang} W. Huang, C.-A. Lehalle and M. Rosenbaum. \href{https://arxiv.org/abs/1312.0563}{\emph{Simulating and analyzing order book data: The queue-reactive model}}. Journal of the American Statistical Association 110, 107-122 (2015).
\bibitem{abides} D. Byrd, M. Hybinette and T. H. Balch. \href{https://arxiv.org/abs/1904.12066}{\emph{ABIDES: Towards high-fidelity market simulation for AI research}}. arXiv:1904.12066 (2019).
\bibitem{large} J. Large. \href{https://doi.org/10.1016/j.finmar.2006.09.001}{\emph{Measuring the resiliency of an electronic limit order book}}. Journal of Financial Markets 10, 1-25 (2007).
\bibitem{bon} J. Bonart and M. D. Gould. \href{https://arxiv.org/abs/1511.04116}{\emph{Latency and liquidity provision in a limit order book}}. arXiv:1511.04116.
\bibitem{bcubed} E. Amigo, J. Gonzalo, J. Artiles and F. Verdejo. \href{https://doi.org/10.1007/s10791-008-9066-8}{\emph{A comparison of extrinsic clustering evaluation metrics based on formal constraints}}. Information Retrieval 12, 461-486 (2009).
\bibitem{rand} L. Hubert and P. Arabie. \href{https://doi.org/10.1007/BF01908075}{\emph{Comparing partitions}}. Journal of Classification 2, 193-218 (1985).
\bibitem{nmi} N. X. Vinh, J. Epps and J. Bailey. \href{https://www.jmlr.org/papers/v11/vinh10a.html}{\emph{Information theoretic measures for clusterings comparison: Variants, properties, normalization and correction for chance}}. Journal of Machine Learning Research 11, 2837-2854 (2010).
\bibitem{license} Creative Commons. \href{https://creativecommons.org/licenses/by/4.0/}{\emph{Attribution 4.0 International}}. CC BY 4.0.
\bibitem{gower} J. C. Gower and G. J. S. Ross. \href{https://doi.org/10.2307/2346439}{\emph{Minimum spanning trees and single linkage cluster analysis}}. Applied Statistics 18(1), 54-64 (1969).
\bibitem{kipf} T. N. Kipf and M. Welling. \href{https://arxiv.org/abs/1609.02907}{\emph{Semi-Supervised Classification with Graph Convolutional Networks}}. ICLR (2017).
\bibitem{light} G. Ke et al.. \href{https://proceedings.neurips.cc/paper_files/paper/2017/hash/6449f44a102fde848669bdd9eb6b76fa-Abstract.html}{\emph{LightGBM: A highly efficient gradient boosting decision tree}}. NeurIPS (2017).
\bibitem{dilated} S. Bai, J. Z. Kolter and V. Koltun. \href{https://arxiv.org/abs/1803.01271}{\emph{An empirical evaluation of generic convolutional and recurrent networks for sequence modeling}}. arXiv:1803.01271 (2018).
\bibitem{attention} A. Vaswani et al.. \href{https://arxiv.org/abs/1706.03762}{\emph{Attention is all you need}}. NeurIPS (2017).
\bibitem{ig} M. Sundararajan, A. Taly and Q. Yan. \href{https://arxiv.org/abs/1703.01365}{\emph{Axiomatic attribution for deep networks}}. ICML (2017).
\bibitem{expl} R. Ying et al.. \href{https://proceedings.neurips.cc/paper_files/paper/2019/hash/d80b7040b773199015de6d3b4293c8ff-Abstract.html}{\emph{GNNExplainer: Generating explanations for graph neural networks}}. NeurIPS (2019).
\bibitem{gru} K. Cho et al.. \href{https://aclanthology.org/D14-1179/}{\emph{Learning phrase representations using RNN encoder-decoder for statistical machine translation}}. EMNLP, 1724-1734 (2014).
\end{thebibliography}
\end{document}